\documentclass[showpacs,amsmath,amssymb,pra]{revtex4}
\usepackage{graphicx}
\usepackage{dcolumn}
\usepackage{amsmath}
\usepackage{multirow}
\usepackage{appendix}
\usepackage{booktabs}
\usepackage{url}
\usepackage[caption=false]{subfig} % 这里的 caption=false 是保护 REVTeX 原生两端对齐格式的关键！
\usepackage{csquotes}

\newcommand{\be}{\begin{equation}}
\newcommand{\ee}{\end{equation}}
\newcommand{\bey}{\begin{eqnarray}}
\newcommand{\eey}{\end{eqnarray}}
\newcommand{\bw}{\begin{widetext}}
\newcommand{\ew}{\end{widetext}}

\newcommand{\rev}[1]{#1}

\usepackage{bm}
\newcommand{\revmath}[1]{#1}

\begin{document}
	%\draft
	
     \title{\rev{Quantum Acceleration Limits and Entanglement in Interacting Two-Qubit Systems}}

     \author{Wenjun Shi}
     \affiliation{Department of Physics, University at Albany-SUNY, Albany, NY 12222, USA}

    \author{Carlo Cafaro}
    \affiliation{Department of Nanoscale Science and Engineering, University at Albany-SUNY, Albany, NY 12222, USA}

		\begin{abstract}
			\rev{Quantum acceleration limits, which characterize how rapidly the speed of a quantum system can change in Hilbert space, have recently attracted considerable attention because of their potential applications in quantum thermodynamics, quantum control, and other areas of quantum science. Although inequalities governing quantum acceleration and the corresponding upper bounds have been primarily derived from time-energy uncertainty relations, their investigation has so far focused mainly on single-particle systems.}

			\rev{In this paper, we take a step toward extending the study of quantum acceleration limits to two-qubit systems. In particular, we investigate the relationship between quantum acceleration and its corresponding upper bound. Starting from rigorous analytical expressions for both quantities, we examine the underlying Hamiltonian structure and derive exact conditions that provide further insight into the nature of the acceleration bounds. Using Mathematica, we perform extensive numerical investigations of two representative interaction models and identify several distinctive features of quantum acceleration limits. These include scenarios in which quantum acceleration progressively approaches and eventually overlaps with its upper bound as time evolves, as well as regimes in which the degree of proximity between the acceleration and its bound becomes increasingly stable as the interaction parameters vary. Furthermore, by examining the geometrical relationship between quantum entanglement and the quantum acceleration bound, we find that entanglement does not generally have a unique or universal effect on the extent to which quantum acceleration approaches its upper bound. This observation provides additional insight into the interplay between quantum correlations and the dynamical constraints governing quantum evolution.}
		\end{abstract}
		
		
		\maketitle

		%\begin{multicols}{2}
	
        \section{Introduction}
        
       Quantum speed limit is an active research field in physics with important applications such as quantum thermodynamics and quantum control\cite{deffner2017,frey2016,gong2022}, and the basic idea is the minimum time for a quantum system evolved from an initial state to a final state. The bound has been studied with the formula as $\tau \ge \max [ \pi\hbar/(2\Delta E), \, \pi\hbar/(2\langle E\rangle) ]$ \rev{\cite{mandelstam1945,margolus1998,levitin2009},} where $\Delta E \overset{\text{def}}{=} \sqrt{\langle H^2 \rangle - \langle H \rangle^2}$ with $H$ taken as the time-dependent Hamiltonian. But we should point it out that this study of bound is not unique criterion although widely used.

       In terms of Non-Hermitian quantum system,\rev{ recently} a new criterion for the maximal evolution speed of quantum systems has been proposed with the geometric properties and gauge invariance of quantum mechanics \rev{\cite{sun2019}}.This bound distinguishes itself from the MT bound (Mandelstam-Tamm)\cite{mandelstam1945} and ML bound (Margolus-Levitin)\cite{margolus1998}. By establishing the relationship between the evolution rate and the geometric phase of quantum systems, their work provides potential schemes and pathways for manipulating the geometric evolution of quantum systems and accelerating geometric quantum computation.

       Building upon the geometric properties of quantum mechanics and applying the dynamical Lie group theory in Hilbert space, a new unified quantum speed limit criterion can be obtained \rev{\cite{sun2021}}. By quantifying the quantum speed limit in terms of the phase change rate of the quantum system, \rev{it} seems that we also can successfully elucidate the underlying physical implications of various previously proposed quantum speed limit bounds.

       Recently the study of quantum speed limit has been extended to 
       quantum acceleration limit for studying how fast the system's speed in Hilbert space can change and the general formula for the bound has been obtained as $\left| \frac{d\sigma_{\mathrm{H}}}{dt} \right| \le \sigma_{\dot{\mathrm{H}}}$ \cite{Alsing2024,hamazaki2024,cafaro2024,pati2025,cafaro2025}. Currently this kind of research is on the single-particle system although the formula obtained is universal based on the uncertainty relation in the quantum mechanics.

       \rev{In this work, we take the first step toward this direction by extending the QAL to an interacting two-qubit system. Our goal is to investigate the relative relation between the quantum acceleration and corresponding bound in the presence of interactions, and to uncover the likely role of quantum entanglement in affecting the extent of approaching the bound. More importantly, our study aims to address a fundamental question: does the presence of interactions and entanglement fundamentally change how closely an interacting quantum system can approach its fundamental acceleration limit? As we will demonstrate, an important physical insight is that entanglement alone does not determine the extent to which a quantum system approaches its maximum acceleration. Rather, this relationship depends on the structure of the initial quantum state and its subsequent dynamical evolution. More generally, the ability to approach this limit is governed not simply by the degree of entanglement, but also by the geometrical structure of the quantum state, the correlations it exhibits, and the dynamical symmetries imposed by the Hamiltonian.} To do this, we propose the following research model originated from the study of quantum information science \rev{\cite{nielsen2010,barnett2009}}:

\begin{equation}\label{eq:hamiltonian}
	H = \frac{\hbar \omega_{1}}{2} \sigma_{x}^{(1)} \otimes I^{(2)} + \frac{\hbar \omega_{2}}{2} I^{(1)} \otimes \sigma_{x}^{(2)} + J(t) \sigma_{x}^{(1)} \otimes \sigma_{z}^{(2)}.
\end{equation}

   The Hamiltonian $H\left( t\right) =\frac{\hbar \omega _{1}}{2}%
   \sigma _{x}^{\left( 1\right) }\otimes I^{\left( 2\right) }+\frac{%
   	\hbar \omega _{2}}{2}I^{\left( 1\right) }\otimes \sigma
   _{x}^{\left( 2\right) }+J(t)\sigma _{x}^{\left( 1\right) }\otimes \sigma
   _{z}^{\left( 2\right) }=H_{1}+H_{2}+H_{12}(t)$
   describes a system of two interacting spin-$1/2$ particles subject to local transverse fields and a time-dependent spin--spin interaction. The local Hamiltonian $H_{1}\overset{\text{def}}{=}\frac{\hbar \omega _{1}}{%
   	2}\sigma _{x}^{\left( 1\right) }\otimes I^{\left( 2\right) }$
   describes the precession of the first spin around the $x$-axis, with angular
   frequency $\omega _{1}$. The local Hamiltonian $H_{2}\overset{\text{%
   		def}}{=}\frac{\hbar \omega _{2}}{2}I^{\left( 1\right) }\otimes
   \sigma _{x}^{\left( 2\right) }$ specifies the precession of the second spin 
   around the $x$-axis, with angular frequency $\omega _{2}$. Finally, the two-qubit time-dependent interaction Hamiltonian $H_{12}(t)\overset{%
   	\text{def}}{=}J(t)\sigma _{x}^{\left( 1\right) }\otimes \sigma _{z}^{\left(
   	2\right) }$ is an anisotropic, Ising-type spin-spin coupling involving different spin components: the $x$-component of the first spin and the $z$-component of the second spin. We expect that this is a useful model for investigating the relationship between quantum acceleration, acceleration bounds, and entanglement. In particular, we shall show that its block-diagonal structure allows us to connect the analytical simplicity of
   effective single-qubit dynamics with genuinely two-qubit phenomena. Our research of quantum acceleration limits in this 2-qubits model \rev{seeks} to provide distinctive features that one-particle systems can not have, and actually we do find them.

        The rest of the paper is organized as follows. In \rev{Section} II, we get the two blocks of Hamiltonian of this system with mixed eigenbasis and then analyze the special structure of this kind of Hamiltonian to show that we can just use \rev{Schr\"{o}dinger} equation for one of blocks to get the evolution of quantum state. In \rev{Section} III, we derive the analytical formulas of quantum acceleration and corresponding bound for the 2-qubits system and get related exact condition to simplify the analytical expression of the bound. In Section IV, we give the geometry understanding of the connection between quantum entanglement and bound of quantum acceleration and \rev{show that there is not a general} direct and unique effect from quantum entanglement. In Section V, we consider six typical initial states and meanwhile use the analytical formulas we get from Section III to numerically study the relative relation between quantum acceleration and corresponding bound, therefore we particularly discover there are gradually stable fields for describing the extent of quantum acceleration approaching corresponding bound with related parameters of interactions changed, which include tight bound. In Section VI, we summarize all the key research results and point out some promising new work in the future. Finally, more technical details are located in Appendices A-E.

		\section{Evolution of two-qubits system}
    
		\rev{Focusing on Eq.~\eqref{eq:hamiltonian}}, we choose the eigenbasis of $\sigma_x^{(1)}$ and $\sigma_z^{(2)}$, denoted by $\{ |+\rangle_1|\uparrow\rangle_2, |+\rangle_1|\downarrow\rangle_2, |-\rangle_1|\uparrow\rangle_2, |-\rangle_1|\downarrow\rangle_2 \}$, where $\sigma_x^{(1)} |\pm\rangle_1 = \pm |\pm\rangle_1$ and $\sigma_z^{(2)} |\uparrow(\downarrow)\rangle_2 = \pm |\uparrow(\downarrow)\rangle_2$.
		
		In this basis, the interaction term is diagonal:
		\begin{equation}
			J(t) \, \sigma_x^{(1)} \otimes \sigma_z^{(2)}
			=
			J(t) \,
			\begin{pmatrix}
				1 & 0 & 0 & 0 \\
				0 & -1 & 0 & 0 \\
				0 & 0 & -1 & 0 \\
				0 & 0 & 0 & 1
			\end{pmatrix}.		
		\end{equation}
		
Then we can consider the rest of terms as:

\begin{equation}
	\frac{\hbar\omega_1}{2}\,\sigma_x^{(1)} \otimes I^{(2)}
	=
	\begin{pmatrix}
		\frac{\hbar\omega_1}{2} & 0 & 0 & 0 \\
		0 & \frac{\hbar\omega_1}{2} & 0 & 0 \\
		0 & 0 & -\frac{\hbar\omega_1}{2} & 0 \\
		0 & 0 & 0 & -\frac{\hbar\omega_1}{2}
	\end{pmatrix}.
\end{equation}

	\begin{equation}
		\frac{\hbar\omega_2}{2}\,I^{(1)} \otimes \sigma_x^{(2)}
		=
		\begin{pmatrix}
			0 & \frac{\hbar\omega_2}{2} & 0 & 0 \\
			\frac{\hbar\omega_2}{2} & 0 & 0 & 0 \\
			0 & 0 & 0 & \frac{\hbar\omega_2}{2} \\
			0 & 0 & \frac{\hbar\omega_2}{2} & 0
		\end{pmatrix}.
	\end{equation}

		Finally, we can get the Hamiltonian as:
		
\begin{equation}
	\rev{{H}(t)}
	=
	\begin{pmatrix}
		J(t) + \frac{\hbar\omega_1}{2} & \frac{\hbar\omega_2}{2} & 0 & 0 \\
		\frac{\hbar\omega_2}{2} & -J(t) + \frac{\hbar\omega_1}{2} & 0 & 0 \\
		0 & 0 & -J(t) - \frac{\hbar\omega_1}{2} & \frac{\hbar\omega_2}{2} \\
		0 & 0 & \frac{\hbar\omega_2}{2} & J(t) - \frac{\hbar\omega_1}{2}
	\end{pmatrix}.
\end{equation}

		Afterwards, \rev{we} need to consider the evolution of quantum state with this Hamiltonian. As there are two blocks, we can treat this situation as two independent Hamiltonians and the \rev{solution} is very similar to two-level systems. Let us \rev{name the two parts as}

		\begin{equation}
			\rev{{H}}_{up}=
			\begin{pmatrix}
				J(t)+\frac{\hbar\omega_1}{2} & \frac{\hbar\omega_2}{2} \\
				\frac{\hbar\omega_2}{2} & -J(t)+\frac{\hbar\omega_1}{2}
			\end{pmatrix}		
		\end{equation}

		\begin{equation}
			\rev{{H}}_{down}=
			\begin{pmatrix}
				-J(t)-\frac{\hbar\omega_1}{2} & \frac{\hbar\omega_2}{2} \\
				\frac{\hbar\omega_2}{2} & J(t)-\frac{\hbar\omega_1}{2}
			\end{pmatrix}\rev{.}				
		\end{equation}

		\rev{Since} we can write eigenstates for the two qubits as
		
	    \begin{equation}
		|+\rangle|0\rangle,|+\rangle|1\rangle,|-\rangle|0\rangle,|-\rangle|1\rangle\rev{,}
		\end{equation}
		
	  we can write \rev{the} initial quantum state \rev{in} the form
	
        \begin{equation}
        	\revmath{|\psi_{0}\rangle = a(0)|+\rangle|0\rangle + b(0)|+\rangle|1\rangle + c(0)|-\rangle|0\rangle + d(0)|-\rangle|1\rangle.}
        \end{equation}
		
		Here we can directly use \rev{Schr\"{o}dinger} equation as:
		
		\begin{equation}
		i\hbar \frac{\partial|\psi\rangle}{\partial t}=\hat{H}|\psi\rangle, 
		\end{equation}

		and there are the simple relation for

			\begin{equation}\hat{H} = \hat{H}_{up} \oplus \hat{H}_{down}, \quad |\psi\rangle = |\psi_{up}\rangle \oplus |\psi_{down}\rangle.
			\end{equation}

		Thus \rev{Schr\"{o}dinger} equations for related subspaces can be written as:
			
		\begin{equation}
		     i\hbar\frac{\partial}{\partial t}\left|\psi_{up}\right\rangle=\hat{H}_{up}\left|\psi_{up}\right\rangle
		\end{equation}

		\begin{equation}
		i\hbar\frac{\partial}{\partial t}\left|\psi_{down}\right\rangle=\hat{H}_{down}\left|\psi_{down}\right\rangle
		\label{schrodinger_down}
    	\end{equation}
		
		Here we can have

		\begin{equation}
		\left|\psi_{up}\right\rangle=a(t)|+ 0\rangle+b(t)|+ 1\rangle.
	    \end{equation}

		\begin{equation}
		\left|\psi_{down}\right\rangle=c(t)|- 0\rangle+d(t)|- 1\rangle.
	    \end{equation}

		Then we can get the differential equations\rev{, respectively,} as:

			\begin{equation}
			\left\{\begin{array}{l}
				i \hbar \frac{d a}{d t}=\left(J(t)+\frac{\hbar}{2} w_{1}\right) a+\frac{\hbar}{2} w_{2} b \\
				i \hbar \frac{d b}{d t}=\frac{\hbar}{2} w_{2} a+\left(-J(t)+\frac{\hbar}{2} w_{1}\right) b
			\end{array}\right.
			\label{eq:coupled_ab}
		   \end{equation}

			\begin{equation}
		    \left\{\begin{array}{l}
				i \hbar \frac{d c}{d t}=\left(-J(t)-\frac{\hbar}{2} w_{1}\right) c+\frac{\hbar}{2} w_{2} d \\
				i \hbar \frac{d d}{d t}=\frac{\hbar}{2} w_{2} c+\left(J(t)-\frac{\hbar}{2} w_{1}\right) d\rev{.}
			\end{array}\right.
			\label{eq:coupled_cd}
	        \end{equation}

		Here we just use $a,b,c,d$ to replace $a(t),b(t),c(t),d(t)$ for simplifying the expression above, and they are equivalent without specifically explaining them. Actually we can derive second-order differential equations with the variables as $a,b,c,d$ respectively and anyone can read it from the Appendix A. Although we can solve these equations independently\rev{,} but we find there is a very subtle connection with solutions of wave functions for these two subspaces.

		For simplification, we just use the symbols $\hat{H_{1}},\hat{H_{2}},\left|\psi_{1}\right\rangle,\left|\psi_{2}\right\rangle$ to  replace $\hat{H}_{up},\hat{H}_{down},\left|\psi_{up}\right\rangle,\left|\psi_{down}\right\rangle$. \rev{Then} we can assume the solution is given for $a(t), b(t), c(t), d(t)$ and thus we can introduce a new additive quantum state as:

		\begin{equation}\label{eq:solu_treat1}
		 \left|u(t)\right\rangle=\hat{P} \left|\psi_{2}\right\rangle=\binom{d(t)}{c(t)}\rev{.}
		\end{equation}
		
		It is easy to find

		\begin{equation}\label{eq:solu_treat2}
			\hat{P}=
			\begin{pmatrix}
				0 & 1 \\
				1& 0
			\end{pmatrix},\hat{P}=\hat{P}^{-1}.
		\end{equation}
		
		\rev{From Eq.~(\ref{schrodinger_down})}, we can get 
		
		\begin{equation}\label{eq:solu_treat3}
		i\hbar\frac{\partial}{\partial t}(\hat{P}^{-1} \left|u(t)\right\rangle)=\hat{H}_{2} \hat{P}^{-1} \left|u(t)\right\rangle.
	    \end{equation}

		As $\hat{P}=\hat{P}^{-1}$, finally we can get 
		
		\begin{equation}\label{eq:solu_treat4}
			i\hbar\frac{\partial}{\partial t}\left|u(t)\right\rangle=\hat{P} \hat{H}_{2} \hat{P} \left|u(t)\right\rangle\rev{.}
		\end{equation}

		Then let us calculate $\hat{P} \hat{H}_{2} \hat{P}$ and we can get

		\begin{equation}\label{eq:solu_treat5}
		    \hat{P} \hat{H}_{2} \hat{P}=			\begin{pmatrix}
		    	J(t)-\frac{\hbar\omega_1}{2} &\frac{\hbar\omega_2}{2} \\
		    	\frac{\hbar\omega_2}{2}& -J(t)-\frac{\hbar\omega_1}{2}
		    \end{pmatrix}=\hat{H}_{1}-\hbar \omega_1 I\rev{.}  	    
		\end{equation}

	   Then we combine the result above to get the expression as:
	   
		\begin{equation}\label{eq:solu_treat6}
		i\hbar\frac{\partial}{\partial t}\left|u(t)\right\rangle=\hat{H}_{1} \left|u(t)\right\rangle-\hbar \omega_1 I \left|u(t)\right\rangle\rev{.}
        \end{equation}

	    If the time-dependent quantum state as $\left|x(t)\right\rangle$ satisfies the equation as
	    
	    \begin{equation}\label{eq:solu_treat7}
	    	i\hbar\frac{\partial}{\partial t}\left|x(t)\right\rangle=\hat{H}_{1} \left|x(t)\right\rangle
	    \end{equation}

	    with the initial condition  
	    
	    \begin{equation}\label{eq:solu_treat8}
	    	\left|x(0)\right\rangle	    	
	    	=\binom{d(0)}{c(0)}\rev{,}	    	
	    \end{equation}

	    \rev{then} we can get 
	    
	    \begin{equation}\label{eq:solu_treat9}
	    	\left|u(t)\right\rangle	    	
	    	=e^{i\omega_1 t} \left|x(t)\right\rangle\rev{.} 	   	
	    \end{equation}

	    It means we do not need to solve the two equations (16), (17) from two subspace, and we just reverse the initial condition for $\left|\psi_{2}\right\rangle$ and introduce it to the evolution equation from the first subspace and then the solution multiplied with factor as $e^{i\omega_1 t}$ leads to know  $\left|\psi_{2}\right\rangle$. Therefore, we use this method to get the evolution of wave- function efficiently. 
	    
	    Actually we can use this relation between two subspaces to investigate more about the likely rule of additivity for quantum states. We \rev{recommend the reader to find more details in Appendix C.}

	    Further more, \rev{we} know eigenstates widely used are 
		 $|00\rangle,|01\rangle,|10\rangle,|11\rangle$ and thus the quantum state also can be expressed as 
		
		\begin{equation}		
		|\psi(t)\rangle=\alpha(t)|00\rangle+\beta(t)|01\rangle+\gamma(t)|10\rangle+\delta(t)|11\rangle
	    \end{equation}

		Actually there is a connection for the coefficients in terms of different base. From the \rev{relation}	
		
		\begin{equation}	
		|+\rangle=\frac{1}{\sqrt{2}}(|0\rangle+|1\rangle),  |-\rangle=\frac{1}{\sqrt{2}}(|0\rangle-|1\rangle),
	    \end{equation}
		
		we can get 
		
	\begin{equation}
		\begin{cases}
			a(t) = \frac{1}{\sqrt{2}}[\alpha(t) + \gamma(t)] \\
			b(t) = \frac{1}{\sqrt{2}}[\beta(t) + \delta(t)] \\
			c(t) = \frac{1}{\sqrt{2}}[\alpha(t) - \gamma(t)] \\
			d(t) = \frac{1}{\sqrt{2}}[\beta(t) - \delta(t)]\rev{.}
		\end{cases}
	\end{equation}

		Here we can use alternative expression with matrix\rev{. We have,}

		\begin{equation}
		\begin{pmatrix}
			a(t) \\
			b(t) \\
			c(t) \\
			d(t)
		\end{pmatrix}
		=
		\frac{1}{\sqrt{2}}
		\begin{pmatrix}
			1 & 0 & 1 & 0 \\
			0 & 1 & 0 & 1 \\
			1 & 0 & -1 & 0 \\
			0 & 1 & 0 & -1
		\end{pmatrix}
		\begin{pmatrix}
			\alpha(t) \\
			\beta(t) \\
			\gamma(t) \\
			\delta(t)
		\end{pmatrix}\rev{.}
		\end{equation}

		Actually\rev{,} we can also get

		\begin{equation}
			\begin{cases}
				\alpha(t) = \frac{1}{\sqrt{2}}[a(t) + c(t)] \\
				\beta(t) = \frac{1}{\sqrt{2}}[b(t) + d(t)] \\
				\gamma(t) = \frac{1}{\sqrt{2}}[a(t) - c(t)] \\
				\delta(t) = \frac{1}{\sqrt{2}}[b(t) - d(t)]\rev{,}
			\end{cases}
		\end{equation}

		\rev{that is,}

		\begin{equation}
		\begin{pmatrix}
			\alpha(t)  \\
			\beta(t) \\
			\gamma(t) \\
			\delta(t)
		\end{pmatrix}
		=
		\frac{1}{\sqrt{2}}
		\begin{pmatrix}
			1 & 0 & 1 & 0 \\
			0 & 1 & 0 & 1 \\
			1 & 0 & -1 & 0 \\
			0 & 1 & 0 & -1
		\end{pmatrix}
		\begin{pmatrix}
			a(t) \\
			b(t) \\
			c(t) \\
			d(t)
		\end{pmatrix}\rev{.}
		\end{equation}

		\rev{We note that the transfer matrix is the same, called as Hadamard matrix in quantum information. Furthermore, we can use concurrence to characterize quantum entanglement. Depending on the basis expansion of \revmath{$|\psi(t)\rangle$}, we have:}

		\begin{equation}
		\begin{aligned}
			C(t) & =2|\beta(t)	\gamma(t)-\alpha(t) \delta(t)| \\
			& =2|b(t) c(t)-a(t) d(t)|\rev{.}
		\end{aligned}
		\end{equation}

		Therefore it is reasonable to only consider the dynamic evolution of $a(t),b(t),c(t),d(t)$ and we can transform other initial wave function to this kind of expression from \rev{a} different \rev{basis} selected.

		\section{Analysis of quantum acceleration and related bound}

		From the previous research \rev{\cite{pati2025,cafaro2024}}, we have established

		\begin{equation}\label{eq:aH-bound}
		a_H(t)^2 \le \frac{4}{\hbar^2} \big(\Delta \dot H\big)^2
		\quad\text{or}\quad
		\big|a_H(t)\big| \le \frac{2}{\hbar}\Delta \dot H
		\end{equation}

		Here

    	\begin{equation}
		a_H(t) = \frac{2}{\hbar}\frac{d\big(\Delta H(t)\big)}{dt}\rev{.}
	    \end{equation}

		Here we set $\hbar=1$, and we only need to consider

		\begin{equation}
		\left(\frac{d\big(\Delta H(t)\big)}{dt}\right)^2 \le \big(\Delta \dot H\big)^2,
		\end{equation}

		and

		\begin{equation}
		\Delta H(t) = \sqrt{\big\langle\psi(t)\big|H(t)^2\big|\psi(t)\big\rangle - \Big(\big\langle\psi(t)\big|H(t)\big|\psi(t)\big\rangle\Big)^2},
		\end{equation}

	    \begin{equation}
		\Delta \dot H(t) = \sqrt{\big\langle\psi(t)\big|\dot H(t)^2\big|\psi(t)\big\rangle - \Big(\big\langle\psi(t)\big|\dot H(t)\big|\psi(t)\big\rangle\Big)^2}.
		\end{equation}

		So, we just want to \rev{consider} $\left|\frac{d[\Delta H(t)]}{dt}\right| \leq \Delta \dot H$, and want to get the analytic expressions. For $\langle \psi(t) | H(t) | \psi(t) \rangle$, we have

	   \begin{equation}
	    \begin{aligned}
	    	\langle \psi(t) |  H(t) | \psi(t) \rangle
	    	&=
	    	\begin{pmatrix}
	    		a^* & b^* & c^* & d^*
	    	\end{pmatrix}
	    	\begin{pmatrix}
	    		J(t)+\dfrac{\hbar}{2}\omega_1 & \dfrac{\hbar}{2}\omega_2 & 0 & 0 \\[6pt]
	    		\dfrac{\hbar}{2}\omega_2 & -J(t)+\dfrac{\hbar}{2}\omega_1 & 0 & 0 \\[6pt]
	    		0 & 0 & -J(t)-\dfrac{\hbar}{2}\omega_1 & \dfrac{\hbar}{2}\omega_2 \\[6pt]
	    		0 & 0 & \dfrac{\hbar}{2}\omega_2 & J(t)-\dfrac{\hbar}{2}\omega_1
	    	\end{pmatrix}
	    	\begin{pmatrix}
	    		a(t) \\ b(t) \\ c(t) \\ d(t)
	    	\end{pmatrix} \\[12pt]
	    	&= J(t)\big(|a|^2-|b|^2-|c|^2+|d|^2\big)
	    	+\frac{\hbar}{2}\omega_1\big(|a|^2+|b|^2-|c|^2-|d|^2\big)
	    	+\frac{\hbar}{2}\omega_2\big(a^*b + b^*a + c^*d + d^*c\big).
	    \end{aligned}
	    \label{eq:ham-expectation}
    	\end{equation}

	Then we need to calculate $\langle \psi(t)|H(t)^2|\psi(t)\rangle$, and firstly we can get $H^2$ as a block-diagonal matrix composed of two identical $2\times 2$ submatrices

	\begin{equation}
		H^2=
		\begin{pmatrix}
			M_1 & \boldsymbol{0} \\
			\boldsymbol{0} & M_2
		\end{pmatrix},
		\label{eq:H-squared}
	\end{equation}

	where the upper block reads

	\begin{equation}
	M_1=
	\begin{pmatrix}
		J(t)^2+\hbar\omega_1 J(t)+\dfrac{\hbar^2}{4}(\omega_1^2+\omega_2^2) & \dfrac{\hbar^2\omega_1\omega_2}{2} \\[6pt]
		\dfrac{\hbar^2\omega_1\omega_2}{2} & J(t)^2-\hbar\omega_1 J(t)+\dfrac{\hbar^2}{4}(\omega_1^2+\omega_2^2)
	\end{pmatrix},
	\end{equation}

	and the lower block is

	\begin{equation}
	M_2=
	\begin{pmatrix}
		J(t)^2+\hbar\omega_1 J(t)+\dfrac{\hbar^2}{4}(\omega_1^2+\omega_2^2) & -\dfrac{\hbar^2\omega_1\omega_2}{2} \\[6pt]
		-\dfrac{\hbar^2\omega_1\omega_2}{2} & J(t)^2-\hbar\omega_1 J(t)+\dfrac{\hbar^2}{4}(\omega_1^2+\omega_2^2)
	\end{pmatrix}.
	\end{equation}
	
	From the result of $H^2$ above, we can further get 
	
	\begin{equation}
		\begin{aligned}
			\langle H^2 \rangle &= \langle \psi(t) | H(t)^2 | \psi(t) \rangle \\
			&= J(t)^2 + \frac{\hbar^2}{4}\big(\omega_1^2+\omega_2^2\big)
			+\hbar\omega_1 J(t)\big(|a|^2-|b|^2+|c|^2-|d|^2\big)
			+\frac{\hbar^2 \omega_1 \omega_2}{2} 2\Re\big(a^*b - c^*d\big),
		\end{aligned}
		\label{eq:H2-expect}
	\end{equation}

	where we use $|a|^2+|b|^2+|c|^2+|d|^2=1$, \rev{and $\Re(z)$ is the real part of $z\in\mathbb{C}$.} Therefore we finally can get $(\Delta H)^2$ as

		\begin{equation}
			\begin{aligned}
				(\Delta H)^2 &= \langle H^2 \rangle - \langle H \rangle^2 \\
				&= J(t)^2 + \frac{\hbar^2}{4}\big(\omega_1^2+\omega_2^2\big)
				+\hbar\omega_1 J(t)\big(A(t)+B(t)\big)
				+\frac{\hbar^2 \omega_1 \omega_2}{2}\,2\Re\big(a^*b - c^*d\big) \\
				&\quad -\left[
				J(t)\big(A(t)-B(t)\big)
				+\frac{\hbar}{2}\omega_1(R-T)
				+\frac{\hbar}{2}\omega_2\,2\Re\big(a^*b + c^*d\big)
				\right]^2,
			\end{aligned}
			\label{eq:DeltaH-squared}
		\end{equation}
		
	where we introduce the compact auxiliary quantities to simplify the expression of $(\Delta H)^2$ with

	\begin{equation}
	\begin{cases}
		A(t) &= |a(t)|^2 - |b(t)|^2, \\
		B(t) &= |c(t)|^2 - |d(t)|^2, \\
		R   &= |a(t)|^2 + |b(t)|^2, \\
		T   &= |c(t)|^2 + |d(t)|^2.
	\end{cases}
    \end{equation}

	Please notice $R$ and $T$ should be constant as the requirement of independent Hilbert space. Actually what we really want to obtain is $\displaystyle \frac{d\Delta H(t)}{dt}$, thus we define $\Delta H(t)^2 \equiv F(t)$. Then we can have

	 \begin{equation}
	 	\frac{d\Delta H(t)}{dt}
	 	= \frac{d}{dt}\big[F(t)\big]^{\frac{1}{2}}
	 	= \frac{1}{2}\big[F(t)\big]^{-\frac{1}{2}} \frac{dF(t)}{dt},
	 	\label{eq:dDeltaH-dt-chain}
	 \end{equation}

	 and we want to compute the time derivative $\displaystyle \frac{dF(t)}{dt}$ carefully.

\begin{equation}\label{eq:Quan_accele_1}
	\begin{alignedat}{1}
		\frac{dF}{dt} &= \frac{d(\Delta H)^2}{dt} = 2J(t)\frac{dJ(t)}{dt}
		+\hbar\omega_1 J(t)\left(\frac{dA(t)}{dt}+\frac{dB(t)}{dt}\right) \\
		&\quad +\hbar\omega_1 \frac{dJ(t)}{dt}\big(A(t)+B(t)\big)
		+\frac{\hbar^2 \omega_1 \omega_2}{2}\,2\Re\left(a^*\frac{db}{dt}+b^*\frac{da}{dt}-c^*\frac{dd}{dt}-d^*\frac{dc}{dt}\right) \\
		&\quad -2\left[
		J(t)\big(A(t)-B(t)\big)
		+\frac{\hbar}{2}\omega_1(R-T)
		+\frac{\hbar}{2}\omega_2\,2\Re\big(a^*b+c^*d\big)
		\right] \\
		&\quad \times\left[
		\frac{dJ(t)}{dt}\big(A(t)-B(t)\big)
		+J(t)\left(\frac{dA(t)}{dt}-\frac{dB(t)}{dt}\right)
		+\frac{\hbar\omega_2}{2}\,2\Re\left(a^*\frac{db}{dt}+b^*\frac{da}{dt}+c^*\frac{dd}{dt}+d^*\frac{dc}{dt}\right)
		\right].
	\end{alignedat}
\end{equation}

	 Therefore\rev{,} we obtain the analytical expression of $\frac{d\Delta H(t)}{dt}$ as

    \begin{equation} \label{eq:Quan_accele_2}
	 \frac{d\Delta H(t)}{dt} = \frac{\displaystyle \frac{d(\Delta H(t))^2}{dt}}{2\sqrt{\Delta H(t)^2}},
    \end{equation}
	 
	 which can represent the quantum acceleration.

Afterwards\rev{,} we need to consider $\Delta\dot{H}(t)$. \rev{We} find

\begin{equation}
	\dot{H}(t)
	=
	\dot{J}(t)
	\begin{pmatrix}
		1&0&0&0\\
		0&-1&0&0\\
		0&0&-1&0\\
		0&0&0&1
	\end{pmatrix},
\end{equation}

\begin{equation}
	\begin{aligned}
		\big\langle \dot{H}(t) \big\rangle
		&=
		\begin{pmatrix}
			a^{*}&b^{*}&c^{*}&d^{*}
		\end{pmatrix}
		\dot{J}(t)
		\begin{pmatrix}
			1&0&0&0\\
			0&-1&0&0\\
			0&0&-1&0\\
			0&0&0&1
		\end{pmatrix}
		\begin{pmatrix}
			a\\
			b\\
			c\\
			d
		\end{pmatrix} \\
		&=
		\dot{J}(t)
		\begin{pmatrix}
			a^{*}&b^{*}&c^{*}&d^{*}
		\end{pmatrix}
		\begin{pmatrix}
			a\\
			-b\\
			-c\\
			d
		\end{pmatrix} \\
		&=
		\dot{J}(t)
		\left(
		|a|^{2}
		-|b|^{2}
		-|c|^{2}
		+|d|^{2}
		\right),
	\end{aligned}
\end{equation}

and 
 
\begin{equation}
	\begin{aligned}
		\dot{H}^{2}(t)
		&=
		\dot{J}^{2}(t)
		\begin{pmatrix}
			1&0&0&0\\
			0&-1&0&0\\
			0&0&-1&0\\
			0&0&0&1
		\end{pmatrix}
		\begin{pmatrix}
			1&0&0&0\\
			0&-1&0&0\\
			0&0&-1&0\\
			0&0&0&1
		\end{pmatrix} \\
		&=
		\dot{J}^{2}(t)I. 
	\end{aligned}
\end{equation}

For \rev{any $|\psi\rangle$, we have} 
\begin{equation}
	\big\langle \dot{H}^{2}(t) \big\rangle = \dot{J}^{2}(t)
\end{equation}

 Finally\rev{,} we can get 
 
\begin{equation} \label{eq:Forumula_bound}
	\begin{aligned}
		\Delta\dot{H}(t)
		&=
		\sqrt{
			\left\langle\dot{H}^{2}(t)\right\rangle
			-
			\left\langle\dot{H}(t)\right\rangle^{2}
		} \\
		&=
		|\dot{J}(t)|
		\sqrt{
			1-
			\left(
			|a|^{2}
			-|b|^{2}
			-|c|^{2}
			+|d|^{2}
			\right)^{2}
		}.
	\end{aligned}
\end{equation}

We have obtained analytical expression of $\Delta\dot{H}(t)$, but want to investigate more with physical meaning. Let us reconsider $\dot{H}(t)$\rev{.} \rev{Observe that}  

    \begin{equation}
    \dot{H}(t)= \dot{J}(t)
	\begin{pmatrix}
		1 & 0 & 0 & 0 \\
		0 & -1 & 0 & 0 \\
		0 & 0 & -1 & 0 \\
		0 & 0 & 0 & 1
	\end{pmatrix}
	= \dot{J}(t)\left(\sigma_x^{(1)}\otimes \sigma_z^{(2)}\right)\rev{.}
	\label{eq:dot_hamiltonian}
	\end{equation}

	For simplicity, we just write $\dot{H}(t)=\dot{J}(t)\left(\sigma_x\otimes \sigma_z\right)$\rev{, and we have} 
	
\begin{equation}
	\begin{aligned}
		\dot{H}(t)^2= \dot{J}(t)^2\left(\sigma_x\otimes \sigma_z\right)^2
		= \dot{J}(t)^2\left(\sigma_x^2\otimes \sigma_z^2\right)
		= \dot{J}(t)^2 I\rev{.}
	\end{aligned}
	\label{eq:Hdot-square}
\end{equation}

Then we \rev{have} 
	
\begin{equation}
	\begin{aligned}
		\big\langle \dot{H}(t)^2 \big\rangle = \dot{J}(t)^2,
		\quad\text{and}\quad
		\big\langle \dot{H}(t) \big\rangle
		=\dot{J}(t)\big\langle \psi\big| \sigma_x\otimes \sigma_z \big|\psi\big\rangle
		=\dot{J}(t)\langle \sigma_x\otimes \sigma_z\rangle.
	\end{aligned}
	\label{eq:expect_Hdot}
\end{equation}

So, we can write

    \begin{equation}
	\begin{aligned}
		\Delta \dot{H}(t) &= \sqrt{\dot{J}(t)^2 - \dot{J}(t)^2 \langle \sigma_x\otimes \sigma_z\rangle^2} \\
		&= \big|\dot{J}(t)\big|\sqrt{1 - \langle \sigma_x\otimes \sigma_z\rangle^2}\rev{,}
	\end{aligned}
	\label{eq:delta_Hdot}
    \end{equation} 
    \rev{where} $\langle \sigma_x\otimes \sigma_z\rangle$ is the nonlocal correlation term for the two qubits. Furthermore, we can find the direct effect of this variable. As we know $\langle \sigma_x\otimes \sigma_z\rangle$ depends on time, \rev{and} increasing $\langle \sigma_x\otimes \sigma_z\rangle$ should lead to decreasing $\Delta \dot{H}(t)$, and quantum acceleration should \rev{be expected} to have the tendency to decrease as
		\begin{equation}
			|a_H(t)| \le \frac{2}{\hbar}\Delta \dot{H}
			= \frac{2}{\hbar}\big|\dot{J}(t)\big|\sqrt{1-\langle \sigma_x\otimes \sigma_z\rangle^2},
			\label{eq:bound_accel}
		\end{equation}
		where \rev{we} can show $\hbar$ if we do not set it as 1. There could exists some extrema values for $\Delta \dot{H}(t)$ if the tendency of variations of $|\dot{J}(t)|$ and $\sqrt{1-\langle \sigma_x\otimes \sigma_z\rangle^2}$ are opposite. Actually, we just need to study the variation of $\left|\dfrac{d\Delta {H}(t)}{dt}\right|$ and $\big|\dot{J}(t)\big|\sqrt{1-\langle \sigma_x\otimes \sigma_z\rangle^2}$, and the comparison is the key point.

Here we have a rigorous derivation and find the exact condition for

	\begin{equation}
		|a|^{2}-|b|^{2}-|c|^{2}+|d|^{2}=0,
	\end{equation}	
	then $\Delta \dot{H}(t)=\big|\dot{J}(t)\big|$ which leads to simple expression of bound and we can study the quantum acceleration limit with two kinds of initial states for the condition hold or not.We have obtained the rigorous result for the condition of having	$|a|^{2}-|b|^{2}-|c|^{2}+|d|^{2}=0$ for all the time as \begin{equation}
	c(0) = e^{i\chi}a(0)^*, \qquad d(0) = -e^{i\chi}b(0)^*\rev{,}
	\label{eq:exact_condition}
\end{equation} where $\chi$ is a constant phase fixed by the initial condition. Actually it also leads to the concurrence reducing from the general four-amplitude expression $	C(t) = 2 | bc-ad |$
to the two-amplitude expressions as
\begin{equation}
	C(t) = 4 | \mathrm{Re}[a^*b] |=4 | \mathrm{Re}[cd^*] |.
\end{equation}
The derivation is important but lengthy and thus we recommend one to see Appendix D for further details.

\section{\rev{Quantum entanglement and bound of quantum acceleration}}
		
	The two subspaces are related to Bloch vectors, and we expect the relative relation between these two vectors could provide us some intuitive understanding of quantum acceleration and related topics. \rev{Firstly,} we want to construct equivalent qubits in the respective subspace, then we can write
	
    \begin{equation}
    	\begin{pmatrix}
    		a \\ b
    	\end{pmatrix}
    	= \sqrt{p}\,e^{i\alpha(t)}
    	\begin{pmatrix}
    		u_1(t) \\
    		v_1(t)
    	\end{pmatrix},\quad
    	|u_1|^2 + |v_1|^2 = 1
    	\label{eq:qubit1}
    \end{equation}

    \begin{equation}
    	\begin{pmatrix}
    		c \\ d
    	\end{pmatrix}
    	= \sqrt{q}\,e^{i\beta(t)}
    	\begin{pmatrix}
    		u_2(t) \\
    		v_2(t)
    	\end{pmatrix},\quad
    	|u_2|^2 + |v_2|^2 = 1.
    	\label{eq:qubit2}
    \end{equation}

    Thus\rev{, the concurrence becomes} 
    
    \begin{equation}
    	\begin{aligned}
    		C &= 2\left|bc-ad\right|
    		= 2\left|\sqrt{p}e^{i\alpha(t)}v_1 \sqrt{q}e^{i\beta(t)}u_2
    		-\sqrt{p}e^{i\alpha(t)}u_1 \sqrt{q}e^{i\beta(t)}v_2\right| \\
    		&= 2\sqrt{pq}\left|u_1 v_2 - u_2 v_1\right|.
    	\end{aligned}
    	\label{eq:C_expression}
    \end{equation}

    Then\rev{,} we can show \rev{that the concurrence} can be linked to Bloch vectors in the respective subspaces. Firstly, we set
    
    \begin{equation}
    	|x_1\rangle = \begin{pmatrix} u_1 \\ v_1 \end{pmatrix},\quad
    	|x_2\rangle = \begin{pmatrix} u_2 \\ v_2 \end{pmatrix}.
    	\label{eq:def_x1x2}
    \end{equation}

    We have obtained $C=2\sqrt{pq}\left|u_1v_2-u_2v_1\right|$, and want to prove
    \begin{equation}
    	\left|u_1v_2 - u_2v_1\right|^2 = 1 - \big|\langle x_1|x_2\rangle\big|^2.
    	\label{eq:identity_target}
    \end{equation}

    We expand
    
    \begin{equation}
    	\begin{aligned}
    		\left|u_1v_2 - u_2v_1\right|^2
    		&= \big(u_1v_2 - u_2v_1\big)\big(u_1^*v_2^* - u_2^*v_1^*\big) \\
    		&= |u_1|^2|v_2|^2 + |u_2|^2|v_1|^2 - u_1v_2u_2^*v_1^* - u_2v_1u_1^*v_2^*.
    	\end{aligned}
    	\label{eq:expand_modsq}
    \end{equation}

    The inner product reads
    
    \begin{equation}
    	\langle x_1|x_2\rangle
    	= \begin{pmatrix} u_1^* & v_1^* \end{pmatrix}
    	\begin{pmatrix} u_2 \\ v_2 \end{pmatrix}
    	= u_1^*u_2 + v_1^*v_2.
    	\label{eq:inner_x1x2}
    \end{equation}

    Taking the modulus squared,
    
    \begin{equation}
    	\begin{aligned}
    		\big|\langle x_1|x_2\rangle\big|^2
    		&= \big|u_1^*u_2 + v_1^*v_2\big|^2
    		= \big(u_1^*u_2 + v_1^*v_2\big)\big(u_1u_2^* + v_1v_2^*\big) \\
    		&= |u_1|^2|u_2|^2 + |v_1|^2|v_2|^2 + u_1^*u_2v_1v_2^* + v_1^*v_2u_1u_2^*.
    	\end{aligned}
    	\label{eq:modsq_inner}
    \end{equation}

   With the relation as $|u_1|^2+|v_1|^2=1$ and $|u_2|^2+|v_2|^2=1$, we can have

    \begin{equation}
    	\begin{aligned}
    		1 &= \big(|u_1|^2+|v_1|^2\big)\big(|u_2|^2+|v_2|^2\big) \\
    		&= |u_1|^2|u_2|^2 + |v_1|^2|v_2|^2 + |u_1|^2|v_2|^2 + |v_1|^2|u_2|^2.
    	\end{aligned}
    	\label{eq:normalization_product}
    \end{equation}

    Thus,
    
    \begin{equation}
    	\begin{aligned}
    		1-\big|\langle x_1|x_2\rangle\big|^2
    		&= |u_1|^2|v_2|^2 + |v_1|^2|u_2|^2 - u_1^*u_2v_1v_2^* - v_1^*v_2u_1u_2^*.
    	\end{aligned}
    	\label{eq:final_identity}
    \end{equation}

    Comparing with $\left|u_1v_2 - u_2v_1\right|^2$, we can easily find that
    
    \begin{equation}
    	1-\big|\langle x_1|x_2\rangle\big|^2 = \left|u_1v_2 - u_2v_1\right|^2.
    	\label{eq:identity_compare}
    \end{equation}
    
    Recall that we have obtained   
    	$C = 2\left|bc-ad\right| = 2\sqrt{pq}\left|u_1v_2 - u_2v_1\right|$,    
    and therefore
    
    \begin{equation}
    	C^2 = 4pq\left|u_1v_2 - u_2v_1\right|^2 = 4pq\left(1-\big|\langle x_1|x_2\rangle\big|^2\right).
    	\label{eq:C_squared}
    \end{equation}

    The normalized qubits can also be written as
    
    \begin{equation}
    	|x_i\rangle =
    	\begin{pmatrix}
    		\cos\frac{\theta_i}{2} \\
    		e^{i\phi_i}\sin\frac{\theta_i}{2}
    	\end{pmatrix},\quad i=1,2.
    	\label{eq:qubit_spherical}
    \end{equation}
    
    The corresponding Bloch \rev{vectors} can be defined as
    
    \begin{equation}
    	\vec{n}_i = \big(\sin\theta_i\cos\phi_i,\,\sin\theta_i\sin\phi_i,\,\cos\theta_i\big).
    	\label{eq:bloch_ni}
    \end{equation}

    Then we compute the inner product
    
    \begin{equation}
    	\begin{aligned}
    		\langle x_1|x_2\rangle
    		&=
    		\begin{pmatrix}
    			\cos\frac{\theta_1}{2} & e^{-i\phi_1}\sin\frac{\theta_1}{2}
    		\end{pmatrix}
    		\begin{pmatrix}
    			\cos\frac{\theta_2}{2} \\
    			e^{i\phi_2}\sin\frac{\theta_2}{2}
    		\end{pmatrix} \\
    		&= \cos\frac{\theta_1}{2}\cos\frac{\theta_2}{2}
    		+ e^{i(\phi_2-\phi_1)}\sin\frac{\theta_1}{2}\sin\frac{\theta_2}{2}.
    	\end{aligned}
    	\label{eq:inner_x1x2_sph}
    \end{equation}
    
    Taking the modulus squared,
    
    \begin{equation}
    	\begin{aligned}
    		\big|\langle x_1|x_2\rangle\big|^2
    		&=
    		\left(\cos\frac{\theta_1}{2}\cos\frac{\theta_2}{2}
    		+ e^{i(\phi_2-\phi_1)}\sin\frac{\theta_1}{2}\sin\frac{\theta_2}{2}\right)
    		\left(\cos\frac{\theta_1}{2}\cos\frac{\theta_2}{2}
    		+ e^{-i(\phi_2-\phi_1)}\sin\frac{\theta_1}{2}\sin\frac{\theta_2}{2}\right) \\
    		&= \cos^2\frac{\theta_1}{2}\cos^2\frac{\theta_2}{2}
    		+\sin^2\frac{\theta_1}{2}\sin^2\frac{\theta_2}{2}
    		+2\cos\frac{\theta_1}{2}\cos\frac{\theta_2}{2}\sin\frac{\theta_1}{2}\sin\frac{\theta_2}{2}\cos(\phi_2-\phi_1).
    	\end{aligned}
    	\label{eq:modsq_inner_sph}
    \end{equation}
    
    We aim to simplify this expression, and use the trigonometric identities as 
    
   \begin{equation}
    \cos^2\frac{\theta}{2}=\frac{1+\cos\theta}{2},\quad
    \sin^2\frac{\theta}{2}=\frac{1-\cos\theta}{2}.
   \end{equation}

    Then 
    
    \begin{equation}
    	\begin{aligned}
    		\cos^2\frac{\theta_1}{2}\cos^2\frac{\theta_2}{2}
    		+\sin^2\frac{\theta_1}{2}\sin^2\frac{\theta_2}{2} 
    		=\frac{1+\cos\theta_1\cos\theta_2}{2}.
    	\end{aligned}
    	\label{eq:trig_part1}
    \end{equation}

    With the double-angle formulas, we also can get
    
    \begin{equation}
    	\begin{aligned}
    		2\cos\frac{\theta_1}{2}\cos\frac{\theta_2}{2}\sin\frac{\theta_1}{2}\sin\frac{\theta_2}{2}\cos(\phi_2-\phi_1)    	
    		&= \frac12\sin\theta_1\sin\theta_2\cos(\phi_2-\phi_1).
    	\end{aligned}
    	\label{eq:trig_part2}
    \end{equation}

		Combining these terms, we obtain
		
		\begin{equation}
			\big|\langle x_1|x_2\rangle\big|^2
			=\frac12\big[1+\cos\theta_1\cos\theta_2
			+\sin\theta_1\sin\theta_2\cos(\phi_2-\phi_1)\big].
			\label{eq:modsq_inner_final_sph}
		\end{equation}
		
		Recall that
		
		$\vec{n}_i=\big(\sin\theta_i\cos\phi_i,\,\sin\theta_i\sin\phi_i,\,\cos\theta_i\big)$, and thus
		\begin{equation}
			\begin{aligned}
				\vec{n}_1\cdot\vec{n}_2
				&= \sin\theta_1\sin\theta_2\cos\phi_1\cos\phi_2
				+\sin\theta_1\sin\theta_2\sin\phi_1\sin\phi_2
				+\cos\theta_1\cos\theta_2 \\
				&= \sin\theta_1\sin\theta_2\cos(\phi_2-\phi_1)+\cos\theta_1\cos\theta_2.
			\end{aligned}
			\label{eq:bloch_dotproduct}
		\end{equation}

		This expression can be substituted into $\big|\langle x_1|x_2\rangle\big|^2$, yielding
		\begin{equation}
			\big|\langle x_1|x_2\rangle\big|^2=\frac12\big(1+\vec{n}_1\cdot\vec{n}_2\big).
			\label{eq:overlap_blochdot}
		\end{equation}

		Recalling $C^2=4pq\big(1-\big|\langle x_1|x_2\rangle\big|^2\big)$, we arrive at
		
		\begin{equation}
			\begin{aligned}
				C^2 &= 4pq\left(1-\frac{1+\vec{n}_1\cdot\vec{n}_2}{2}\right)
				=4pq\,\frac{2-1-\vec{n}_1\cdot\vec{n}_2}{2} \\
				&= \frac{4pq}{2}\big(1-\vec{n}_1\cdot\vec{n}_2\big)
				=2pq\big(1-\vec{n}_1\cdot\vec{n}_2\big).
			\end{aligned}
			\label{eq:C2_bloch_final}
		\end{equation}

\rev{Eq.~(\ref{eq:C2_bloch_final})} provides a geometric understanding of quantum entanglement. Then we employ this framework to analyze $\langle \sigma_x\otimes \sigma_z\rangle$, and aim to show

	\begin{equation}\langle \sigma_x\otimes \sigma_z\rangle = p n_{1z} - q n_{2z}\end{equation}.

 First, recall \rev{that} 

\begin{equation}
	\langle \sigma_x\otimes \sigma_z\rangle = |a|^2 - |b|^2 - |c|^2 + |d|^2.
	\label{eq:sigmaxz_def}
\end{equation}

Meanwhile, we have shown the relations for the equivalent qubits as $a=\sqrt{p}\,e^{i\alpha}u_1, b=\sqrt{p}\,e^{i\alpha}v_1, c=\sqrt{q}\,e^{i\beta}u_2, d=\sqrt{q}\,e^{i\beta}v_2$\rev{. Then,} substituting into the correlation term yields

\begin{equation}
	\begin{aligned}
		\langle \sigma_x\otimes \sigma_z\rangle
		&= \big|\sqrt{p}e^{i\alpha}u_1\big|^2 - \big|\sqrt{p}e^{i\alpha}v_1\big|^2
		- \big|\sqrt{q}e^{i\beta}u_2\big|^2 + \big|\sqrt{q}e^{i\beta}v_2\big|^2 \\
		&= p\big(|u_1|^2-|v_1|^2\big) - q\big(|u_2|^2-|v_2|^2\big).
	\end{aligned}
	\label{eq:sigmaxz_expand}
\end{equation}

We know that a state $|x\rangle=\begin{pmatrix}u \\ v\end{pmatrix}$ can be mapped to a Bloch vector $\vec{n}=(n_x,n_y,n_z)$, with components defined via
$n_x=\langle x|\sigma_x|x\rangle$, $n_y=\langle x|\sigma_y|x\rangle$, $n_z=\langle x|\sigma_z|x\rangle$. We compute each component explicitly:

\begin{equation}
	\begin{aligned}
		n_x &=
		\begin{pmatrix} u^* & v^*\end{pmatrix}
		\begin{pmatrix}0 & 1 \\ 1 & 0\end{pmatrix}
		\begin{pmatrix} u \\ v\end{pmatrix}
		=
		\begin{pmatrix} u^* & v^*\end{pmatrix}
		\begin{pmatrix} v \\ u\end{pmatrix}
		=u^*v + v^*u
		=u^*v + (u^*v)^*
		=2\operatorname{Re}(u^*v).
	\end{aligned}
	\label{eq:nx_bloch}
\end{equation}

\begin{equation}
	\begin{aligned}
		n_y &=
		\begin{pmatrix} u^* & v^*\end{pmatrix}
		\begin{pmatrix}0 & -i \\ i & 0\end{pmatrix}
		\begin{pmatrix}u \\ v\end{pmatrix}
		=
		\begin{pmatrix}u^* & v^*\end{pmatrix}
		\begin{pmatrix}-iv \\ iu\end{pmatrix}
		=iv^*u - iu^*v \\
		&=i\big(v^*u - (v^*u)^*\big)
		=i\big(2i\operatorname{Im}(v^*u)\big)
		=-2\operatorname{Im}(v^*u)
		=2\operatorname{Im}(u^*v).
	\end{aligned}
	\label{eq:ny_bloch}
\end{equation}

\begin{equation}
	\begin{aligned}
		n_z &=
		\begin{pmatrix} u^* & v^*\end{pmatrix}
		\begin{pmatrix}1 & 0 \\ 0 & -1\end{pmatrix}
		\begin{pmatrix} u \\ v\end{pmatrix}
		=
		\begin{pmatrix}u^* & v^*\end{pmatrix}
		\begin{pmatrix}u \\ -v\end{pmatrix}
		=|u|^2-|v|^2.
	\end{aligned}
	\label{eq:nz_bloch}
\end{equation}

Therefore, we arrive at

\begin{equation}
	\langle \sigma_x\otimes \sigma_z\rangle = p n_{1z} - q n_{2z}.
	\label{eq:corr_bloch_final}
\end{equation}

This relation can be inserted into the quantum acceleration bound, and we can get

\begin{equation}
	\begin{aligned}
		|a_H(t)| &\le \frac{2}{\hbar}\Delta\dot{H}
		=\frac{2}{\hbar}\big|\dot{J}(t)\big|\sqrt{1-\langle \sigma_x\otimes \sigma_z\rangle^2} \\
		&=\frac{2}{\hbar}\big|\dot{J}(t)\big|\sqrt{1-\big(p n_{1z}-q n_{2z}\big)^2}.
	\end{aligned}
	\label{eq:accel_bound_corr}
\end{equation}

Together with the expression $C=\sqrt{2pq}\sqrt{1-\vec{n}_1\cdot\vec{n}_2}$, we can discuss the possible maximum and minimum values of $\Delta \dot{H}$. \rev{First}, let us consider the case of parallel vectors, where $\vec{n}_1 \cdot \vec{n}_2 = 1$. In this scenario, the concurrence vanishes identically,

	\begin{equation}
		C = \sqrt{2pq}\sqrt{1-1} = 0.
	\end{equation}
	
    $\Delta \dot{H}$ can then be expressed as
	
	\begin{equation}
		\begin{aligned}
			\Delta \dot{H} &= \big|\dot{J}(t)\big| \sqrt{1 - \left(p \cos\theta - q \cos\theta\right)^2} \\
			&= \big|\dot{J}(t)\big| \sqrt{1 - (p-q)^2 \cos^2\theta},
		\end{aligned}
		\label{eq:delta_H_parallel}
	\end{equation}
	where $\theta$ denotes the polar angle of $\vec{n}_1$ with respect to the $z$ axis. From Eq.~\eqref{eq:delta_H_parallel}, one can easily observe that when $\theta = 0$, $\Delta \dot{H} = \big|\dot{J}(t)\big|\sqrt{1-(p-q)^2}$; whereas for $\theta = \pi/2$, we obtain $\Delta \dot{H} = \big|\dot{J}(t)\big|$. Consequently, $\Delta \dot{H}$ varies within the range

	\begin{equation}
		\Delta \dot{H} \in \left[ \big|\dot{J}(t)\big|\sqrt{1-(p-q)^2},\, \big|\dot{J}(t)\big| \right].
	\end{equation}
	
	Next, we examine the antiparallel case, $\vec{n}_1 \cdot \vec{n}_2 = -1$. Here, the angle between $\vec{n}_2$ and the $z$ axis is given by $\pi - \theta$. The quantum entanglement reaches its maximum value,
	
	\begin{equation}
		C = \sqrt{2pq}\sqrt{1 - (-1)} = 2\sqrt{pq}.
	\end{equation}
	
	Meanwhile we can get 
	\begin{equation}
		\begin{aligned}
			\Delta \dot{H} &= \big|\dot{J}(t)\big| \sqrt{1 - \left[p \cos\theta - q \cos(\pi - \theta)\right]^2} \\
			&= \big|\dot{J}(t)\big| \sqrt{1 - (p+q)^2 \cos^2\theta}.
		\end{aligned}
	\end{equation}
	Taking advantage of the normalization condition $p + q = 1$, the expression further reduces to
	
	\begin{equation}
		\Delta \dot{H} = \big|\dot{J}(t)\big| \sqrt{1 - \cos^2\theta} = \big|\dot{J}(t)\big| \big|\sin\theta\big|.
		\label{eq:delta_H_antiparallel}
	\end{equation}
	Specifically, for $\theta = 0$, we have $\Delta \dot{H}(t) = 0$, while for $\theta = \pi/2$, $\Delta \dot{H}(t) = \big|\dot{J}(t)\big|$.	Consequently, $\Delta \dot{H}$ varies within the range
		
   \begin{equation}
	  \Delta \dot{H} \in \left[ 0,\, \big|\dot{J}(t)\big| \right].
   \end{equation}

	Therefore, it seems that there is no monotonic effect of quantum entanglement on $\Delta \dot{H}(t)$ that controls quantum acceleration. For unentangled states ($C = 0$ with $\vec{n}_1 \cdot \vec{n}_2 = 1$), $\Delta \dot{H}(t) = \big|\dot{J}(t)\big|\sqrt{1 - (p-q)^2 \cos^2\theta}$. Meanwhile, for maximally entangled states ($C = 2\sqrt{pq}$ with $\vec{n}_1 \cdot \vec{n}_2 = -1$), $\Delta \dot{H}(t) = \big|\dot{J}(t)\big||\sin\theta|$.

	For fixed angle $\theta \neq \pi/2$, it is evident that
	\begin{equation}
		\big|\dot{J}(t)\big|\sqrt{1 - (p+q)^2 \cos^2\theta} < \big|\dot{J}(t)\big|\sqrt{1 - (p-q)^2 \cos^2\theta} 
	\end{equation}
	with $\theta$ \rev{being the same for both sides.} However, at $\theta = \pi/2$, both configurations yield the identical upper bound $\Delta \dot{H}(t) = \big|\dot{J}(t)\big|$. In particular, if $\dot{J}(t) = c t$, this bound increases linearly over time. Actually $\theta$ can evolve with time along with the variation of $\vec{n}_1 \cdot \vec{n}_2$, thus it is not reasonable to expect a rule as the negative correlation between quantum entanglement and quantum acceleration limited by the bound from evolution of an initial state. Generally to say, quantum entanglement can not uniquely determine the bound of quantum acceleration in terms of dynamic evolution from a given quantum initial state.

	   \section{ Numerical investigation of Quantum acceleration and bound}
		
		As we have obtained the analytical expressions of quantum acceleration and bound based on the solution for initial quantum state in terms of $a(t),b(t),c(t),d(t)$, we can thus investigate the variation of quantum acceleration and bound along with time and try to find the rules. \rev{We} particularly pay attention to the role of quantum entanglement in the relation between quantum acceleration and corresponding bound, and there are two kind of interation as $J(t)=p t$ and $J(t)=p_1/(p_2+t)$ used to for investigation, \revmath{$t$} is the time and $p,p_1,p_2$ are related parameters for the interations. Here \rev{we} carefully choose two kinds of initial state with the considerations for initial entanglement and the impact of symmetry of Hamiltonian structure on the evolution of initial quantum state. If the absolute value of coefficients are same for the pairs as $(a(0),c(0))$ and $(b(0),d(0))$, then we can observe the $\left|a(t)\right|^2=\left|c(t)\right|^2$, and $\left|b(t)\right|^2=\left|d(t)\right|^2$, this \rev{can} be understood by the qualitative analysis of differential equations from the \rev{sub-Hamiltonian}. Meanwhile we should consider different initial quantum state with distinct expressions of quantum entanglement, which means zero entanglement, maximum entanglement and some entanglement between the minimum and maximum. Further more, here is a linear transformation from the original coefficients as the common bases used widely in quantum information as $\{|00\rangle,\;|01\rangle,\;|10\rangle,\;|11\rangle\}$, and actually I use the bases in this paper as $\{|+0\rangle,\;|+1\rangle,\;|-0\rangle,\;|-1\rangle\}$.

		Based on the considerations above, we consider two classes of initial quantum states with different relations among their coefficients in the mixed basis. Here, the coefficient tuple $(a,b,c,d)$ is ordered according 
		to the mixed basis $\{|+0\rangle,\;|+1\rangle,\;|-0\rangle,\;|-1\rangle\}$ defined above, where $+,-$ denote the eigenstates of $\sigma_x^{(1)}$ for the first qubit, while $0,1$ denote the eigenstates of 
		$\sigma_z^{(2)}$ for the second qubit. The two classes are chosen as 
		\begin{align} \label{eq:firstkindstates}
	          \mathcal{S}_{\mathrm{I}} 
	          = 
	          \Bigg\{& 
	          \left(\sqrt{\frac{1}{2}},0,\sqrt{\frac{1}{2}},0\right), 
	          \left( 
	          \frac{1+\sqrt{3}}{4}, 
	          \frac{\sqrt{3}-1}{4}, 
	          \frac{1+\sqrt{3}}{4}, 
	          -\frac{\sqrt{3}-1}{4} 
	          \right), 
	          \nonumber\\ 
	          & 
	          \left(\frac{1}{2},\frac{1}{2},\frac{1}{2},-\frac{1}{2}\right) 
	          \Bigg\},
        \end{align} 
		and 
		\begin{align} \label{eq:secondkindstates}
			\mathcal{S}_{\mathrm{II}} 
			= 
			\Bigg\{& 
			\left(\sqrt{\frac{1}{2}},\sqrt{\frac{1}{2}},0,0\right), 
			\left(\sqrt{\frac{1}{10}},\sqrt{\frac{2}{10}}, 
			\sqrt{\frac{3}{10}},\sqrt{\frac{4}{10}}\right), 
			\nonumber\\ 
			& 
			\left(\sqrt{\frac{3}{10}},\sqrt{\frac{1}{10}}, 
			\sqrt{\frac{4}{10}},-\sqrt{\frac{2}{10}}\right) 
			\Bigg\}. 
		\end{align}

	The first class is constructed to satisfy the condition 
           \begin{equation}
	           |a(0)|^2=|c(0)|^2,\qquad
	           |b(0)|^2=|d(0)|^2.
           \end{equation}
    More specifically, the corresponding initial states can be chosen in the constrained form
          \begin{equation}
	           c(0)=e^{i\chi}a^*(0),\qquad
	           d(0)=-e^{i\chi}b^*(0),
          \end{equation}
where $\chi$ is an arbitrary phase parameter specified by the initial condition. As demonstrated in Appendix~D, this constrained form is
preserved under the time evolution for any choice of $\chi$, yielding 
          \begin{equation}
         	|a(t)|^2=|c(t)|^2,\qquad
	        |b(t)|^2=|d(t)|^2
          \end{equation}
exactly throughout the dynamics. Moreover, the three states in $\mathcal{S}_{\mathrm{I}}$ are selected to represent three characteristic levels of initial entanglement: zero, intermediate, and maximal entanglement. In particular, these states can be viewed as three points on the one-parameter family 
		\begin{equation} 
			|\psi_\theta(0)\rangle 
			= 
			\frac{\cos\theta}{\sqrt{2}} 
			\left(|+0\rangle+|-0\rangle\right) 
			+ 
			\frac{\sin\theta}{\sqrt{2}} 
			\left(|+1\rangle-|-1\rangle\right), 
			\qquad 
			0\leq\theta\leq\frac{\pi}{4}, 
		\end{equation} 
		for which the concurrence is 
		\begin{equation} 
			C(0)=\sin(2\theta). 
		\end{equation} 
		Accordingly, we choose 
		$\theta=0$, $\pi/12$, and $\pi/4$, yielding 
		$C(0)=0$, $1/2$, and $1$, respectively. The intermediate state is therefore chosen as 
		\begin{equation} 
			|\psi_{\pi/12}(0)\rangle 
			= 
			\frac{1+\sqrt{3}}{4}|+0\rangle 
			+ 
			\frac{\sqrt{3}-1}{4}|+1\rangle 
			+ 
			\frac{1+\sqrt{3}}{4}|-0\rangle 
			- 
			\frac{\sqrt{3}-1}{4}|-1\rangle, 
		\end{equation} 
		which provides a representative state with an intermediate amount of initial entanglement while preserving the same coefficient symmetry as the other two states in  $\mathcal{S}_{\mathrm{I}}$.

		The second class, $\mathcal{S}_{\mathrm{II}}$, is chosen outside this symmetric family and therefore does not generally satisfy $|a(t)|^2=|c(t)|^2$ and $|b(t)|^2=|d(t)|^2$. It thus provides a useful comparison with the constrained dynamics represented by 
		$\mathcal{S}_{\mathrm{I}}$ \rev{and thus we choose the typical initial states here with the corresponding concurrences as 
		\(C=0\) (vanished entangled state), \(C=\sqrt{6}-2)/5\simeq 0.09\) (weakly entangled state), and \(C=(\sqrt{6}+2)/5\simeq 0.89\) (strongly entangled state).} In particular, the first state in $\mathcal{S}_{\mathrm{II}}$ has nonzero coefficients only in one subspace, providing a special case in which the evolution remains confined to that subspace and the concurrence vanishes throughout the dynamics. This case is useful for examining the relation between quantum acceleration and its corresponding bound in the absence of entanglement. The remaining states in $\mathcal{S}_{\mathrm{II}}$ provide more general initial conditions for which the coefficient symmetry of the first class is absent.

		The purpose of these two classes is not to establish a universal one-to-one correspondence between entanglement and the relation between quantum acceleration and its corresponding bound. Rather, they allow us to contrast the general behavior of different initial states with the behavior obtained under a specific symmetry constraint. In the latter case, the initial states are restricted to a one-parameter family, so that the initial entanglement provides a well-defined parameter for characterizing the family. This comparison enables us to investigate whether a more definite relation between entanglement, quantum 
		acceleration, and the corresponding bound can emerge within the constrained subspace, while remaining absent or nonunique for more general initial states.

		\rev{Although we have established an efficient framework to deal with solution of quantum state as $a(t),b(t),c(t),d(t)$ based on Eqs.~\eqref{eq:coupled_ab} and \eqref{eq:solu_treat9} along with different representative initial states introduced above, but the specific type of interaction should be given to get the time-dependent quantum state exactly. Then we can numerically study quantum acceleration and corresponding bound with the formulas showed as Eqs.~\eqref{eq:Quan_accele_1},~\eqref{eq:Quan_accele_2} and \eqref{eq:Forumula_bound}.}
			
	    \rev{Let us briefly remind the research model we use showed in Eq.~\eqref{eq:hamiltonian} which means the Hamiltonian $\mathrm{H}\left( t\right) =		\mathrm{H}_{1}+\mathrm{H}_{2}+\mathrm{H}_{12}(t)$, with the time-dependent interaction term $\mathrm{H}_{12}(t)\overset{\text{def}}{=}J(t)\sigma
		_{x}^{\left( 1\right) }\otimes \sigma _{z}^{\left( 2\right) }$, here we focus on two specific types of interaction for  $J(t)$. These two choices offer complementary physical scenarios: in the first case, the interaction strength grows indefinitely, whereas in the second case, it progressively vanishes.}

		\rev{The first type of interaction is a linearly time-dependent coupling, defined as $J(t)\overset{\text{def}}{=}pt$. Here, the constant $p>0$ determines the sweep rate of the interaction strength and has units of energy per unit time.
		Although the coupling grows indefinitely as time increases, its magnitude remains bounded over any finite time interval. 
		The second type of interaction is a reciprocal-linear coupling, defined as $J\left(t\right) \overset{\text{def}}{=}\frac{p_{1}}{p_{2}+t}$. In this case, the constant $p_{1}>0$ sets the overall strength scale of the profile and has units of energy times time, while $p_{2}>0$ is a time-shift parameter. For $t\geq 0$, this choice ensures that the interaction strength remains finite, decreases monotonically, and approaches zero asymptotically. These two
		coupling profiles are particularly interesting because they lead to analytically tractable, yet physically distinct, classes of time-dependent two-qubit dynamics.} 

		\rev{From a physical standpoint, the first type describes a linearly swept interaction strength, giving rise to avoided-crossing dynamics analogous to those encountered in the Landau-Zener model. It is therefore particularly
		suitable for investigating nonadiabatic transitions, quantum acceleration, and entanglement generation during an interaction sweep. In contrast, the second type describes a decaying longitudinal interaction. It represents a
		transient coupling that progressively weakens, allowing us to investigate how the system approaches the dynamics generated by an asymptotically uncoupled two-qubit Hamiltonian.}

		\rev{From a mathematical standpoint, both types of interactions offer the advantage of analytical tractability. In particular, the probability amplitudes of the evolving two-qubit state can be expressed in terms of well-known special functions. For the linearly time-dependent coupling, the solutions are expressed in terms of confluent hypergeometric functions (equivalently, parabolic cylinder functions), whereas for the reciprocal-linear coupling,	they are expressed in terms of Bessel functions. The corresponding analytical solutions are presented in Appendix~B, and they are essential for our numerical study in this paper.}

\begin{figure}
		\centering
		\subfloat[]{
			\includegraphics[width=0.48\textwidth]{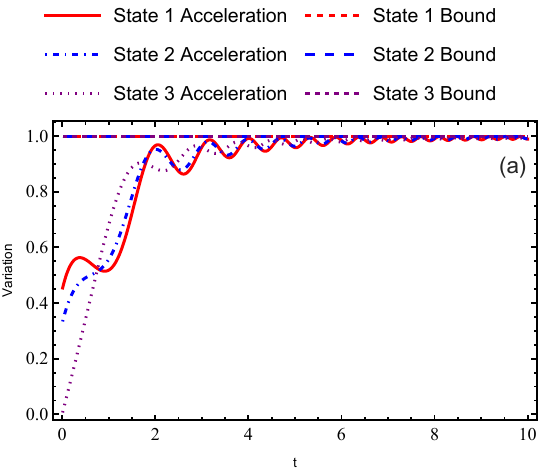}
		}
		\hfill
		\subfloat[]{
			\includegraphics[width=0.48\textwidth]{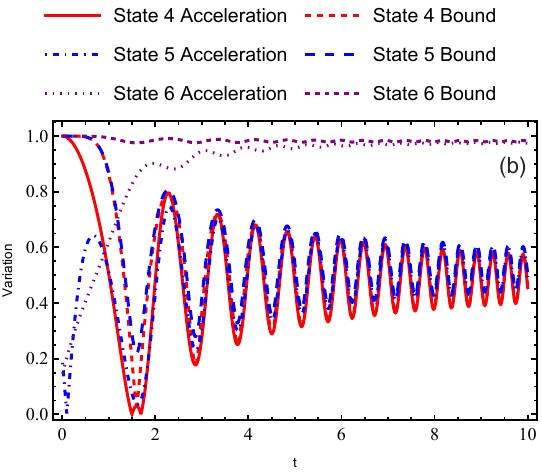}
		}
		\caption{Quantum acceleration and bounds for \(J(t)=pt\) with the system parameters as \(\omega_1=1,\omega_2=2,p=1\). The initial quantum states in the \rev{figure (a)} belong to the type satisfying the condition \(\left|a(t)\right|^2=\left|c(t)\right|^2\) and \(\left|b(t)\right|^2=\left|d(t)\right|^2\); from the formula for the bound we obtain \(\left|\dot J(t)\right|=p=1\) when \(\left|a(t)\right|^2-\left|b(t)\right|^2-\left|c(t)\right|^2+\left|d(t)\right|^2=0\). The states 1, 2, 3 are distinguished by different initial states with initial coefficients \(\left\{\left(\sqrt{\frac{1}{2}},0,\sqrt{\frac{1}{2}},0\right),\left(\frac{1+\sqrt{3}}{4},\frac{\sqrt{3}-1}{4},\frac{1+\sqrt{3}}{4},-\frac{\sqrt{3}-1}{4}\right),\left(\frac{1}{2},\frac{1}{2},\frac{1}{2},-\frac{1}{2}\right)\right\}\) based on the mixed basis we choose. We find that the quantum accelerations all gradually coincide with the bound at 1, although there are some obvious transient processes with large oscillations. For the \rev{figure (b)}, we select three typical initial states, named states 4, 5, 6, with \(\left|a(t)\right|^2-\left|b(t)\right|^2-\left|c(t)\right|^2+\left|d(t)\right|^2 \neq 0\), and they are related to the initial coefficients \(\left\{\left(\sqrt{\frac{1}{2}},\sqrt{\frac{1}{2}},0,0\right),\left(\sqrt{\frac{1}{10}},\sqrt{\frac{2}{10}},\sqrt{\frac{3}{10}},\sqrt{\frac{4}{10}}\right),\left(\sqrt{\frac{3}{10}},\sqrt{\frac{1}{10}},\sqrt{\frac{4}{10}},-\sqrt{\frac{2}{10}}\right)\right\}\). \rev{State 4} and state 5 share basically the same shape for the bounds, and the quantum acceleration of state 4 is directly observed to be the quickest to coincide with the bound; actually, state 4 remains unentangled at all times. Here we also show another kind of variation for the quantum acceleration and bound of state 6, and there is still a clear process of coinciding with the bound, which is a universal rule observed here.}
		\label{fig:J1acceleration_bounds}
	\end{figure}

		Firstly, we consider interaction as $J(t)=p t$ and show this variations of quantum acceleration and bound in the \rev{Fig.~\ref{fig:J1acceleration_bounds}}. From the theoretical analysis, we have known the value of bound is $p$ based on the condition as $\left|a(t)\right|^2-\left|b(t)\right|^2-\left|c(t)\right|^2+\left|d(t)\right|^2=0$ for the initial quantum state of first class and thus the left one of \rev{Fig.~\ref{fig:J1acceleration_bounds}} show it clearly and here we take the parameters here as $\omega_1=1,\omega_2=2,p=1$. We can find there are some transient processes for different initial states and then all are close to the bound gradually. As the second class of initial quantum states have not the condition for $\left|a(t)\right|^2=\left|c(t)\right|^2$, and $\left|b(t)\right|^2=\left|d(t)\right|^2$ and thus the bound can not be $p$ and we show two typical variations of bound in the right one of \rev{Fig.~\ref{fig:J1acceleration_bounds}} and quantum acceleration still can gradually converge to bound. As the solutions for $a(t),b(t),c(t),d(t)$ include confluent hypergeometric function and Bessel function, \rev{thus} asymptotic behavior of these special functions and related derivatives should be accountable for this expression. For simplicity, we directly call these quantum states originated from six initial states as state \(1,2,3,4,5,6\). We should keep \rev{in} mind \rev{what} the features of these initial quantum states are \rev{and, thus,} corresponding comparisons for different expressions of quantum accelerations and bounds \rev{matter} here.

\begin{figure}[htbp]
			\centering
			\includegraphics[width=0.7\textwidth]{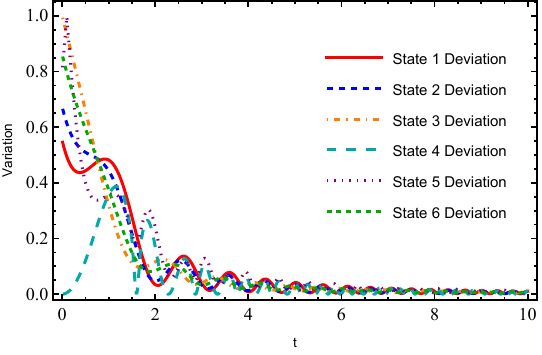}
			\caption{Differences between the bounds and quantum accelerations are shown from state 1 to 6 used in the \rev{Fig.~1} for \(J(t)=pt\) with the system parameters as \(\omega_1=1,\omega_2=2,p=1\). There are no large distinctions except for the situation for state 4, which shows oscillations that gradually decrease, and we notice that state 4 \rev{does not} have entanglement at all times.}
			\label{fig: J1deviation_all} 
		\end{figure}

\begin{figure}[htbp]
			\centering
			\includegraphics[width=0.85\textwidth]{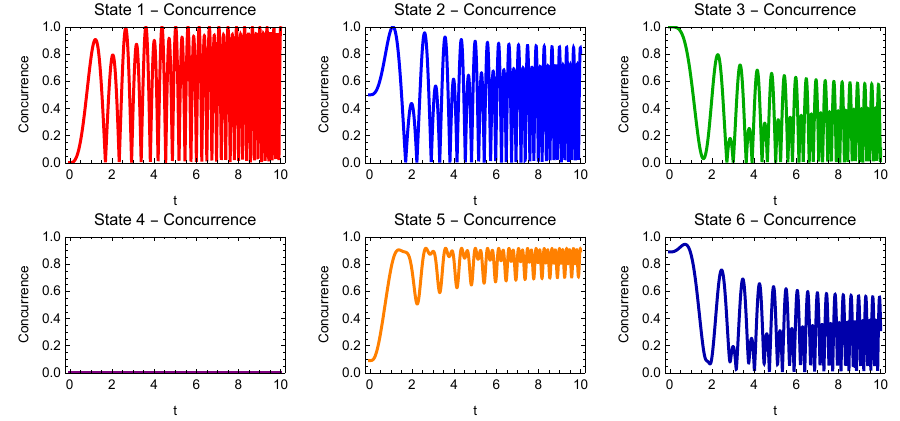}
			\caption{Concurrences from state 1 to 6 are shown for \(J(t)=pt\) with the system parameters as \(\omega_1=1,\omega_2=2,p=1\). Except for state 4, which has a zero value without quantum entanglement, all other situations oscillate over time, which is an important feature of entanglement for \(J(t)=pt\).}
			\label{fig:J1concurrence_all} 
		\end{figure}

		From the right one of \rev{Fig.~\ref{fig:J1acceleration_bounds}}, we can find state 4 and state 5 oscillate with similar bound, and actually state 4 just evolves in the subspace but expressions of quantum accelerations and bounds share the similarity. The reason can be seen in the Appendix C\rev{.} Another important observation is that quantum acceleration quickly reconciles with bound for state 4, and this situation is for disappearance of quantum entanglement as the evolution of wave-function only is in the one subspace. It gives the hint that less entanglement could increase quantum acceleration, and thus we compute the deviation from quantum acceleration to bound with $D(t)=\Delta\!\left(\dot H(t)\right)-\left|\frac{d\,\Delta H(t)}{dt}\right|$, $D(t)$ thus is the deviation and actually we show the variations corresponding to all states we choose in the \rev{Fig.~\ref{fig: J1deviation_all}} and also compute the concurrences in the \rev{Fig.~\ref{fig:J1concurrence_all}} to find the likely correlation between the quantum entanglement and deviation. From the direct observation, the distinctions among different deviations are not very obvious except the case of state 4 with the evolution of quantum state all set in one subspace.

\begin{figure}[htbp]
     	\centering
     	
        \subfloat[]{
        	\includegraphics[width=0.48\textwidth]{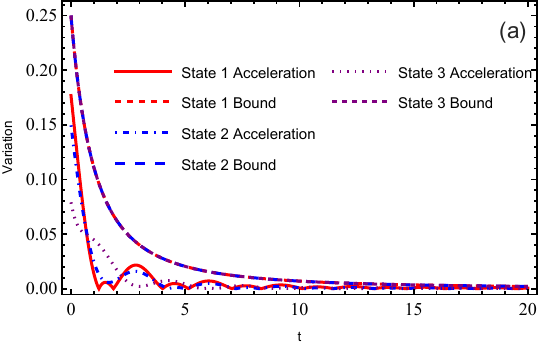}
        }
        \hfill
        \subfloat[]{
        	\includegraphics[width=0.48\textwidth]{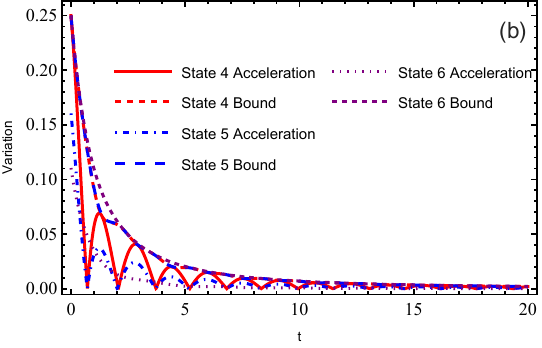}
        }
        
     	\caption{Quantum acceleration and bounds for \(J(t)=p_1/(p_2+t)\) with the system parameters as \(\omega_1=1,\omega_2=2,p_1=1,p_2=2\). The initial quantum states as states 1, 2, 3 in the \rev{figure (a)} belong to the type satisfying the condition \(\left|a(t)\right|^2=\left|c(t)\right|^2\) and \(\left|b(t)\right|^2=\left|d(t)\right|^2\); from the formula for the bound we get \(\left|\dot J(t)\right|=p_1/(p_2+t)^2\) when \(\left|a(t)\right|^2-\left|b(t)\right|^2-\left|c(t)\right|^2+\left|d(t)\right|^2=0\). The states 1, 2, 3 are distinguished by different initial states in terms of coefficients \(\left\{\left(\sqrt{\frac{1}{2}},0,\sqrt{\frac{1}{2}},0\right),\left(\frac{1+\sqrt{3}}{4},\frac{\sqrt{3}-1}{4},\frac{1+\sqrt{3}}{4},-\frac{\sqrt{3}-1}{4}\right),\left(\frac{1}{2},\frac{1}{2},\frac{1}{2},-\frac{1}{2}\right)\right\}\) based on the mixed basis we choose. It is reasonable to find that all the quantum accelerations are well \rev{below} the corresponding common bound and gradually tend to zero as the bound decreases according to \(p_1/(p_2+t)^2\) with \(p_1=1,p_2=2\). For the right side of the figure, \rev{we} select three typical initial states as states 4, 5, 6 with \(\left|a(t)\right|^2-\left|b(t)\right|^2-\left|c(t)\right|^2+\left|d(t)\right|^2 \neq 0\), and they are related to the initial coefficients \(\left\{\left(\sqrt{\frac{1}{2}},\sqrt{\frac{1}{2}},0,0\right),\left(\sqrt{\frac{1}{10}},\sqrt{\frac{2}{10}},\sqrt{\frac{3}{10}},\sqrt{\frac{4}{10}}\right),\left(\sqrt{\frac{3}{10}},\sqrt{\frac{1}{10}},\sqrt{\frac{4}{10}},-\sqrt{\frac{2}{10}}\right)\right\}\). \rev{State 4} and state 5 share basically the same bound from our direct observation, and they also share a similar oscillation shape for the quantum acceleration. We notice that the highest points of the oscillations for the quantum acceleration of state 4 can coincide with the bound, \rev{which} means the condition for the quantum acceleration to take the bound value is satisfied at these times. There is another kind of variation for the quantum acceleration and bound of state 6, and there is still a clear process of coinciding with the bound, which is a universal rule observed here.}
     	\label{fig:J2acceleration_bounds} 
     \end{figure}

		For the situation as $J(t)=p_1/(p_2+t)$, we study quantum acceleration and bound with the same procedure of  \revmath{$J(t)=p t$} as well as same selected initial quantum states. Here we fix the system parameters as  $\omega_1=1,\omega_2=2,p_1=1,p_2=2$ to find typical expressions of quantum acceleration and related bound. \rev{Firstly}, we find state 1,2,3 all form the same bound in the left side of \rev{Fig.~\ref{fig:J2acceleration_bounds}} although there are different for the initial states and it is easy to understand as $\left|a(t)\right|^2-\left|b(t)\right|^2-\left|c(t)\right|^2+\left|d(t)\right|^2=0$ and then bound is only relied on the absolute value of derivative of $J(t)=p_1/(p_2+t)$. From the right side of \rev{Fig.~\ref{fig:J2acceleration_bounds}}, we can notice state 4 and 5 basically form a common bound although state 4 only have the evolution in the subspace. This situation is the same kind that have been observed previously for $J(t)=p t)$ in terms of the same state 4 and 5 in the \rev{Fig.~\ref{fig:J1acceleration_bounds}}. So, it is a universal rule which has been understood rigorously with the mathematical derivations in the Appendix C.

\begin{figure}[htbp]
        	\centering
        	\includegraphics[width=0.7\textwidth]{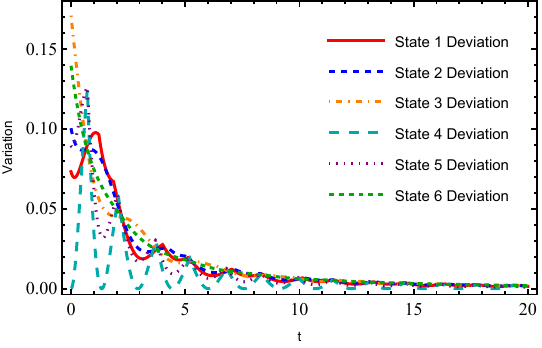}
        	\caption{Differences between the bounds and quantum accelerations are shown from state 1 to 6 for \(J(t)=p_1/(p_2+t)\) with the system parameters as \(\omega_1=1,\omega_2=2,p_1=1,p_2=2\). There are no large distinctions except for the situation for state 4, which shows oscillations that gradually decrease, and we notice that state 4 \rev{does not} have entanglement at all times.}
        	\label{fig: J2deviation_all}
        \end{figure}

\begin{figure}[htbp]
			\centering
			\includegraphics[width=0.85\textwidth]{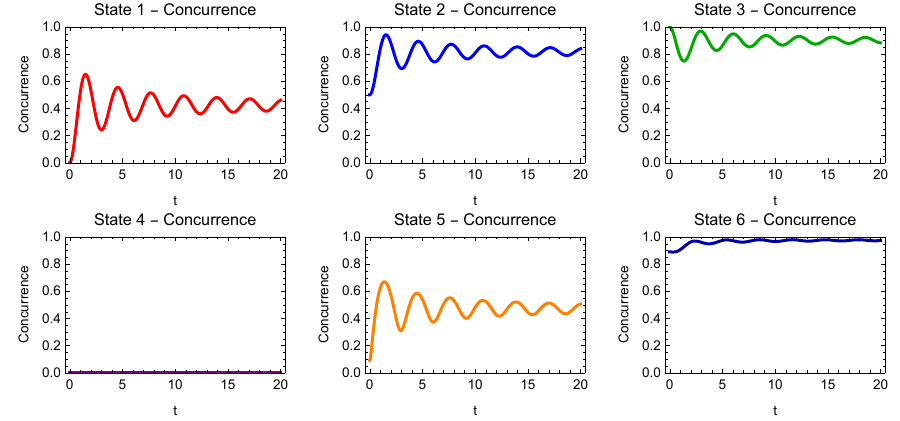}
			\caption{Concurrences from state 1 to 6 are shown for \(J(t)=p_1/(p_2+t)\) with the system parameters as \(\omega_1=1,\omega_2=2,p_1=1,p_2=2\). Except for state 4, which has a zero value without quantum entanglement, the other situations corresponding to different initial states all show oscillations of concurrence that gradually decrease, and then each concurrence tends to converge to some fixed value, which is called freezing entanglement, as the interaction term \(J(t)\) decreases monotonously over time.}
			\label{fig:J2concurrence_all}
		\end{figure}

		Further more, we still find the unique situation of the state 4 quite different from other cases seen clearly in the \rev{Fig.~\ref{fig: J2deviation_all}} for deviation of quantum acceleration from corresponding bound, and this situation as oscillation decreased gradually is also very similar to the expression of state 4 for $J(t)=p t)$ in the \rev{Fig.~\ref{fig: J1deviation_all}}. Thus vanished entanglement all the time for state 4 could be accountable for that, and further more this quantum acceleration of state 4 itself seen in the right side of \rev{Fig.~\ref{fig:J2acceleration_bounds}} can also oscillate and the peaks of oscillation exactly coincide with the bound,and this situation can be understood by the tight bond condition of an equivalent qubit \rev{\cite{cafaro2024}}. Actually we analytically derive distinct expressions of quantum acceleration and their corresponding bounds for a given initial quantum state under different coefficient settings, \rev{which can be seen clearly in the Appendix E}. Further more, we notice the oscillations of state 4 and 5 for quantum accelerations have the same pace seen clearly in the right side of \rev{Fig.~\ref{fig:J2acceleration_bounds}} and this kind of situation also can be seen in the right side of \rev{Fig.~\ref{fig:J1acceleration_bounds}} for $J(t)=p t$. It also shows that there are not obvious distinctions for deviation of quantum acceleration from the corresponding bound except for the situation of State 4 with quantum entanglement vanished all the time and they are showed clearly in the \rev{Fig.~\ref{fig: J2deviation_all}}. \rev{This} kind of situation also has been found in the \rev{Fig.~\ref{fig: J1deviation_all}} for $J(t)=p t$. Variations of concurrences are also computed in the \rev{Fig.~\ref{fig:J2concurrence_all}} and it seems the deviation of quantum acceleration from corresponding bound does not have strong correlation with expression of entanglement. It is also very similar to previous investigation for $J(t)=p t$ seen in the \rev{Fig.~\ref{fig:J1concurrence_all}}.

	Although there does not appear to be a strong relation between concurrence and quantum acceleration along with time in terms of direct expressions we show, we can characterize this possible role of quantum entanglement in the relation between quantum acceleration and related bound by evaluating the overall proximity obtained from ratio of time integral of quantum acceleration with time integral of corresponding bound with the suitable common time scale. From the numerical observation, we find time scale can be selected as $\tau=10$ for $J(t)=pt$ and $\tau=20$ for $J(t)=p_1/(p_2+t)$. As we find quantum acceleration always gradually coincide with corresponding bound and then these time scales can basically guarantee quantum acceleration enters the overlapping region for all different initial quantum states. One can also find these expressions in \rev{Figs.~\ref{fig: J1deviation_all} and \ref{fig: J2deviation_all}}. Based on our consideration, we introduce a quantity to quantify overall proximity between quantum acceleration and related bound as $\frac{\overline{\alpha}}{\overline{B}}$. \rev{Actually} the time scale for getting the average value is the same for quantum acceleration $\alpha$ and corresponding bound $B$ and it is the ratio between two areas constrained with the curves of quantum acceleration and corresponding bound.

\begin{figure}[htbp]
			\centering
			\includegraphics[width=0.85\textwidth]{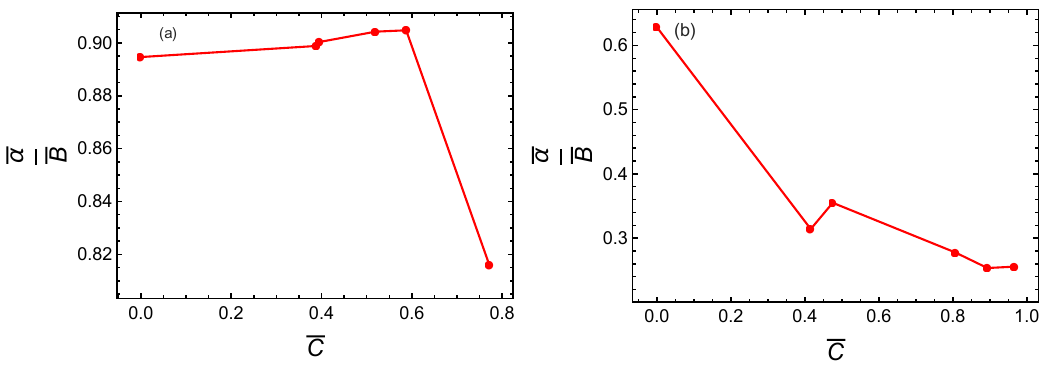}
			\caption{Illustration for the variation of \(\frac{\overline{\alpha}}{\overline{B}}\) with \(\overline{C}\) for all six initial states, where \(\overline{C}\) represents the average value of concurrence and \(\frac{\overline{\alpha}}{\overline{B}}\) represents the closeness of the quantum acceleration to the corresponding bound as a whole; \(\overline{\alpha}\) is taken as the average quantum acceleration and \(\overline{B}\) as the average bound over time. Sub-figure (a) is for the interaction form \(J(t)=pt\), and sub-figure (b) is for the interaction form \(J(t)=p_1/(p_2+t)\). For \(J(t)=pt\), the system parameters are \(\omega_1 = 1, \omega_2 = 2, p = 1\), and the averaging is performed over the time scale \(\tau = 10\). For \(J(t)=p_1/(p_2+t)\), the system parameters are \(\omega_1 = 1, \omega_2 = 2, p_1 = 1, p_2 = 2\), and the averaging is performed over the time scale \(\tau = 20\). Actually, we reorder the average concurrence from small to large without paying particular attention to the original order from initial state 1 to 6, which means we really want to find the correlation between quantum entanglement and the approaching extent of the acceleration to the bound. Here we use six different typical initial quantum states tentatively to find the tendency, and actually the variation is complicated without a clear common rule, but it seems that sufficiently small entanglement could lead to a high degree of approaching the bound.}
			\label{fig:Average_CD}
		\end{figure}

	 Then we get the variation of $\frac{\overline{\alpha}}{\overline{B}}$ with $\overline{C}$ for all six initial states where $\overline{C}$ represents average value of concurrence. We let the value of $\overline{C}$ vary with the increasing order and want to find the likely good rule for the relation \rev{between 	 $\frac{\overline{\alpha}}{\overline{B}}$ and $\overline{C}$}.  But it seems there is not good rule and the variations are irregular, which are showed in the \rev{Fig.~\ref{fig:Average_CD}}, and there are different expressions for interaction terms as $J(t)=pt$ and $J(t)=p_1/(p_2+t)$ which can be seen clearly in the sub-figure(a)and(b). What we notice is the special expression for $\overline{C}=0$ as actually there is not entanglement for $(\sqrt{\frac{1}{2}},\sqrt{\frac{1}{2}},0,0)$ and thus $\frac{\overline{\alpha}}{\overline{B}}$ always show the high value, which means overall proximity between quantum acceleratiomn and related bound could be expected with sufficient small entanglement. Meanwhile this complicated variations \rev{actually agree with our theoretical analysis. It seems that there is no simple and unique effect of entanglement on the degree of proximity between the quantum acceleration and its bound.}

		These theoretical analysis and numerical investigation let us to consider the problem more closely and want to see whether there is some rule for particular setting of initial quantum states. Here we want to parameterize the initial quantum states with just one parameter and also consider the normalization of wave-function, and then we can consider two cases for our investigation. The corresponding settings of initial quantum state can be showed as  $a(0)=cos(\theta),b(0)=0,c(0)=0,d(0)=sin(\theta)$ as well as $a(0)=cos(\theta),b(0)=0,c(0)=sin(\theta),d(0)=0$. For simplicity, we can call these setting with the names as first kind and second kind of initial states. Then we change the angle $\theta$ selected uniformly from $0$ to $\pi/4$ and want to investigate the different variations of $\frac{\overline{\alpha}}{\overline{B}}$ with $\overline{C}$ for interaction forms of $J(t)$ as $J(t)=pt$ and $J(t)=p_1/(p_2+t)$. Here we still emphasize that $\overline{\alpha}$, $\overline{B}$, and $\overline{C}$ denote the time‑averaged quantum acceleration, bound, and concurrence over identical time intervals respectively. \rev{It is necessary to specify the time scale used to obtain the averaged value.}

\begin{figure}[htbp]
		\centering
		
		\includegraphics[width=0.45\textwidth]{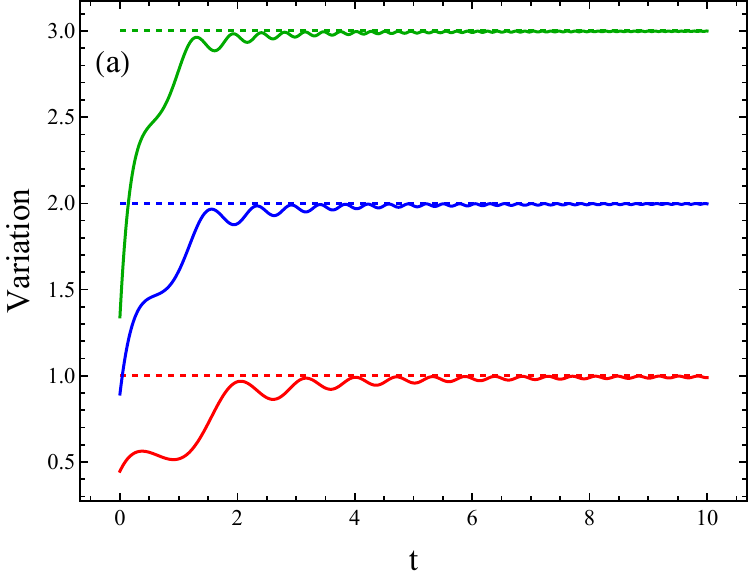}
		\includegraphics[width=0.45\textwidth]{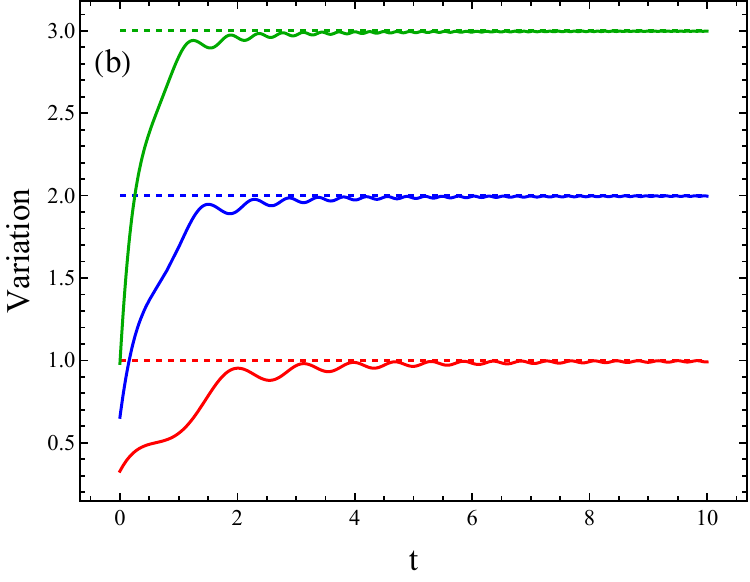}
		
		\vspace{0.25cm}
		
		\includegraphics[width=0.45\textwidth]{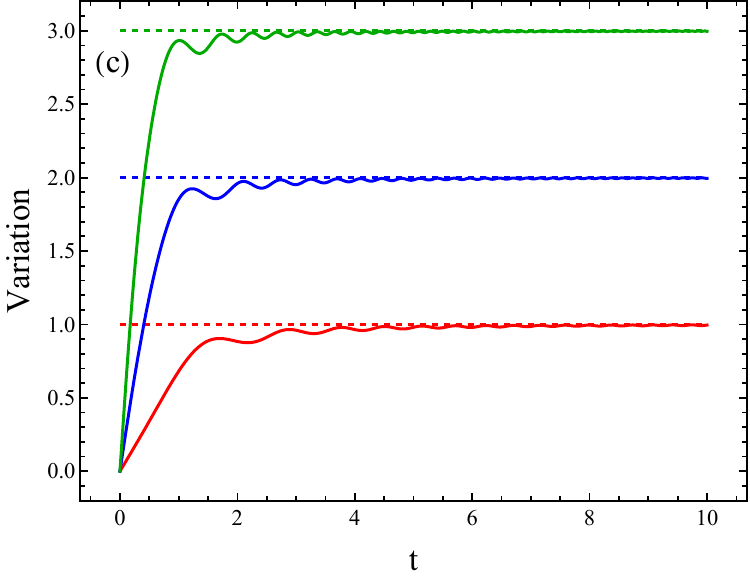}
		\includegraphics[width=0.45\textwidth]{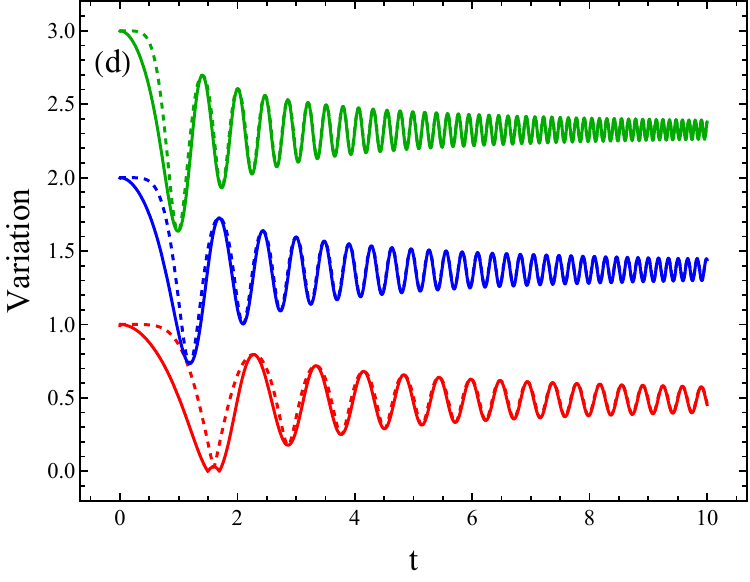}
		
		\vspace{0.25cm}
		
		\includegraphics[width=0.45\textwidth]{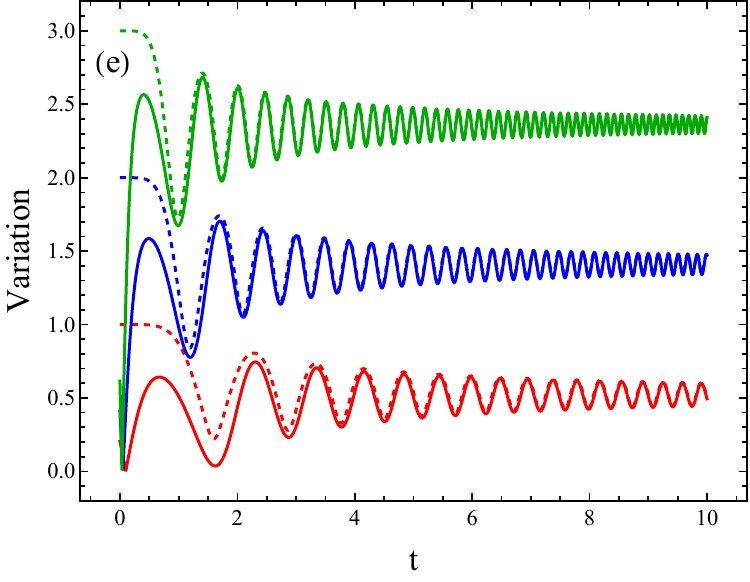}
		\includegraphics[width=0.45\textwidth]{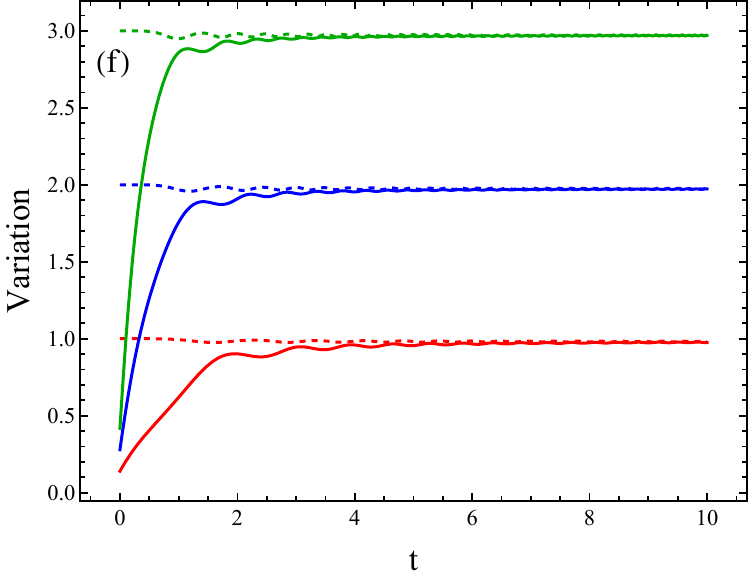}
		
		\caption{Quantum accelerations and corresponding bounds stemming from six typical different initial states are shown with fixed system parameters as \(\omega_1=1,\omega_2=2\) for \(J(t)=pt\) with \(p=1,2,3\) respectively, where sub-figures (a), (b), and (c) are for the initial states with the coefficients \(\left\{\left(\sqrt{\frac{1}{2}},0,\sqrt{\frac{1}{2}},0\right),\left(\frac{1+\sqrt{3}}{4},\frac{\sqrt{3}-1}{4},\frac{1+\sqrt{3}}{4},-\frac{\sqrt{3}-1}{4}\right),\left(\frac{1}{2},\frac{1}{2},\frac{1}{2},-\frac{1}{2}\right)\right\}\) leading to \(\left|a(t)\right|^2-\left|b(t)\right|^2-\left|c(t)\right|^2+\left|d(t)\right|^2=0\), and sub-figures (d), (e), and (f) are for the initial states with the coefficients \(\left\{\left(\sqrt{\frac{1}{2}},\sqrt{\frac{1}{2}},0,0\right),\left(\sqrt{\frac{1}{10}},\sqrt{\frac{2}{10}},\sqrt{\frac{3}{10}},\sqrt{\frac{4}{10}}\right),\left(\sqrt{\frac{3}{10}},\sqrt{\frac{1}{10}},\sqrt{\frac{4}{10}},-\sqrt{\frac{2}{10}}\right)\right\}\) leading to \(\left|a(t)\right|^2-\left|b(t)\right|^2-\left|c(t)\right|^2+\left|d(t)\right|^2\neq 0\). \rev{The red, blue, and green lines correspond to \(p=1, 2, 3\), respectively; in each color, the dashed line represents the bound and the solid line represents the quantum acceleration.} These bounds in sub-figures (a), (b), and (c) are all \(1,2,3\), respectively, and the bounds in sub-figures (d), (e), and (f) all begin to deviate from the respective former bounds \(1,2,3\) over time, and some similarities are shared by the respective bounds in sub-figures (d) and (e). Actually, one can also find that the bounds in sub-figure (f) gradually form fixed values although deviating from the fixed bounds in sub-figures (a), (b), and (c). There is a common feature that all the accelerations can gradually reconcile with the corresponding bounds over time, independently of different initial quantum states. Meanwhile, one can find that the processes to enter the overlapping fields for all the quantum accelerations can be shortened with the system parameter \(p\) increasing; \rev{thus}, a tight bound could be expected by omitting the very initial part of time evolution if large \(p\) can be given.}
		\label{fig:J1_states}
	\end{figure}

\begin{figure}[htbp]
		\centering
		
		\includegraphics[width=0.45\textwidth]{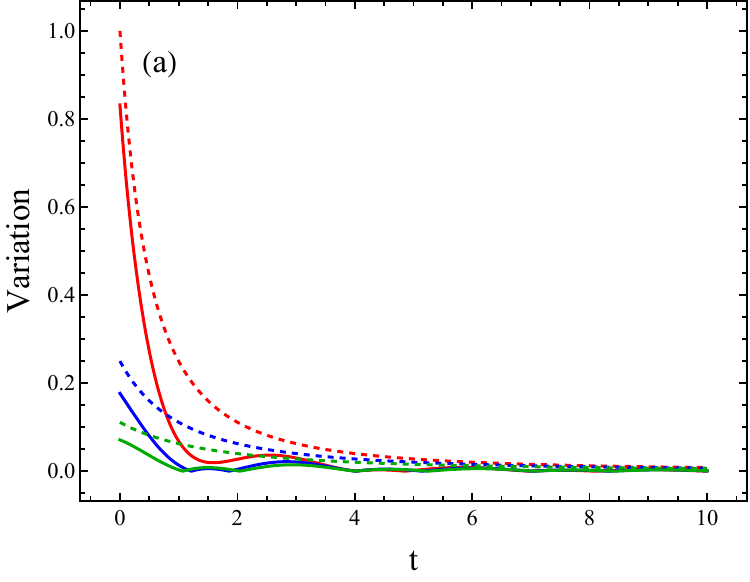}
		\includegraphics[width=0.45\textwidth]{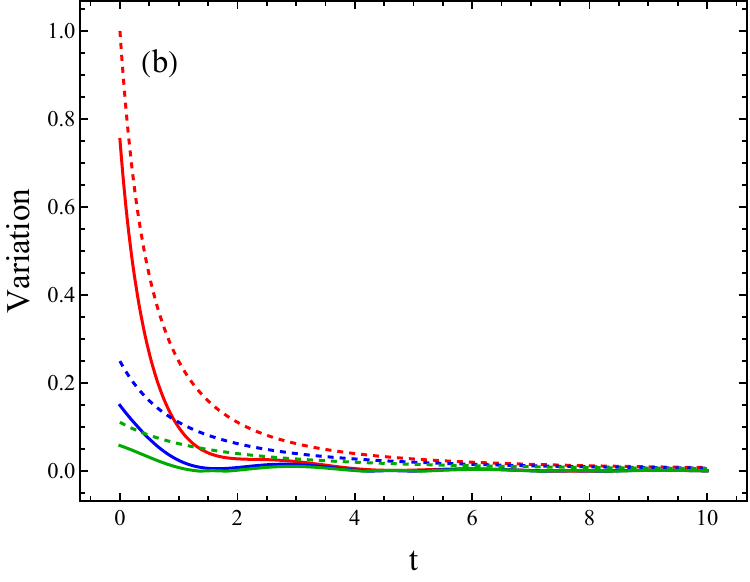}
		
		\vspace{0.25cm}
		
		\includegraphics[width=0.45\textwidth]{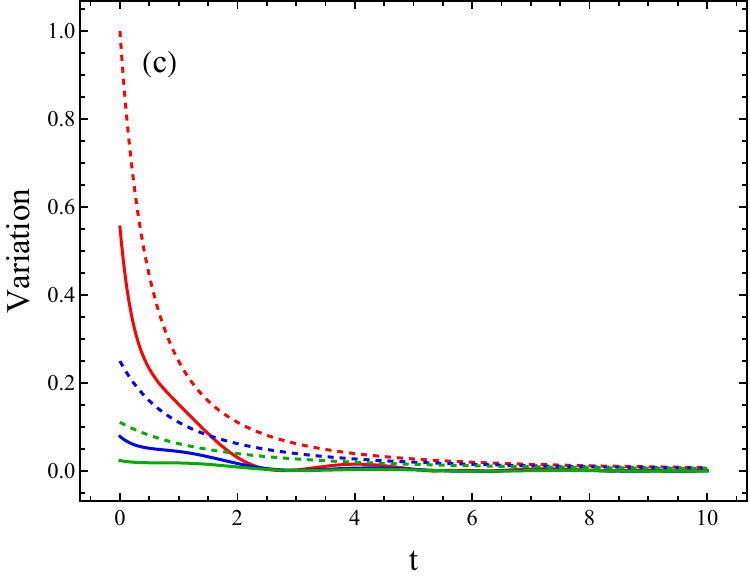}
		\includegraphics[width=0.45\textwidth]{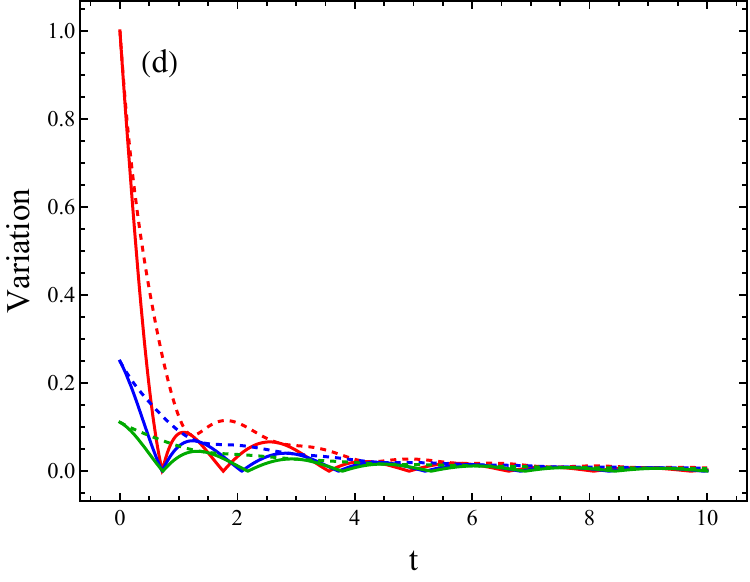}
		
		\vspace{0.25cm}
		
		\includegraphics[width=0.45\textwidth]{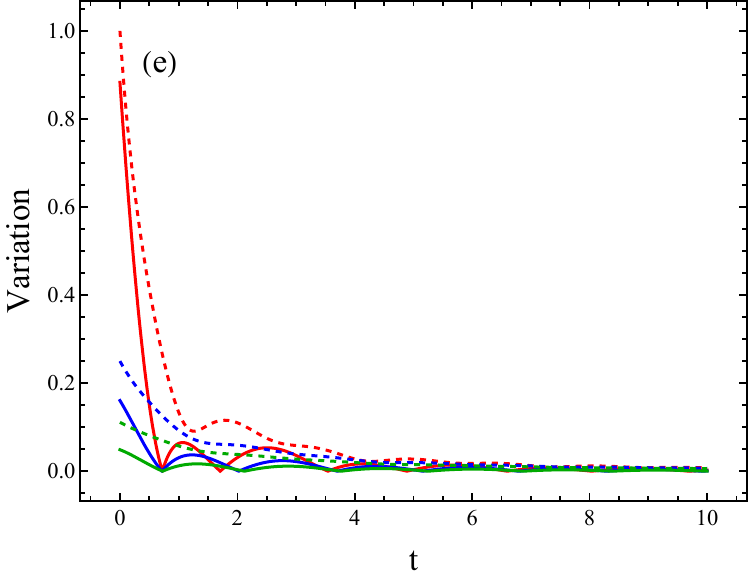}
		\includegraphics[width=0.45\textwidth]{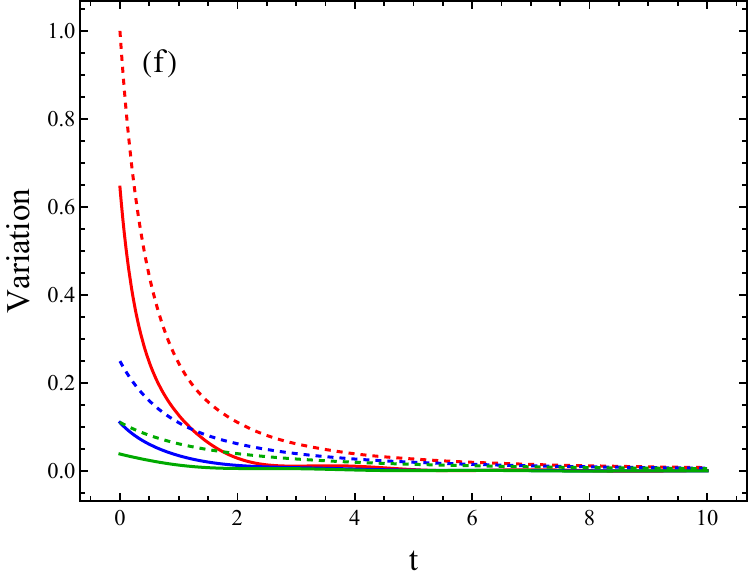}
		
		\caption{Quantum accelerations and corresponding bounds stemming from six typical different initial states are shown with fixed system parameters as \(\omega_1=1,\omega_2=2\) for \(J(t)=p_1/(p_2+t)\) with \(p_2=1, 2, 3\) but fixed \(p_1=1\) respectively. The setting of sub-figures is the same as in Fig.~9, where sub-figures (a), (b), and (c) are for the respective initial states with the coefficients \(\left\{\left(\sqrt{\frac{1}{2}},0,\sqrt{\frac{1}{2}},0\right),\left(\frac{1+\sqrt{3}}{4},\frac{\sqrt{3}-1}{4},\frac{1+\sqrt{3}}{4},-\frac{\sqrt{3}-1}{4}\right),\left(\frac{1}{2},\frac{1}{2},\frac{1}{2},-\frac{1}{2}\right)\right\}\) leading to \(\left|a(t)\right|^2-\left|b(t)\right|^2-\left|c(t)\right|^2+\left|d(t)\right|^2=0\), and sub-figures (d), (e), and (f) are for the respective initial states with the coefficients \(\left\{\left(\sqrt{\frac{1}{2}},\sqrt{\frac{1}{2}},0,0\right),\left(\sqrt{\frac{1}{10}},\sqrt{\frac{2}{10}},\sqrt{\frac{3}{10}},\sqrt{\frac{4}{10}}\right),\left(\sqrt{\frac{3}{10}},\sqrt{\frac{1}{10}},\sqrt{\frac{4}{10}},-\sqrt{\frac{2}{10}}\right)\right\}\) leading to \(\left|a(t)\right|^2-\left|b(t)\right|^2-\left|c(t)\right|^2+\left|d(t)\right|^2\neq 0\). \rev{The red, blue, and green lines correspond to \(p_2=1, 2, 3\), respectively; in each color, the dashed line represents the bound and the solid line represents the quantum acceleration.} The bounds shown in sub-figures (a), (b), and (c) decay smoothly with the same shape subject to the bound formula \(\dfrac{p_1}{(p_2 + t)^2} \sqrt{1 - \left(|a|^2 - |b|^2 - |c|^2 + |d|^2\right)^2}\), and actually the bounds shown in sub-figure (f) seem to decay smoothly very similarly to the former bounds, which means \(\dfrac{p_1}{(p_2 + t)^2}\) could dominate the decay processes. There are similar expressions for the respective bounds in sub-figures (d) and (e), although they come from different initial states. With \(p_2\) increased, we cannot find an obvious tendency for the quantum accelerations to get closer to the corresponding bounds; \rev{therefore}, a tight bound cannot be expected for \(p_2\) increasing with \(p_1\) fixed, independently of all the initial quantum states we choose.}
		\label{fig:J2fixp1_states}
	\end{figure}

\begin{figure}[htbp]
		\centering
		
		\includegraphics[width=0.45\textwidth]{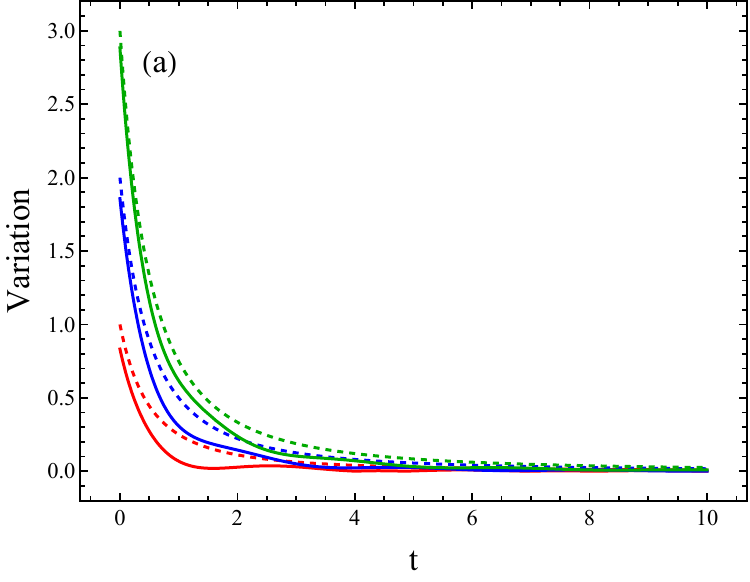}
		\includegraphics[width=0.45\textwidth]{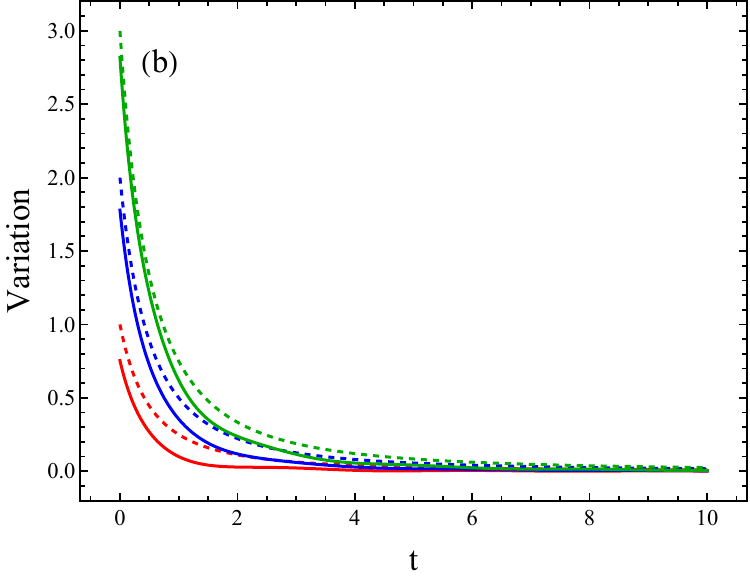}
		
		\vspace{0.25cm}
		
		\includegraphics[width=0.45\textwidth]{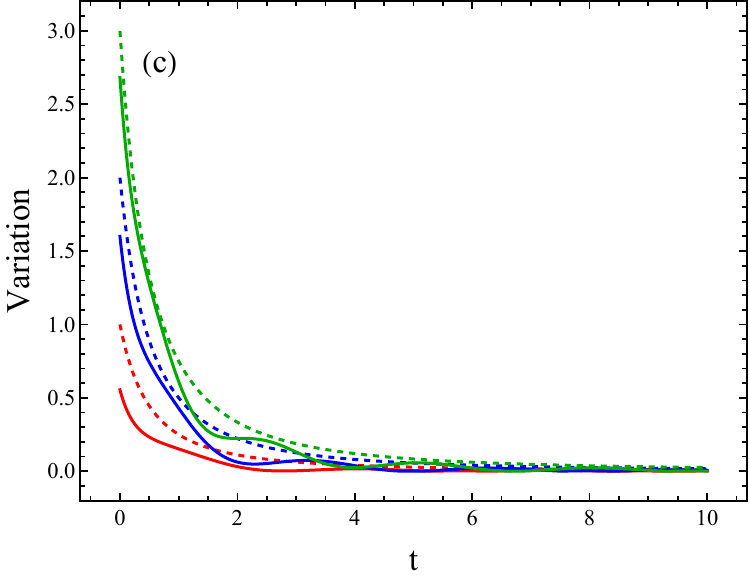}
		\includegraphics[width=0.45\textwidth]{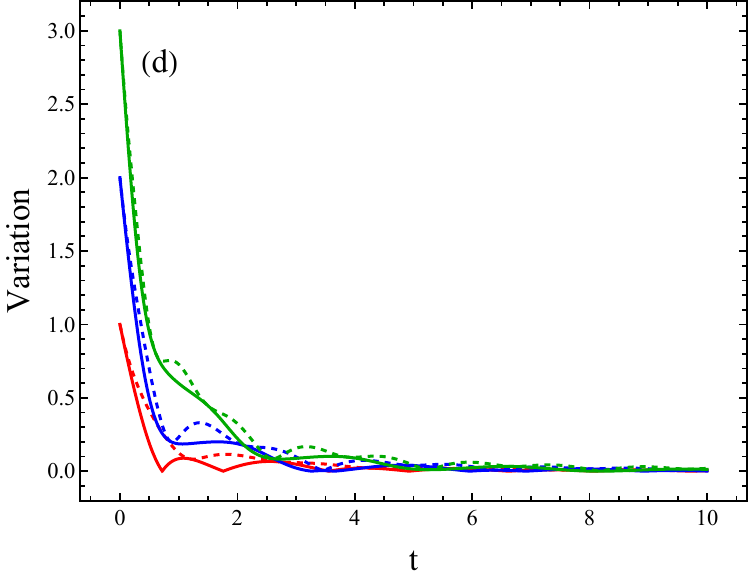}
		
		\vspace{0.25cm}
		
		\includegraphics[width=0.45\textwidth]{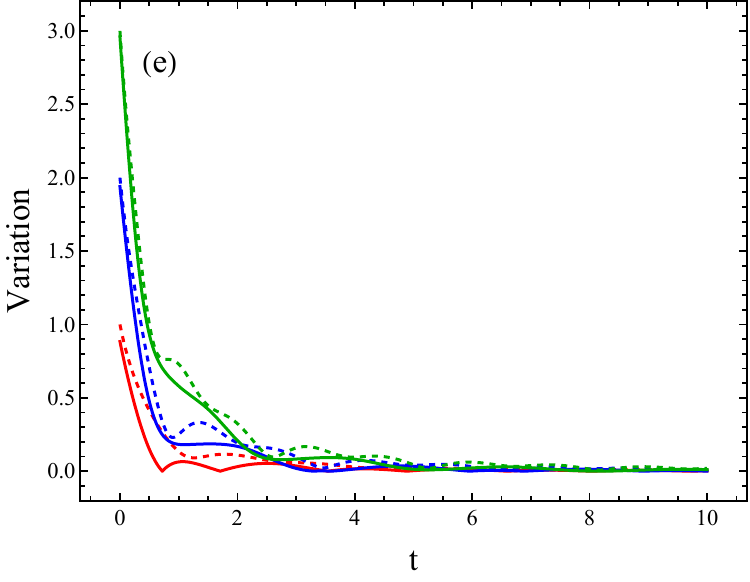}
		\includegraphics[width=0.45\textwidth]{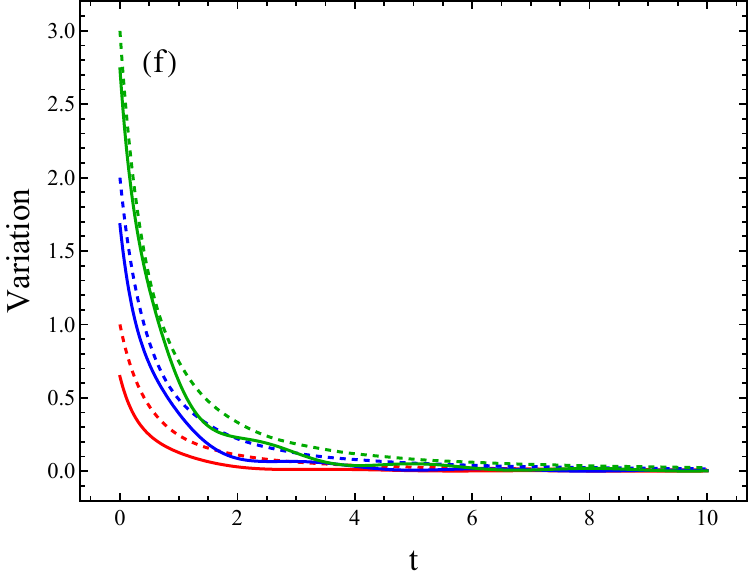}
		
		\caption{Quantum accelerations and corresponding bounds stemming from six typical different initial states are shown with fixed system parameters as \(\omega_1=1,\omega_2=2\) for \(J(t)=p_1/(p_2+t)\) with \(p_1=1,2,3\) but fixed \(p_2=1\) respectively. The setting of sub-figures is the same as in Figs.~9 and 10, where sub-figures (a), (b), and (c) are for the respective initial states with the coefficients \(\left\{\left(\sqrt{\frac{1}{2}},0,\sqrt{\frac{1}{2}},0\right),\left(\frac{1+\sqrt{3}}{4},\frac{\sqrt{3}-1}{4},\frac{1+\sqrt{3}}{4},-\frac{\sqrt{3}-1}{4}\right),\left(\frac{1}{2},\frac{1}{2},\frac{1}{2},-\frac{1}{2}\right)\right\}\) leading to \(\left|a(t)\right|^2-\left|b(t)\right|^2-\left|c(t)\right|^2+\left|d(t)\right|^2=0\), and sub-figures (d), (e), and (f) are for the respective initial states with the coefficients \(\left\{\left(\sqrt{\frac{1}{2}},\sqrt{\frac{1}{2}},0,0\right),\left(\sqrt{\frac{1}{10}},\sqrt{\frac{2}{10}},\sqrt{\frac{3}{10}},\sqrt{\frac{4}{10}}\right),\left(\sqrt{\frac{3}{10}},\sqrt{\frac{1}{10}},\sqrt{\frac{4}{10}},-\sqrt{\frac{2}{10}}\right)\right\}\) leading to \(\left|a(t)\right|^2-\left|b(t)\right|^2-\left|c(t)\right|^2+\left|d(t)\right|^2\neq 0\). \rev{The red, blue, and green lines correspond to \(p_1=1, 2, 3\), respectively; in each color, the dashed line represents the bound and the solid line represents the quantum acceleration.} The bounds shown in sub-figures (a), (b), and (c) decay smoothly with the same shape subject to the bound formula \(\dfrac{p_1}{(p_2 + t)^2} \sqrt{1 - \left(|a|^2 - |b|^2 - |c|^2 + |d|^2\right)^2}\), and actually the bounds shown in sub-figure (f) seem to decay smoothly very similarly to the former bounds, which means \(\dfrac{p_1}{(p_2 + t)^2}\) could dominate the decay processes. There are similar expressions for the respective bounds in \rev{sub-figures (d) and (e)}, although they come from different initial states. With \(p_1\) increased, we can find an obvious tendency for the quantum accelerations to get closer to the corresponding bounds; \rev{therefore}, a tight bound can be expected for \(p_1\) increasing with \(p_2\) fixed, independently of all the initial quantum states we choose.}
		\label{fig:J2fixp2_states}
	\end{figure}

		\rev{For the interaction $J(t)=pt$, we can take the time scale to calculate $\overline{\alpha}$, $\overline{B}$, and $\overline{C}$ as $\tau=10$, which has been widely supported by our extensive numerical investigation: the time at which the quantum acceleration deviates from the corresponding bound shortens as $p$ increases (as shown later in Fig.~\ref{fig:J1_states}), and is also far shorter than $\tau=10$ (as clearly seen in Fig.~\ref{fig:J1acceleration_bounds}).} For the interaction as $J(t)=p_1/(p_2+t)$, we can consider the time scale with some simple derivation. Firstly, we can consider the time for bound of quantum acceleration to decay to the 1\% of its very initial value and meanwhile we just can only consider the bound with the condition as $\left|a(t)\right|^2-\left|b(t)\right|^2 -\left|c(t)\right|^2+\left|d(t)\right|^2=0$ leading to $B(t)=\dfrac{p_1}{(p_2 + t)^2}$, where $B(t)$ represents the bound evolved with time. So, we can have the simple expressions like this:  
		
		\begin{equation}
			\frac{p_1}{(p_2 +t)^2}
			= \frac{1}{100} \frac{p_1}{(p_2)^2}
			\label{eq:P2Timescaleformula}
		\end{equation}
		Therefore, we can get
		
		\begin{equation}
			t
			=9 p_2\rev{,}
			\label{eq:P2threshold}
		\end{equation}
		where $t$ is the time to let the bound decay to the 1\% of its original value. It means we can safely ascertain that any time larger than this threshold can be effectively used to get the essential information about the extent of quantum acceleration to approach corresponding bound with related $p_2$ changed. Along with this consideration, we can then take this time scale as:  
		\begin{equation}
			\tau
			=10 p_2
			\label{eq:P2Timescale}
		\end{equation}
		\rev{Actually, here we have assumed that the dominant factor deciding the main decay process of the bound comes from $|\dot{J}(t)|=\dfrac{p_1}{(p_2 + t)^2}$, while the term $\sqrt{1-\left(|a|^{2}-|b|^{2}-|c|^{2}+|d|^{2}\right)^{2}}$ plays a modulating role, which has been numerically examined in the forthcoming Figs.~\ref{fig:J2fixp1_states} and \ref{fig:J2fixp2_states}.}
		
\begin{figure}[htbp]
        	\centering
        	
        	\includegraphics[width=\textwidth]
        	{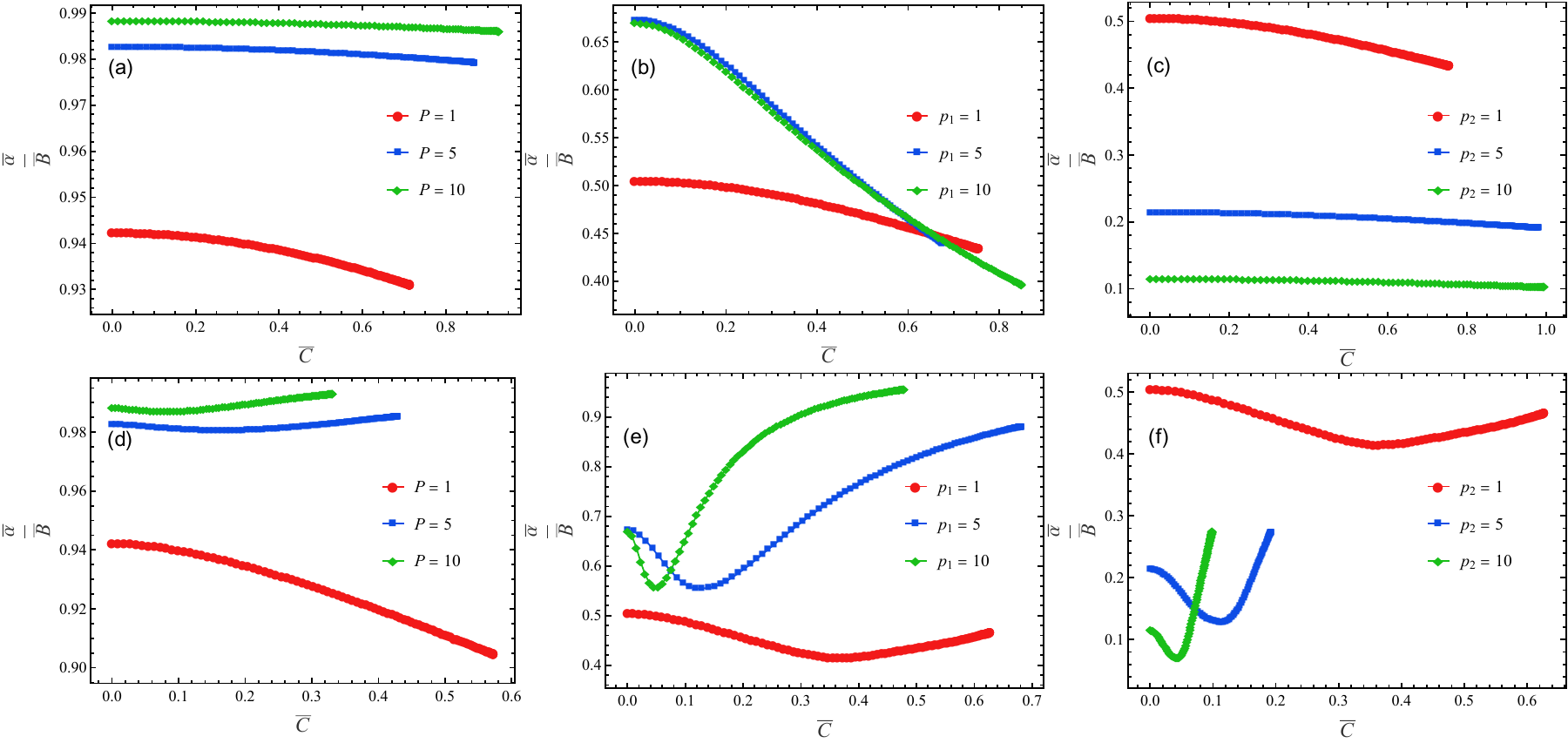}
        	
        	\caption{Variations of \(\frac{\overline{\alpha}}{\overline{B}}\) with \(\overline{C}\) are shown for different kinds of initial quantum states in terms of two interactions, \(J(t)=pt\) and \(J(t)=p_1/(p_2+t)\), accordingly with fixed system parameters as \(\omega_1=1,\omega_2=2\). \rev{Here the initial quantum states are respectively obtained from the setting as \((\cos(\theta),0,0,\sin(\theta))\) or the setting as \((\cos(\theta),0,\sin(\theta),0)\), where \(\theta\in[0,\pi/4]\) is sampled at 100 uniformly spaced points, yielding 100 quantum states, which can be simplified as the first or second kind of initial quantum states.} For the first kind of initial quantum states, the variations of this ratio for \(J(t)=pt\) with \(p=1,5,10\), for \(J(t)=p_1/(p_2+t)\) with \(p_{1}=1,5,10\) fixed by \(p_{2}=1\), and also for \(J(t)=p_1/(p_2+t)\) with \(p_{2}=1,5,10\) fixed by \(p_{1}=1\) are shown in sub-figures (a), (b), (c), respectively, and we can notice they all show decreasing processes, and also find the variation of this ratio for \(p_{1}=5,10\) basically can merge into one curve. Sub-figures (d), (e), (f) are shown for the second kind of initial quantum states but with the same arrangement for the setting of parameters of interaction as in sub-figures (a), (b), (c). Non-monotonous variations are very common for the second kind of initial quantum states, as seen clearly. With careful observation, one can find there is a flipping situation by comparing the values of \(\frac{\overline{\alpha}}{\overline{B}}\) as a whole corresponding to shifting the system parameters from \(p_{1}\) with fixed \(p_{2}=1\) to \(p_{2}\) with fixed \(p_{1}=1\), \rev{which} can be seen clearly in sub-figures (b), (c) as well as sub-figures (e), (f).}		
        	\label{fig:variation_reduced_initial_states}
        	
        \end{figure}

		For every kind of initial \rev{states} we can firstly consider the variations of this ratio for $J(t)=p t$ with $p=1,5,10$ and then consider the variations of ratio for $J(t)=p_1/(p_2+t)$ with $p_{1}=1,5,10$ fixed by $p_{2}=1$ and also for  $J(t)=p_1/(p_2+t)$ with $p_{2}=1,5,10$ fixed by $p_{1}=1$. We show the study results in the \rev{Fig.~\ref{fig:variation_reduced_initial_states}} following this arrangement respectively along with sub-figure(a),(b),(c) for the first kind of initial quantum states and along with sub-figure(d),(e),(f) for the second kind of initial quantum states.

		For the first kind of initial quantum states, we can find variations of $\frac{\overline{\alpha}}{\overline{B}}$ with $\overline{C}$ all show the decreasing processes seen clearly in the sub-figures(a),(b) and (c) of \rev{Fig.~\ref{fig:variation_reduced_initial_states}}, and we notice the variations of this ratio for $p_{1}=5,10$ with $p_{2}=1$ fixed in terms of $J(t)=p_1/(p_2+t)$ do show basically same expression which means actually they have merged into one curve clearly seen in the sub-figure (b) of \rev{Fig.~\ref{fig:variation_reduced_initial_states}} and it means this kind of variation becomes unique independent of different system parameter $p_{1}$ with $p_{2}$ fixed, it is a highly non-trivial situation. Meanwhile we also find the relative comparison of the value for  $\frac{\overline{\alpha}}{\overline{B}}$ can be flipped for another setting as $p_{2}$ increases but with fixed $p_{1}=1$, and this situation can be seen clearly from the sub-figure(b) to (c). For the second kind of initial quantum states, We can find non-monotonous variation is typical for $\frac{\overline{\alpha}}{\overline{B}}$ along with $\overline{C}$ and notice there is a transition from monotonous decay to non-monotonous variation for $J(t)=pt$ studied with the $p=1,5,10$,which can be seen clearly in the sub-figure(d) of \rev{Fig.~\ref{fig:variation_reduced_initial_states}}. 
		Further more, we can find there is also a flipping situation by comparing the value for $\frac{\overline{\alpha}}{\overline{B}}$ as a whole corresponding to shift the system parameters from $p_{1}$ with fixed $p_{2}=1$ to $p_{2}$ with fixed $p_{1}=1$. Thus a reversal in the relative ordering of the curves can be seen clearly in the sub-figures(e) and (f) of \rev{Fig.~\ref{fig:variation_reduced_initial_states}} when the varying parameter is switched from $p_{1}$ to $p_2$ with corresponding fixed parameters as $p_{2}=1$ or $p_{1}=1$.

		 From the special cases we study here, it seems that there could be some regular variations of  $\frac{\overline{\alpha}}{\overline{B}}$ along with corresponding $\overline{C}$ if the initial quantum states are characterized by one controllable parameter such as $\theta$ in our special cases. For general situation, we can not always expect a continuous and regular relation between $\frac{\overline{\alpha}}{\overline{B}}$ and  corresponding $\overline{C}$. Our theoretical analysis has showed that the effect of entanglement on the bound of quantum acceleration is not unique for general situation and thus also it is reasonable to imply that  entanglement can not uniquely determine quantum acceleration to form a good smooth function, which could be the reason why irregular variations of $\frac{\overline{\alpha}}{\overline{B}}$ with $\overline{C}$ in terms of six general initial quantum states are showed in the \rev{Fig.~\ref{fig:Average_CD}}.

		 Actually, a single-parameter family of quantum states does not guarantee the existence of a smooth function for the variation $\frac{\overline{\alpha}}{\overline{B}}$ with $\overline{C}$ based on our extensive numerical checks. \rev{From an instantaneous perspective, our analysis reveals no general definitive rule linking quantum entanglement to the extent to which quantum acceleration approaches its bound. Extending this reasoning and supported by our numerical findings, we further confirm that such a lack of certainty holds true for the time-averaged measure as well.}
		 
		 \rev{The original idea of using just one parameter to determine a specific kind of quantum initial state is to reduce the degrees of freedom in controlling such initial states. This implies that we can apply certain constraints on the setting of these initial states, as well as on the subsequent evolution. Consequently, these constraints should also restrict the quantum acceleration and its corresponding bound. By doing so, it becomes possible to isolate the unique effect of quantum entanglement on the extent of quantum acceleration approaching its bound, at least from the time-averaged perspective.}
		 
		 \rev{Our research results inspire us to propose an audacious idea: that this kind of constraint has its deep roots in the geometry of quantum states in Hilbert space, as well as in the corresponding evolutions. Because the evolution may take place on a compact manifold, the proximity of quantum acceleration to its bound—directly tied to time—is also geometrically constrained. Consequently, we could expect a good and clear rule; that is, the time-averaged quantum entanglement and the relative proximity of quantum acceleration to its bound should form a continuous and well-behaved function over the compact manifold. From this perspective, our result here could be just a special case.	 
		 This is an open and important problem. We could investigate it more deeply with additional research models, and more delicate theoretical analyses will be essential in the near future.}

	Then we need to study likely different expressions of quantum acceleration and corresponding bound with typical systems parameters selected and here we still consider six representative quantum initial states. In terms of detail arrangement, we can choose $p=1,2,3$ for $J(t)=p t$, choose $p_{1}=1,2,3$ with fixed $p_{2}=1$ as well as $p_{2}=1,2,3$ with fixed $p_{1}=1$ for $J(t)=p_1/(p_2+t)$. 
	
    For interaction term as $J(t)=p t$, we show the results in \rev{Fig.~\ref{fig:J1_states}} and sub-figures(a),(b)and(c) are for initial quantum states respectively as  $(\sqrt{\frac{1}{2}},0,\sqrt{\frac{1}{2}},0),(\frac{1+\sqrt{3}}{4},\frac{\sqrt{3}-1}{4},\frac{1+\sqrt{3}}{4},-\frac{\sqrt{3}-1}{4}),(\frac{1}{2},\frac{1}{2},\frac{1}{2},-\frac{1}{2})$ leading to  $|a(t)|^2=|c(t)|^2$ and $|b(t)|^2=|d(t)|^2$ which means  $\left|a(t)\right|^2-\left|b(t)\right|^2 -\left|c(t)\right|^2+\left|d(t)\right|^2=0$ with the bounds as $1,2,3$ respectively from the formula of bound we get as $|\dot{J}(t)|\sqrt{1-\left(|a|^{2}-|b|^{2}-|c|^{2}+|d|^{2}\right)^{2}}$, and the rest sub-figures(d),(e)and (f) are for initial quantum states respectively as $(\sqrt{\frac{1}{2}},\sqrt{\frac{1}{2}},0,0),(\sqrt{\frac{1}{10}},\sqrt{\frac{2}{10}},\sqrt{\frac{3}{10}},\sqrt{\frac{4}{10}}),(\sqrt{\frac{3}{10}},\sqrt{\frac{1}{10}},\sqrt{\frac{4}{10}},-\sqrt{\frac{2}{10}})$ leading to  $\left|a(t)\right|^2-\left|b(t)\right|^2-\left|c(t)\right|^2+\left|d(t)\right|^2\neq 0$, and then corresponding bounds obviously deviate from the former fixed bound values respectively as $1,2,3$ but we also find the corresponding latter bounds all decay from $1,2,3$ respectively as the coefficients of initial quantum states as $a,b,c,d$ actually satisfy the condition as  $\left|a(0)\right|^2-\left|b(0)\right|^2-\left|c(0)\right|^2+\left|d(0)\right|^2=0$. By this way, we show a very clear comparison for the variations of bounds and we also notice the process to reconcile with the corresponding bound can be shortened with system parameter $p$ increasing. It means we could expect the possible tight bound for large $p$ without consideration of the transient period of time but shortened gradually with $p$ increasing as well and all the quantum accelerations all gradually overlap the corresponding bounds which is a important feature we find. Further more, we notice the bounds showed in the sub-figure(f) can be fixed finally showing $\left|a(t)\right|^2-\left|b(t)\right|^2-\left|c(t)\right|^2+\left|d(t)\right|^2$ gradually becomes a constant even there is the evolutions for $a,b,c,d$. Further more, we also can find the variations of bounds share the similar expressions in the sub-figures(d) and (e) that can be explained by the density matrix through the Hamiltonian structure of our research model with careful derivations in the appendix C, actually we have mentioned this similarity in the previous study for only fixed system parameter and thus numerical results have testified our analysis.

	For interaction term as $J(t)=p_1/(p_2+t)$, we show the results in \rev{Figs.~\ref{fig:J2fixp1_states} and \ref{fig:J2fixp2_states}} respectively for $p_{2}=1,2,3$ with fixed $p_{1}=1$ and $p_{1}=1,2,3$ with fixed $p_{2}=1$. There is the same arrangement to show the quantum accelerations and corresponding bounds in the respective sub-figures just mentioned above, and variation of bounds along with time is based on the formula we get as $\dfrac{p_1}{(p_2 + t)^2} \sqrt{1 - \left(|a|^2 - |b|^2 - |c|^2 + |d|^2\right)^2}$ and then we can have smooth decreasing functions as $\dfrac{p_1}{(p_2 + t)^2}$ for satisfying the condition as $\left|a(t)\right|^2-\left|b(t)\right|^2 -\left|c(t)\right|^2+\left|d(t)\right|^2=0$ showed in the sub-figures(a),(b)and(c) of \rev{Fig.~\ref{fig:J2fixp1_states} and \ref{fig:J2fixp2_states}} respectively. As $\left|a(0)\right|^2-\left|b(0)\right|^2-\left|c(0)\right|^2+\left|d(0)\right|^2=0$ is for all the initial states respectively as $(\sqrt{\frac{1}{2}},\sqrt{\frac{1}{2}},0,0),(\sqrt{\frac{1}{10}},\sqrt{\frac{2}{10}},\sqrt{\frac{3}{10}},\sqrt{\frac{4}{10}}),(\sqrt{\frac{3}{10}},\sqrt{\frac{1}{10}},\sqrt{\frac{4}{10}},-\sqrt{\frac{2}{10}})$, thus we can observe the very same starting values of the bounds respectively showed in the sub-figures(d),(e)and(f) just like the starting values of bounds showed in the sub-figures(a),(b)and(c) in terms of \rev{Fig.~\ref{fig:J2fixp1_states} and \ref{fig:J2fixp2_states}}. We also notice there are smooth variations of bounds along with time which can be seen clearly in the sub-figure(f) of \rev{Fig.~\ref{fig:J2fixp1_states} and \ref{fig:J2fixp2_states}}, which means $\dfrac{p_1}{(p_2 + t)^2}$ dominates the variation of bounds although $\left|a(t)\right|^2-\left|b(t)\right|^2-\left|c(t)\right|^2+\left|d(t)\right|^2\neq 0$. Therefore the bounds in sub-figure(f) are very similar to the bounds in sub-figures(a),(b),(c) in terms of \rev{Fig.~\ref{fig:J2fixp1_states} and \ref{fig:J2fixp2_states}} respectively. But we find the variations of quantum accelerations in the sub-figure(f) are basically different from the quantum accelerations showed in the sub-figures(a),(b)and(c) in terms of \rev{Fig.~\ref{fig:J2fixp1_states} and \ref{fig:J2fixp2_states}} respectively as the formula we get for quantum acceleration is quite different from the formula of bound. Meanwhile we can find the very similar bounds seen clearly in the sub-figures(d)and(e), and we have pointed out this is due to the special structure of Hamiltonian for treating these two specific quantum states stemming from the initial coefficients as $(\sqrt{\frac{1}{2}},\sqrt{\frac{1}{2}},0,0),(\sqrt{\frac{1}{10}},\sqrt{\frac{2}{10}},\sqrt{\frac{3}{10}},\sqrt{\frac{4}{10}})$, the detail explanation can be seen from the appendix C. From the direct observation of \rev{Fig.~\ref{fig:J2fixp1_states}}, we can find there is not clear tendency for quantum accelerations towards corresponding bounds, which means increasing $p_{2}$ but fixed $p_{1}=1$ can not lead to tight bound. But we find there is a clear tendency for the quantum acceleration towards closer to the corresponding bound with $p_{1}$ increasing with the order as $1,2,3$ but fixed $p_{2}=1$, which can be seen clearly in the \rev{Fig.~\ref{fig:J2fixp2_states}}. This is the situation independent of different quantum initial states, therefore we could expect the tight bound with $p_{1}$ increasing but fixed $p_{2}$.

	\begin{figure}[htbp]
		\centering
		
		\includegraphics[width=0.45\textwidth]{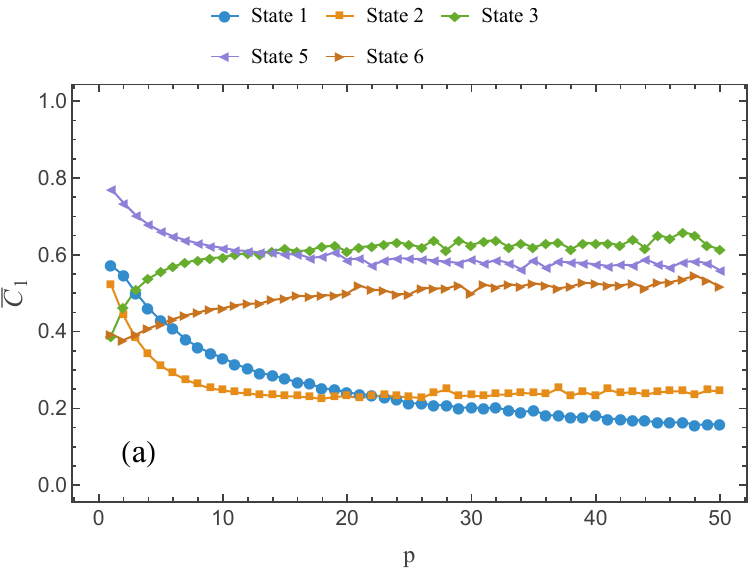}
		\includegraphics[width=0.45\textwidth]{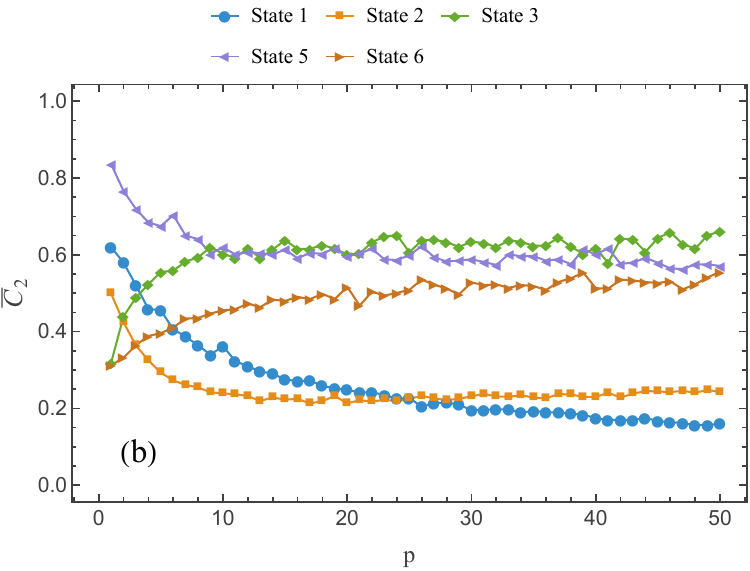}
		\includegraphics[width=0.56\textwidth]{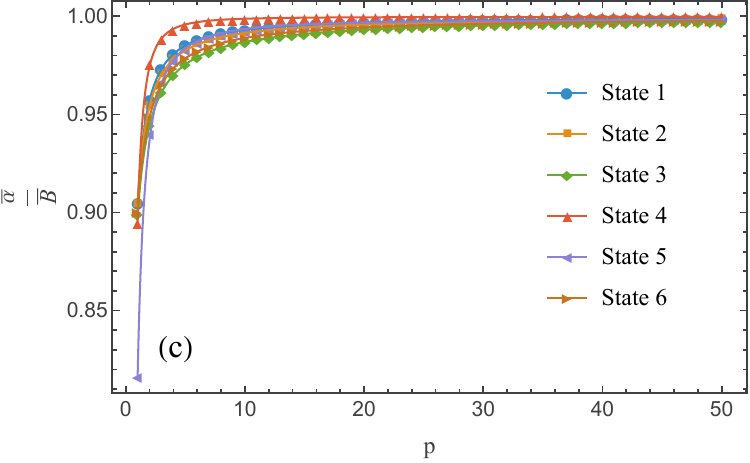}
	
	\caption{Throughout all the studies in this figure, we fix the system parameters as \(\omega_1=1,\omega_2=2\). In sub-figures (a) and (b), variations of the averaged concurrences \(\overline{C}_{1}\) and \(\overline{C}_{2}\) with \(p\) for the interaction \(J(t)=pt\) are shown to highly \rev{depend} on the individual quantum initial states, where \(\overline{C}_{1}\) and \(\overline{C}_{2}\) are averaged concurrences calculated from the time scales \(\tau=10\) and \(\tau=1000\), respectively. The time scale used to calculate \(\overline{C}_{1}\) is the same as that for calculating \(\frac{\overline{\alpha}}{\overline{B}}\) in sub-figure (c), and the time scale for calculating \(\overline{C}_{2}\) is chosen sufficiently long to make a comparison. The quantum states evolved from six typical initial states are shown as \rev{states 1, 2, 3, 4, 5, 6}, just as used before, and state 4 is not shown in sub-figures (a) and (b) because it has no quantum entanglement and always evolves in just one subspace. In sub-figure (c), the variation of \(\frac{\overline{\alpha}}{\overline{B}}\) with \(p\), also for \(J(t)=pt\), is shown to have a common tendency of asymptotic saturation, which can actually be taken as the tight bound situation, and we use the fitting model \(R_{\mathrm{fit}}(x) = R_{\infty}-\frac{a}{(x + b)^{\alpha}}\) to show the fitting curves, which match the original data from direct observation pretty well. The fitting parameters are given in TABLE I to supplement this figure. From a comparison of all the results in this figure, there is no universal correlation in the tendency of change between the variation of \(\overline{C}_{1}\) or \(\overline{C}_{2}\) and the variation of \(\frac{\overline{\alpha}}{\overline{B}}\). Except for \(p=1\), the value of \(\frac{\overline{\alpha}}{\overline{B}}\) for state 4 without quantum entanglement always achieves the highest during the transient process to saturation.}
		\label{fig:J1_p1_concurrence}
	\end{figure}

\begin{figure}[htbp]
		\centering

\includegraphics[width=0.45\textwidth]{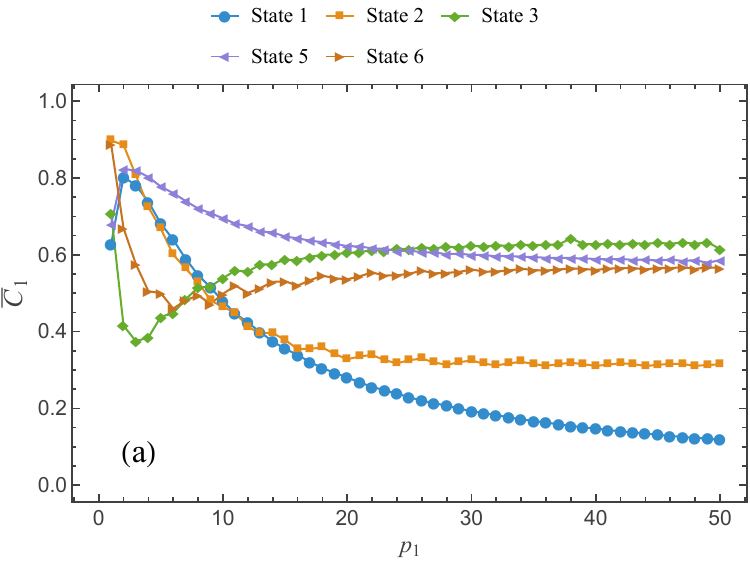}
\includegraphics[width=0.45\textwidth]{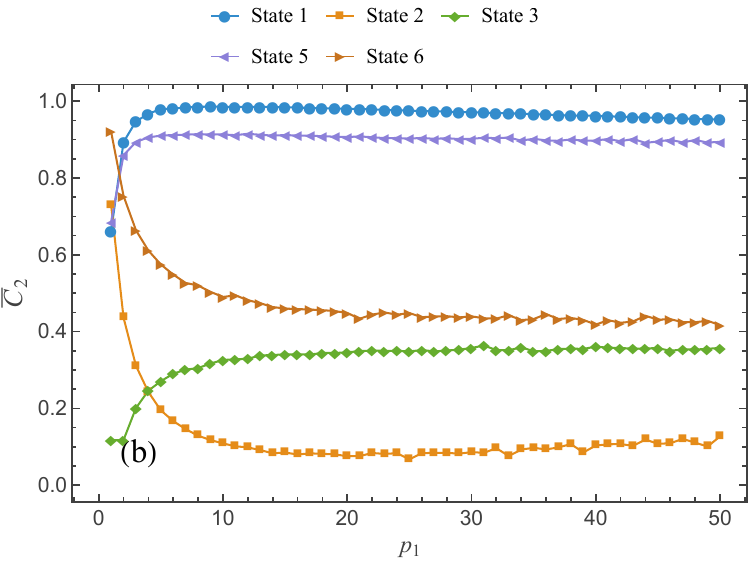}
\includegraphics[width=0.56\textwidth]{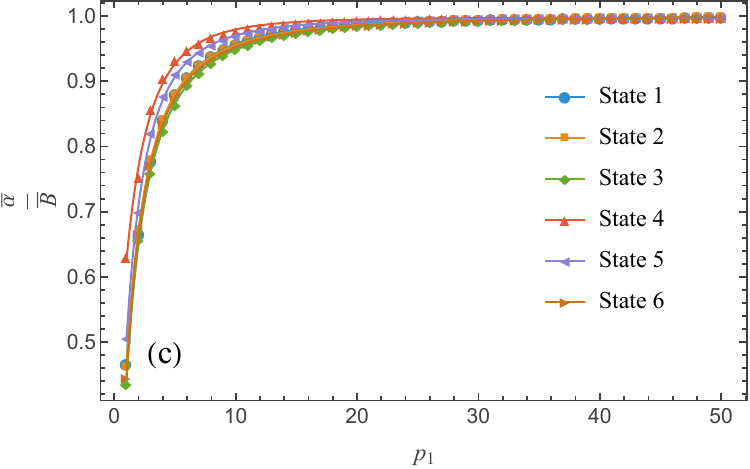}
	
	\caption{Throughout all the studies in this figure, we set \(p_2=1\) for the interaction \(J(t)=p_1/(p_2+t)\), with the system parameters \(\omega_1=1, \omega_2=2\). In sub-figures (a) and (b), variations of the averaged concurrences \(\overline{C}_{1}\) and \(\overline{C}_{2}\) with \(p_{1}\) are shown to highly \rev{depend} on the individual quantum initial states, where \(\overline{C}_{1}\) and \(\overline{C}_{2}\) are averaged concurrences calculated from the time scales \(\tau=10\) and \(\tau=1000\), respectively. The time scale used to calculate \(\overline{C}_{1}\) is the same as that for calculating \(\frac{\overline{\alpha}}{\overline{B}}\) in sub-figure (c), and the time scale for calculating \(\overline{C}_{2}\) is chosen sufficiently long to make a comparison. The quantum states evolved from six typical initial states are shown as states 1, 2, 3, 4, 5, 6, just as used before, and state 4 is not shown in sub-figures (a) and (b) because it has no quantum entanglement and always evolves in just one subspace. In sub-figure (c), the variation of \(\frac{\overline{\alpha}}{\overline{B}}\) with \(p_1\) is shown to have the common tendency of asymptotic saturation, which is actually taken as the tight bound situation, and we use the fitting model \(R_{\mathrm{fit}}(x) = R_{\infty}-\frac{a}{(x + b)^{\alpha}}\) to show the fitting curves, which match the original data from direct observation pretty well. The fitting parameters are given in TABLE II to supplement this figure. From a comparison of all the results in this figure, there is no universal correlation in the tendency of change between the variation of \(\overline{C}_{1}\) or \(\overline{C}_{2}\) and the variation of \(\frac{\overline{\alpha}}{\overline{B}}\). The value of \(\frac{\overline{\alpha}}{\overline{B}}\) for state 4 without quantum entanglement always achieves the highest during the transient process to saturation.}
	\label{fig:J2_p2_1_p1_concurrence}
\end{figure}

 	\begin{table}[htbp]
	\caption{\rev{Fitting parameters and the corresponding RMSRE for the variation of \(\frac{\overline{\alpha}}{\overline{B}}\) with \(p\) under the first type of interaction \(J(t)=pt\) (as shown in Fig.~\ref{fig:J1_p1_concurrence}), where the fitting model is \(R_{\mathrm{fit}}(x) = R_{\infty} - \frac{a}{(x+b)^{\alpha}}\).}}
	\label{tab:power_fit1}
	\begin{ruledtabular}
		\begin{tabular}{cccccc}
			State & $R_\infty$ & $a$ & $b$ & $\alpha$ & $\text{RMSRE}$ \\
			\hline
			1 & 0.9997 & 0.09662 & 0.01523 & 1.1720 & 0.000051 \\
			2 & 0.9997 & 0.09541 & 0.00000 & 1.0690 & 0.000050 \\
			3 & 1.0000 & 0.10782 & 0.06910 & 0.9026 & 0.000031 \\
			4 & 0.9997 & 0.10495 & 0.00000 & 2.0480 & 0.000267 \\
			5 & 0.9985 & 0.18197 & 0.00000 & 1.5600 & 0.000734 \\
			6 & 1.0000 & 0.09971 & 0.00000 & 0.9551 & 0.000010 \\
		\end{tabular}
	\end{ruledtabular}
    \end{table}

    \begin{table}[htbp]
    	\caption{\rev{Fitting parameters and the corresponding RMSRE for the variation of \(\frac{\overline{\alpha}}{\overline{B}}\) with \(p_1\) under the second type of interaction \(J(t)=p_1/(p_2+t)\) (as shown in Fig.~\ref{fig:J2_p2_1_p1_concurrence}), where the fitting model is \(R_{\mathrm{fit}}(x) = R_{\infty} - \frac{a}{(x+b)^{\alpha}}\).}}
    	\label{tab:power_fit2}
    	\begin{ruledtabular}
    		\begin{tabular}{cccccc}
    			State & $R_\infty$ & $a$ & $b$ & $\alpha$ & $\text{RMSRE}$ \\
    			\hline
    			1 & 0.9999 & 10.27400 & 2.98500 & 2.1380 & 0.000756 \\
    			2 & 1.0010 & 5.82100 & 2.42850 & 1.9300 & 0.000325 \\
    			3 & 1.0020 & 4.52430 & 2.23530 & 1.7710 & 0.001444 \\
    			4 & 0.9978 & 378.33000 & 5.84540 & 3.5990 & 0.003929 \\
    			5 & 0.9985 & 14.31300 & 2.99190 & 2.4290 & 0.002914 \\
    			6 & 1.0020 & 4.30060 & 2.13520 & 1.7910 & 0.000906 \\
    		\end{tabular}
    	\end{ruledtabular}
    \end{table}

	\begin{figure}[htbp]
		\centering
		
		\includegraphics[width=0.45\textwidth]{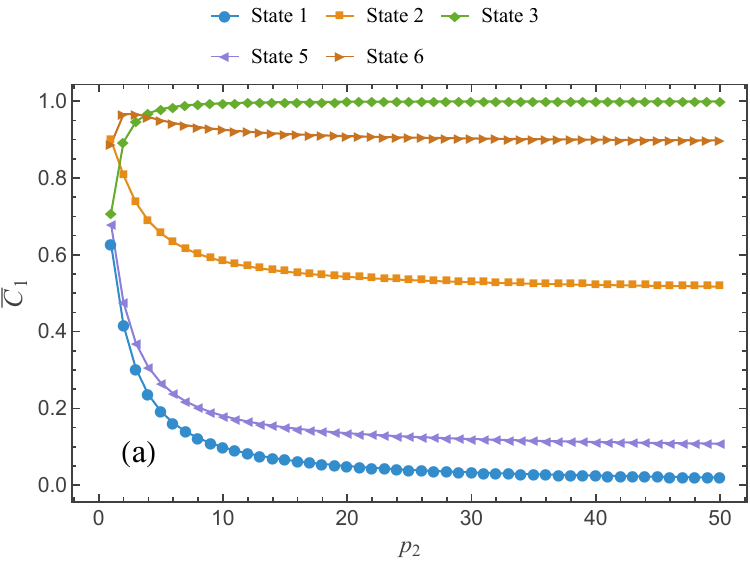}
		\includegraphics[width=0.45\textwidth]{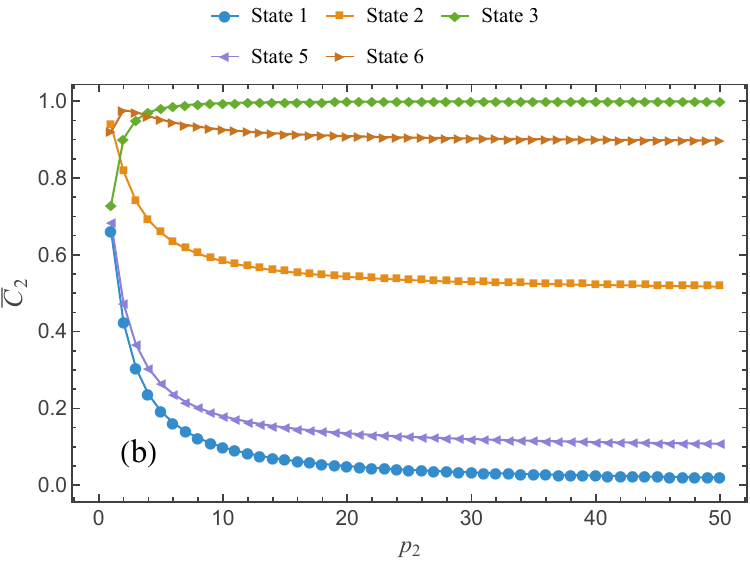}
		\includegraphics[width=0.56\textwidth]{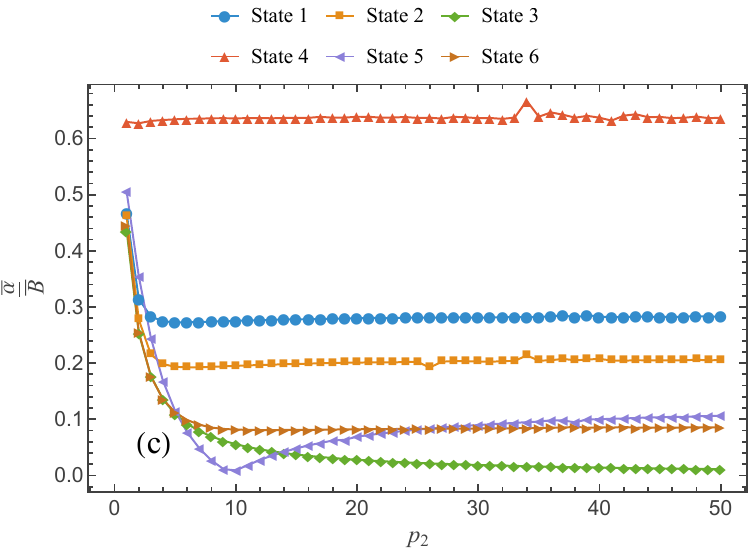}
		
		\caption{Throughout all the studies in this figure, we set \(p_1=1\) for the interaction \(J(t)=p_1/(p_2+t)\), with the system parameters \(\omega_1=1, \omega_2=2\). In sub-figures (a) and (b), variations of the averaged concurrences \(\overline{C}_{1}\) and \(\overline{C}_{2}\) with \(p_{2}\) are shown to highly \rev{depend} on the individual quantum initial states, where \(\overline{C}_{1}\) and \(\overline{C}_{2}\) are averaged concurrences calculated from the time scales \(\tau=10 p_{2}\) and \(\tau=1000\), respectively. The time scale used to calculate \(\overline{C}_{1}\) is the same as that for calculating \(\frac{\overline{\alpha}}{\overline{B}}\) in sub-figure (c), and the time scale for calculating \(\overline{C}_{2}\) is chosen sufficiently long to make a comparison. The quantum states evolved from six typical initial states are shown as states 1, 2, 3, 4, 5, 6, just as used before, and state 4 is not shown in sub-figures (a) and (b) because it has no quantum entanglement and always evolves in just one subspace. In sub-figure (c), the variation of \(\frac{\overline{\alpha}}{\overline{B}}\) with \(p_2\) is shown to become gradually stable for every state except for state 4 without changing much. From a comparison of all the results in this figure, there is no universal correlation in the tendency of change between the variation of \(\overline{C}_{1}\) or \(\overline{C}_{2}\) and the variation of \(\frac{\overline{\alpha}}{\overline{B}}\). The value of \(\frac{\overline{\alpha}}{\overline{B}}\) for state 4 without quantum entanglement always achieves the highest for all the \(p_2\) investigated.}
		\label{fig:J2_p1_1_p2_concurrence}
	\end{figure}

	From the direct observation about the expressions of quantum acceleration and corresponding bound with related parameters of interactions changed, we have found basic tendency of variation such as tight bound for increasing $p_1$ with distinctive values as $1,2,3$ but fixed $p_2=1$, therefore it is necessary to consider the variations of extent of quantum acceleration approaching corresponding bound with parameters of interactions changed. Based on this consideration, we study the variations of ratio as $\frac{\overline{\alpha}}{\overline{B}}$ with related parameters of interactions we choose. Meanwhile we want to testify our expectation for having not general unique and definite correlation between quantum entanglement and extent of quantum acceleration approaching corresponding bound, then further more we set two time scales to calculate quantum entanglement from the averaged way for comparison, one can be called $\overline{C}_{1}$ which is obtained by taking the time same to calculate the ratio as  $\frac{\overline{\alpha}}{\overline{B}}$ and another can be called $\overline{C}_{2}$ which is obtained by taking the time quite long that is sufficiently larger than any transient process of dynamical variation of quantum entanglement set as $t=1000$. \rev{As for the time scales used to calculate $\frac{\overline{\alpha}}{\overline{B}}$, we have previously mentioned that $\tau=10$ for $J(t)=pt$ and $\tau=10p_{2}$ for $J(t)=p_1/(p_2+t)$.}

	Then we use the time scale to numerically get the variation of ratio as $\frac{\overline{\alpha}}{\overline{B}}$ with related parameter of corresponding type of interaction and meanwhile we also calculate $\overline{C}_{1}$ and $\overline{C}_{2}$ for the comparison. The study results are showed respectively in   \rev{Figs.~\ref{fig:J1_p1_concurrence}, \ref{fig:J2_p2_1_p1_concurrence}, \ref{fig:J2_p1_1_p2_concurrence}} and there are some distinctive features we should pay high attention to. Firstly, we find there is not \rev{a} universal correlation between the variation of $\overline{C}_{1}$ or $\overline{C}_{2}$ and related variation of $\frac{\overline{\alpha}}{\overline{B}}$ all with certain parameter of interaction changed such as $p,p_1,p_2$ respectively and actually the variation of $\overline{C}_{1}$ or $\overline{C}_{2}$ highly dependents on the individual initial quantum states and therefore there is no universal positive or negative correlation trend. Secondly, for every fixed parameter of interaction, we can find the value of $\frac{\overline{\alpha}}{\overline{B}}$ for the quantum state without quantum entanglement always can achieve the highest value except for $p=1$ with most values clustering together which can be seen clearly in the \rev{Fig.~\ref{fig:J1_p1_concurrence}(c)}. Thirdly, we can find the asymptotic stable fields for ratio $\frac{\overline{\alpha}}{\overline{B}}$ with related parameters of interactions increased and implicitly the tight bound can be achieved during a increasing process for $p$ or $p_1$ increased gradually seen clearly in the sub-figure(c) of \rev{Figs.~\ref{fig:J1_p1_concurrence} and \ref{fig:J2_p2_1_p1_concurrence}} and basic fixed ratio can be obtained during a decreasing process for $p_2$ increasing gradually seen clearly in the sub-figure(c) of \rev{Fig.~\ref{fig:J2_p1_1_p2_concurrence}}. Here we should emphasize that the so-called tight bound for $J(t)=p t$ with $p$ increasing is not entirely rigorous except for state 4 without quantum entanglement as there is always the very initial time deviated from corresponding bound although shortened continuously with $p$ increasing, please see the \rev{Fig.~\ref{fig:J1_states}} for your clarification.

	The process for ratio $\frac{\overline{\alpha}}{\overline{B}}$ to approach $1$ is very similar in terms of different initial quantum states and then we can assume there is an expected law for the variation of the ratio with $p$ or $p_1$ increased as: 
	\begin{equation}
		R_{\mathrm{fit}}(x) = R_{\infty} - \frac{a}{(x + b)^{\alpha}}\rev{,}
	\end{equation}          
	where $x$ represents the related parameter of interaction changed as $p$ or $p_1$. To check the accuracy of our assumed law, we can use the variable as RMSRE (root mean squared relative error) to measure the accuracy and the formula of RMSRE is:
	
	\begin{equation}
		\mathrm{RMSRE} = \sqrt{ \frac{1}{N} \sum_{k=1}^{N} \left( \frac{R_{\mathrm{num}}(x_{k}) - R_{\mathrm{fit}}(x_{k})}{R_{\mathrm{num}}(x_{k})} \right)^{2} }\rev{,}
	\end{equation}
	where $R_{\mathrm{num}}(x_{k})$ represents the original data given by $\frac{\overline{\alpha}}{\overline{B}}$ at $x_{k}$ and $R_{\mathrm{fit}}(x_{k})$ represents the corresponding fitted data.

	Therefore we use this assumed law to fit the numerical data and show all the fitting results illustrated in the TABLE I and II corresponding to the change of $p$ and $p_1$ in terms of six typical initial quantum states we choose. We notice the fitting parameter $b$ can be zero for some initial states chosen in the TABLE I. Further more, RMSRE really is showed to be quite small for every initial state studied and thus it means the assumed power-law saturation could be seen accurately to describe this kind of process for variation of $\frac{\overline{\alpha}}{\overline{B}}$ approaching $1$.

		 \section{Conclusion and discussion}
	
	    In this paper, we have studied quantum acceleration and related bound for a typical two-qubits model with two types of interaction $J(t)$ as $p t$ and  $p_1/(p_2+t)$ given by Eq.~\eqref{eq:hamiltonian}. With the mixed eigenbasis, \rev{we} get the two blocked subspaces for whole Hamiltonian of system, and then use the Schrödinger equations to directly solve them. Actually we analyze the connection for these two sub-Hamiltonians and find they are not independent and thus we can just use one sub-Hamiltonian to get all the analytical solutions of the four wave-functions by swapping the state vector for another sub-Hamiltonian and thus the two blocks actually share the same dynamical generator up to an overall energy shift. It is one of key findings in this paper not only applied to get the analytical solution of quantum states effectively but also can be reformulated to use an effective density matrix to describe the mixed property of the whole quantum system with very careful derivation in the \rev{Appendix C}.

        We then perform the analytical derivations in detail for quantum acceleration and related bound directly from the core formula as $\big|a_H(t)\big| \le \frac{2}{\hbar}\Delta \dot H$ from Eq.~\eqref{eq:aH-bound} previously established in Ref.\cite{pati2025,cafaro2024}. Therefore, we get the analytical formulas for our research model respectively for quantum acceleration and related bound showed in the \rev{Eqs.~\eqref{eq:Quan_accele_1},~\eqref{eq:Quan_accele_2} and \eqref{eq:Forumula_bound}}. Actually the analytical form of quantum acceleration is very complicated but the related bound in Eq.~\eqref{eq:Forumula_bound} is quite concise as 
        $\Delta\dot{H}(t) = |\dot{J}(t)|\sqrt{1 - \left(|a|^{2} - |b|^{2} - |c|^{2} + |d|^{2}\right)^{2}}$. Furthermore we rigorously get the exact condition for $|a|^{2}-|b|^{2}-|c|^{2}+|d|^{2}=0$ seen in the \rev{Appendix D} that can greatly simplify the bound formula to $|\dot{J}(t)|$, where $a,b,c,d$ are the elements of quantum state for whole system. Although we focus on the study of quantum acceleration and corresponding bound of this two-qubits system but we also theoretically discuss the comparison of quantum acceleration and corresponding bound for whole system and equivalent subsystem from two blocks of whole Hamiltonian, we show the total acceleration and corresponding bound are not the simple weighted average of the subspace acceleration and corresponding bound respectively and related analytical expressions are derived clearly in the \rev{Appendix E}.

        Meanwhile, we theoretically find there is not general unique effect of entanglement on the bound of quantum acceleration from the comparison between concurrence and the bound constructed with equivalent Bloch vectors from two blocks of the whole Hamiltonian and thus this kind of geometry understanding gives the implication that quantum entanglement could not have the unique effect on the extent of closeness for quantum acceleration to approach corresponding bound. Therefore, reducing the freedom of controlling quantum initial states could lead to the unique effect of entanglement but there is not a certain rule expected from our research leading to negative correlation between entanglement and the extent of quantum acceleration to approach corresponding bound. \rev{Furthermore}, the relative relation between quantum acceleration and corresponding bound deserves much attention but the analytical form of quantum acceleration is very complicated and it is very hard to extract concise information from it analytically. To extend our theoretical analysis further, we have turned to a lot of numerical calculations to check and validate our ideas and thus choose two kinds of initial states leading to different kind of bounds differentiated by the condition as $|a|^{2}-|b|^{2}-|c|^{2}+|d|^{2}=0$ held or not.

        Based on our extensive numerical calculations, we find quantum acceleration always gradually overlap corresponding bound entirely along with time evolution and it could be an universal situation from our typical initial states selected. We also numerically compare the differences between quantum accelerations and corresponding bounds with related concurrences for some special cases, and find there are not obviously large distinctions except the special case for initial state evolved only limited in just one block of whole Hamiltonian, which means entanglement vanishes. With the variable constructed as $\frac{\overline{\alpha}}{\overline{B}}$ where is the ratio for averaged quantum acceleration versus averaged corresponding bound, we have numerically studied the variations of this ratios with corresponding averaged concurrences, and find irregular expression showed in the \rev{Fig.~\ref{fig:Average_CD}} which validate our prediction of non-unique effect from entanglement on the extent of quantum acceleration towards corresponding bound. \rev{This non-unique behavior is very similar to the effect of some additional, underlying factors influencing the approach of quantum acceleration to its corresponding bound.} Meanwhile we also want to testify our reasonable assumption that the non-unique effect of entanglement could be changed with reducing the freedom of controlling initial quantum states by using only one angle parameter $\theta$ for two groups of initial states we select, and we numerically find the smooth and regular variations could be realized but with different patterns, thus our numerical results validate our theoretical prediction that can be seen clearly in the \rev{Fig.~\ref{fig:variation_reduced_initial_states}}. Actually the effect of entanglement still is a open problem and we guess the unique effect happens only for some manifold composed of quantum states with a definite Hilbert space \rev{\cite{bengtsson2017}}, and we need more research models and deeper mathematical analysis \rev{beyond} the study field in this paper.

	    Finally we perform extensive numerical calculation to show different kind of time variations of quantum acceleration and corresponding bound along with different system parameters selected for six typical initial states we use and we pay high attention to the relative relation for them and find tight bound could be realized from direct numerical observation. Then we find there are common power laws to approach tight bound for two types of interaction we consider as $J(t)=pt$ and $J(t)=p_1/(p_2+t)$ with $p$ and $p_1$ increasing in our numerical study seen in the \rev{Figs.~\ref{fig:J1_p1_concurrence} and \ref{fig:J2_p2_1_p1_concurrence}}. \rev{The numerical fits provide compelling evidence of a systematic trend within the parameter ranges considered. However, they should not be interpreted as establishing a universal law applicable to arbitrary interactions or initial quantum states.} We also compare the variation of ratio as $\frac{\overline{\alpha}}{\overline{B}}$ with the variation of averaged concurrences in terms of same time to calculate the ratio mentioned above and long time we choose, the results show there is not universally definite correlation between them consistent with our theoretical prediction. For interaction $J(t)=p_1/(p_2+t)$, we notice another important situation that can be seen in the \rev{Fig.~\ref{fig:J2_p1_1_p2_concurrence}} as the ratios can be transformed to some stable fields with $p_2$ increasing except for the case without entanglement. For $J(t)=p_1/(p_2+t)$ in terms of different typical initial states we choose,the ratio without entanglement always can have the largest value corresponding to every single $p_1$ or $p_2$. For $J(t)=p t$ in terms of same initial states we choose, this kind of situation still can hold only except for $p=1$ which can be seen clearly in \rev{Fig.~\ref{fig:J1_p1_concurrence}}. So, it seems that quantum acceleration without entanglement could be typically closer to the corresponding bound than any other situation having entanglement in terms of time variation as a whole.

	    \rev{Here we should emphasize that the main contribution of this work is not the derivation of a new universal quantum acceleration inequality. Rather, it lies in its explicit application to an interacting two-qubit system, the analytical characterization of the resulting state-dependent acceleration bound, and the systematic investigation of how entanglement relates to the degree of saturation of this bound. In particular, our analysis clarifies whether and to what extent entanglement can serve as an indicator of a quantum system's ability to approach its fundamental acceleration limit.}

	    \rev{In this paper, we have found that $\Delta \mathrm{\dot{H}}\left( t\right) =\left\vert \dot{J}%
	    (t)\right\vert \sqrt{1-\left\langle \sigma _{x}\otimes \sigma
	    	_{z}\right\rangle ^{2}}$, where the expectation value describes a correlation between the two qubits. This result is particularly interesting because the upper bound is no longer determined solely by the externally
	    imposed interaction strength and its rate of change, but also depends explicitly on the instantaneous quantum state. Its physical implication is that the state of an interacting quantum system influences the maximum attainable rate of change of its dynamical speed. We further established
	    that the concurrence \textrm{C }is such that \textrm{C}$^{2}=2pq\left( 1-\mathbf{n}_{1}\cdot \mathbf{n}_{2}\right) $, where $p$ and $q$ are the subspace populations associated with the two invariant subspaces of the
	    Hamiltonian, and $\mathbf{n}_{1}$, $\mathbf{n}_{2}$ are the corresponding Bloch vectors.\ Meanwhile, the relevant two-qubit correlation is given by $\left\langle \sigma _{x}\otimes \sigma _{z}\right\rangle =pn_{1z}-qn_{2z}$.
	    Taken together, these expressions reveal an important geometrical distinction between entanglement and the quantum acceleration bound. Entanglement is determined by the relative orientation of the two effective Bloch vectors, whereas the acceleration bound depends on their weighted
	    projections along a specific direction. Thus, although both quantities are determined by the same underlying quantum state, they encode different geometrical features of its structure. This provides a physical explanation for why entanglement cannot, in general, uniquely determine how closely a quantum system approaches its fundamental acceleration limit. In particular, no universal one-to-one relationship between the degree of entanglement and 	    the tightness of the acceleration bound should be expected. More broadly, our results demonstrate that distinct geometrical characteristics of a quantum state can govern different aspects of its dynamical evolution, and that a single entanglement measure is generally insufficient to predict all relevant dynamical properties.}

	   In terms of future research, we need to investigate more about the theoretical understanding for the relative relation between quantum acceleration and corresponding bound with parameters of interaction changed. We also have the great interest to investigate the mechanism of having entire overlap for quantum acceleration towards corresponding bound evolved along with time, it seems we could join these considerations together to find the rigorous condition about tight bound in this 2-qubits model which is a central issue in the study of quantum acceleration limits. Meanwhile we also try to find some important application in the some promising research fields such as quantum thermodynamics \rev{\cite{pati2025,hamazaki2024,feldmann2020,gyhm2024,shi2025,hasegawa2023,tang2025,nussinov2022,liu2026landauer,ahmadi2026geodesic}}. Actually our work also can be extended to open quantum system \rev{\cite{bahreyni2025,bahreyni2026info}} and the effect of entanglement \rev{\cite{p6}} still deserves much attention as there could be some important application in the quantum control
	   \rev{\cite{pati2025,deffner2017,dalessandro2022}}. Obviously the direct work in the near future we could consider will be investigating some more other multi-qubits models even with the consideration of effect from environment \rev{\cite{zhang2008,grimaudo2024,liu2015,pires2024,pratapsi2024,miao2025}} to solidify our research results and want to see whether there are some universal expressions for the relative relation between quantum acceleration and corresponding bound. \rev{Actually we also can directly use our research model with different other types of interactions to investigate more about the relative relation among quantum acceleration, upper bound and entanglement. Although our analysis focuses on two specific coupling profiles in this paper, several 
	   alternative choices can also be considered. These include an exponentially decaying interaction, $J\left( t\right) \overset{\text{def}}{=}	J_{0}e^{-\gamma t}$; a smooth switching between two interaction strengths, described by $J\left( t\right) \overset{\text{def}}{=}J_{0}\tanh (\gamma t)$
	   ; a localized interaction pulse, characterized by $J\left( t\right) \overset{\text{def}}{=}J_{0}$\textrm{sech}$(\gamma t)$; a periodic interaction,specified by $J\left( t\right) \overset{\text{def}}{=}J_{0}\cos \left(\Omega t\right) $; and a quadratic sweep, given by $J\left( t\right) \overset	   {\text{def}}{=}J_{0}t^{2}$. The investigation of these and other possible coupling profiles, together with their associated dynamical and entanglement properties, is left for future work.}
	   	   
	 In summary, we will strive to extend our research in the pursuit of universal principles, supported by more robust evidence, despite the considerable challenges this endeavor may entail.

    \vspace{1em} % 与上方正文稍微空开一点

     \begin{center}
         	{\bfseries Acknowledgements}
     \end{center}
     \vspace{0.5em} % 标题与正文之间空一点

     \noindent 
     
     Wenjun Shi expresses gratitude to the University at Albany-SUNY for providing a Research Internship opportunity as an international student. 
     
     Any opinions, findings and conclusions or recommendations expressed in this material are those of the author(s) and do not necessarily reflect the views of their home institutions.
    
    \vspace{1em} % 与下方参考文献空开

		\appendix
       
       \section{Reduction of the coupled expansion-coefficient equations to second-order differential equations}
       
       While the coupled first-order systems in Eqs.~\eqref{eq:coupled_ab} and \eqref{eq:coupled_cd} can be solved directly using \textsc{Mathematica} in our calculations, they can alternatively be reformulated as uncoupled second-order ordinary differential equations for the four complex expansion coefficients $a(t)$, $b(t)$, $c(t)$, and $d(t)$ under a general time-dependent driving $J(t)$. For readers interested in this mathematical structure, we present the explicit reduction below. Throughout this appendix, overdots denote derivatives with respect to time $t$, and we suppress the explicit time argument of $J(t)$ and its time derivative $\dot{J}(t) \equiv dJ(t)/dt$ where no ambiguity arises.
       
       Rewriting Eq.~\eqref{eq:coupled_ab} in overdot notation gives the coupled equations for $a$ and $b$:
       \begin{align}
       	i\hbar \dot{a} &= \left(J + \dfrac{\hbar w_1}{2}\right)a + \dfrac{\hbar w_2}{2}b, \label{eq:a_dot} \\[4pt]
       	i\hbar \dot{b} &= \dfrac{\hbar w_2}{2}a + \left(-J + \dfrac{\hbar w_1}{2}\right)b. \label{eq:b_dot}
       \end{align}
       
       From Eq.~\eqref{eq:a_dot}, we can get:
       \begin{equation}
       	\dfrac{\hbar w_2}{2}b = i\hbar \dot{a} - \left(J + \dfrac{\hbar w_1}{2}\right)a. \label{eq:b_from_a}
       \end{equation}
       Differentiating both sides of Eq.~\eqref{eq:b_from_a} with respect to $t$ and multiplying by $i\hbar$ gives
       \begin{equation}
       	\dfrac{\hbar w_2}{2}(i\hbar \dot{b}) = -\hbar^2 \ddot{a} - i\hbar\left(J + \dfrac{\hbar w_1}{2}\right)\dot{a} - i\hbar \dot{J}a. \label{eq:ibdot_from_a}
       \end{equation}
       Multiplying Eq.~\eqref{eq:b_dot} by $\dfrac{\hbar w_2}{2}$ and substituting Eq.~\eqref{eq:b_from_a} into the right-hand side yields
       \begin{align}
       	\dfrac{\hbar w_2}{2}(i\hbar \dot{b}) &= \dfrac{\hbar^2 w_2^2}{4}a + \left(-J + \dfrac{\hbar w_1}{2}\right)\left[i\hbar \dot{a} - \left(J + \dfrac{\hbar w_1}{2}\right)a\right] \nonumber \\[4pt]
       	&= i\hbar\left(-J + \dfrac{\hbar w_1}{2}\right)\dot{a} + \left[J^2 + \dfrac{\hbar^2}{4}\left(w_2^2 - w_1^2\right)\right]a. \label{eq:ibdot_from_b}
       \end{align}
       Equating the right-hand sides of Eqs.~\eqref{eq:ibdot_from_a} and \eqref{eq:ibdot_from_b}, collecting terms in $\ddot{a}$, $\dot{a}$, and $a$, and dividing through by $-\hbar^2$, we obtain the second-order differential equation for $a$:
       \begin{equation}
       	\ddot{a} + i w_1 \dot{a} + \dfrac{1}{\hbar^2}\left[J(t)^2 + i\hbar \dot{J}(t) + \dfrac{\hbar^2}{4}\left(w_2^2 - w_1^2\right)\right]a = 0. \label{eq:ode_a}
       \end{equation}
       
       Similarly, to obtain the equation for $b$, we isolate $\dfrac{\hbar w_2}{2}a$ from Eq.~\eqref{eq:b_dot}:
       \begin{equation}
       	\dfrac{\hbar w_2}{2}a = i\hbar \dot{b} - \left(-J + \dfrac{\hbar w_1}{2}\right)b. \label{eq:a_from_b}
       \end{equation}
       Differentiating Eq.~\eqref{eq:a_from_b} with respect to $t$ and multiplying by $i\hbar$ yields
       \begin{equation}
       	\dfrac{\hbar w_2}{2}(i\hbar \dot{a}) = -\hbar^2 \ddot{b} - i\hbar\left(-J + \dfrac{\hbar w_1}{2}\right)\dot{b} + i\hbar \dot{J}b. \label{eq:iadot_from_b}
       \end{equation}
       Multiplying Eq.~\eqref{eq:a_dot} by $\dfrac{\hbar w_2}{2}$ and substituting Eq.~\eqref{eq:a_from_b} gives
       \begin{align}
       	\dfrac{\hbar w_2}{2}(i\hbar \dot{a}) &= \dfrac{\hbar^2 w_2^2}{4}b + \left(J + \dfrac{\hbar w_1}{2}\right)\left[i\hbar \dot{b} - \left(-J + \dfrac{\hbar w_1}{2}\right)b\right] \nonumber \\[4pt]
       	&= i\hbar\left(J + \dfrac{\hbar w_1}{2}\right)\dot{b} + \left[J^2 + \dfrac{\hbar^2}{4}\left(w_2^2 - w_1^2\right)\right]b. \label{eq:iadot_from_a}
       \end{align}
       Equating Eqs.~\eqref{eq:iadot_from_b} and \eqref{eq:iadot_from_a} and dividing by $-\hbar^2$, we find the second-order differential equation for $b$:
       \begin{equation}
       	\ddot{b} + i w_1 \dot{b} + \dfrac{1}{\hbar^2}\left[J(t)^2 - i\hbar \dot{J}(t) + \dfrac{\hbar^2}{4}\left(w_2^2 - w_1^2\right)\right]b = 0. \label{eq:ode_b}
       \end{equation}
       
       Similarly, rewriting Eq.~\eqref{eq:coupled_cd} in overdot notation gives the coupled equations for $c$ and $d$:
       \begin{align}
       	i\hbar \dot{c} &= \left(-J - \dfrac{\hbar w_1}{2}\right)c + \dfrac{\hbar w_2}{2}d, \label{eq:c_dot} \\[4pt]
       	i\hbar \dot{d} &= \dfrac{\hbar w_2}{2}c + \left(J - \dfrac{\hbar w_1}{2}\right)d. \label{eq:d_dot}
       \end{align}
       
       From Eq.~\eqref{eq:c_dot}, we write
       \begin{equation}
       	\dfrac{\hbar w_2}{2}d = i\hbar \dot{c} + \left(J + \dfrac{\hbar w_1}{2}\right)c. \label{eq:d_from_c}
       \end{equation}
       Differentiating Eq.~\eqref{eq:d_from_c} with respect to $t$ and multiplying by $i\hbar$ yields
       \begin{equation}
       	\dfrac{\hbar w_2}{2}(i\hbar \dot{d}) = -\hbar^2 \ddot{c} + i\hbar\left(J + \dfrac{\hbar w_1}{2}\right)\dot{c} + i\hbar \dot{J}c. \label{eq:iddot_from_c}
       \end{equation}
       Multiplying Eq.~\eqref{eq:d_dot} by $\dfrac{\hbar w_2}{2}$ and substituting Eq.~\eqref{eq:d_from_c} gives
       \begin{align}
       	\dfrac{\hbar w_2}{2}(i\hbar \dot{d}) &= \dfrac{\hbar^2 w_2^2}{4}c + \left(J - \dfrac{\hbar w_1}{2}\right)\left[i\hbar \dot{c} + \left(J + \dfrac{\hbar w_1}{2}\right)c\right] \nonumber \\[4pt]
       	&= i\hbar\left(J - \dfrac{\hbar w_1}{2}\right)\dot{c} + \left[J^2 + \dfrac{\hbar^2}{4}\left(w_2^2 - w_1^2\right)\right]c. \label{eq:iddot_from_d}
       \end{align}
       Equating Eqs.~\eqref{eq:iddot_from_c} and \eqref{eq:iddot_from_d} and dividing by $-\hbar^2$, we obtain the second-order differential equation for $c$:
       \begin{equation}
       	\ddot{c} - i w_1 \dot{c} + \dfrac{1}{\hbar^2}\left[J(t)^2 - i\hbar \dot{J}(t) + \dfrac{\hbar^2}{4}\left(w_2^2 - w_1^2\right)\right]c = 0. \label{eq:ode_c}
       \end{equation}
       
       Similarly, from Eq.~\eqref{eq:d_dot} we express $\dfrac{\hbar w_2}{2}c$ as
       \begin{equation}
       	\dfrac{\hbar w_2}{2}c = i\hbar \dot{d} - \left(J - \dfrac{\hbar w_1}{2}\right)d. \label{eq:c_from_d}
       \end{equation}
       Differentiating Eq.~\eqref{eq:c_from_d} with respect to $t$ and multiplying by $i\hbar$ gives
       \begin{equation}
       	\dfrac{\hbar w_2}{2}(i\hbar \dot{c}) = -\hbar^2 \ddot{d} - i\hbar\left(J - \dfrac{\hbar w_1}{2}\right)\dot{d} - i\hbar \dot{J}d. \label{eq:icdot_from_d}
       \end{equation}
       Multiplying Eq.~\eqref{eq:c_dot} by $\dfrac{\hbar w_2}{2}$ and substituting Eq.~\eqref{eq:c_from_d} yields
       \begin{align}
       	\dfrac{\hbar w_2}{2}(i\hbar \dot{c}) &= \dfrac{\hbar^2 w_2^2}{4}d - \left(J + \dfrac{\hbar w_1}{2}\right)\left[i\hbar \dot{d} - \left(J - \dfrac{\hbar w_1}{2}\right)d\right] \nonumber \\[4pt]
       	&= -i\hbar\left(J + \dfrac{\hbar w_1}{2}\right)\dot{d} + \left[J^2 + \dfrac{\hbar^2}{4}\left(w_2^2 - w_1^2\right)\right]d. \label{eq:icdot_from_c}
       \end{align}
       Equating Eqs.~\eqref{eq:icdot_from_d} and \eqref{eq:icdot_from_c} and dividing by $-\hbar^2$, we arrive at the second-order differential equation for $d$:
       \begin{equation}
       	\ddot{d} - i w_1 \dot{d} + \dfrac{1}{\hbar^2}\left[J(t)^2 + i\hbar \dot{J}(t) + \dfrac{\hbar^2}{4}\left(w_2^2 - w_1^2\right)\right]d = 0. \label{eq:ode_d}
       \end{equation}
       
       Finally, because each second-order differential equation requires both the expansion coefficient and its first time derivative at the initial time $t_0$, the initial conditions for $\dot{a}(t_0)$, $\dot{b}(t_0)$, $\dot{c}(t_0)$, and $\dot{d}(t_0)$ are determined directly by evaluating Eqs.~\eqref{eq:a_dot}--\eqref{eq:b_dot} and \eqref{eq:c_dot}--\eqref{eq:d_dot} at $t = t_0$ in terms of the initial expansion coefficients $a(t_0)$, $b(t_0)$, $c(t_0)$, and $d(t_0)$:
       \begin{align}
       	\dot{a}(t_0) &= \dfrac{1}{i\hbar}\left[\left(J(t_0) + \dfrac{\hbar w_1}{2}\right)a(t_0) + \dfrac{\hbar w_2}{2}b(t_0)\right], \label{eq:ic_adot} \\[4pt]
       	\dot{b}(t_0) &= \dfrac{1}{i\hbar}\left[\dfrac{\hbar w_2}{2}a(t_0) + \left(-J(t_0) + \dfrac{\hbar w_1}{2}\right)b(t_0)\right], \label{eq:ic_bdot} \\[4pt]
       	\dot{c}(t_0) &= \dfrac{1}{i\hbar}\left[\left(-J(t_0) - \dfrac{\hbar w_1}{2}\right)c(t_0) + \dfrac{\hbar w_2}{2}d(t_0)\right], \label{eq:ic_cdot} \\[4pt]
       	\dot{d}(t_0) &= \dfrac{1}{i\hbar}\left[\dfrac{\hbar w_2}{2}c(t_0) + \left(J(t_0) - \dfrac{\hbar w_1}{2}\right)d(t_0)\right]. \label{eq:ic_ddot}
       \end{align}
		
		\section{Analytic solution of wave function for two types of interaction as $J(t)=pt$ and $J(t)=p_{1}/(p_{2}+t)$}

     \rev{In this appendix, we present the analytical form of four time-dependent expansion coefficients of the quantum state as \(a(t), b(t), c(t), d(t)\) for typical six initial states, which have been clearly shown in Eqs.~\eqref{eq:firstkindstates} and \eqref{eq:secondkindstates} respectively. Here, we take them together and refer to them sequentially as the first to sixth initial states:
     \begin{align*}
     	\text{First:} \quad & \left(\sqrt{\frac{1}{2}},0,\sqrt{\frac{1}{2}},0\right), \\
     	\text{Second:} \quad & \left(\frac{1+\sqrt{3}}{4},\frac{\sqrt{3}-1}{4},\frac{1+\sqrt{3}}{4},-\frac{\sqrt{3}-1}{4}\right), \\
     	\text{Third:} \quad & \left(\frac{1}{2},\frac{1}{2},\frac{1}{2},-\frac{1}{2}\right), \\
     	\text{Fourth:} \quad & \left(\sqrt{\frac{1}{2}},\sqrt{\frac{1}{2}},0,0\right), \\
     	\text{Fifth:} \quad & \left(\sqrt{\frac{1}{10}},\sqrt{\frac{2}{10}},\sqrt{\frac{3}{10}},\sqrt{\frac{4}{10}}\right), \\
     	\text{Sixth:} \quad & \left(\sqrt{\frac{3}{10}},\sqrt{\frac{1}{10}},\sqrt{\frac{4}{10}},-\sqrt{\frac{2}{10}}\right).
     \end{align*}
          Moreover, the wave function solutions for these six initial states are established upon two different types of interactions. Specifically, we take the first type of interaction as \(J(t) = pt\), and the second type as \(J(t) = p_1/(p_2+t)\), based on the general research model shown in Eq.~\eqref{eq:hamiltonian}. }

    \rev{Note that the solution is obtained with Eqs.~\eqref{eq:coupled_ab} and \eqref{eq:solu_treat9} based on the respective initial quantum states \(a(0), b(0), c(0), d(0)\). We strongly recommend reading our illuminating derivation process from Eq.~\eqref{eq:solu_treat1} to Eq.~\eqref{eq:solu_treat9} to understand our efficient method for deriving \(a(t), b(t), c(t), d(t)\). Here, we should emphasize that while one could obtain the solution directly from Appendix A, in reality, it is much harder to do so, as we have experienced in practice. Instead, we utilize a system of coupled first-order differential equations, as shown in Eqs.~\eqref{eq:coupled_ab}, to solve the problem, accompanied by the formula given in Eq.~\eqref{eq:solu_treat9} which reflects the special feature of the system Hamiltonian we study. One might be able to obtain the solutions directly, but our method is much easier and more meaningful, as it exploits the underlying structure of the system Hamiltonian.}

    \rev{As the solutions below involve two kinds of special functions \cite{abramowitz1965}, we provide their brief definitions in advance. First, ${}_1F_1(\alpha; \gamma; z)$ denotes the confluent hypergeometric function of the first kind (Kummer's function), defined by the power series
    	\begin{equation}
    		{}_1F_1(\alpha; \gamma; z) = \sum_{n=0}^{\infty} \frac{(\alpha)_n}{(\gamma)_n} \frac{z^n}{n!},
    	\end{equation}
    	where $(\alpha)_n = \alpha(\alpha+1)\cdots(\alpha+n-1)$ is the Pochhammer symbol with $(\alpha)_0 = 1$, and $\gamma \notin \{0, -1, -2, \dots\}$. Second, $J_\nu(z)$ denotes the Bessel function of the first kind of order $\nu$, defined as
    	\begin{equation}
    		J_\nu(z) = \sum_{m=0}^{\infty} \frac{(-1)^m}{m!\,\Gamma(m+\nu+1)} \left(\frac{z}{2}\right)^{2m+\nu},
    	\end{equation}
    	where $\Gamma(\cdot)$ is the standard Gamma function.}

		1. \rev{The first type of interaction: $J(t) = pt$}
		
		The solution of first initial quantum state:

  \begin{align}
	a(t) &= \frac{1}{\sqrt{2}} \exp\!\left[-\frac{i}{2\hbar} t (p\, t + \hbar \omega_1)\right]
	\, {}_1F_1\!\left( \frac{i \hbar \omega_2^2}{16 p};\; \frac{1}{2};\; \frac{i p\, t^2}{\hbar} \right), \\
	b(t) &= -\frac{i}{2\sqrt{2}} \, t \, \omega_2 \,
	\exp\!\left[-\frac{i}{2\hbar} t (p\, t + \hbar \omega_1)\right]
	\, {}_1F_1\!\left( 1 + \frac{i \hbar \omega_2^2}{16 p};\; \frac{3}{2};\; \frac{i p\, t^2}{\hbar} \right), \\
	c(t) &= \frac{1}{\sqrt{2}} \exp\!\left[-\frac{i}{2\hbar} t (p\, t - \hbar \omega_1)\right]
	\, {}_1F_1\!\left( \frac{1}{2} + \frac{i \hbar \omega_2^2}{16 p};\; \frac{1}{2};\; \frac{i p\, t^2}{\hbar} \right), \\
	d(t) &= -\frac{i}{2\sqrt{2}} \, t \, \omega_2 \,
	\exp\!\left[-\frac{i}{2\hbar} t (p\, t - \hbar \omega_1)\right]
	\, {}_1F_1\!\left( \frac{1}{2} + \frac{i \hbar \omega_2^2}{16 p};\; \frac{3}{2};\; \frac{i p\, t^2}{\hbar} \right).
  \end{align}

	The solution of second initial quantum state:

\begin{align}
	a(t) &= \frac{1}{8}\exp\!\left(-\frac{i}{2\hbar}t\left(p t+\hbar\omega_1\right)\right)
	\Big\{
	2\left(1+\sqrt{3}\right)\,{}_1F_1\left(\frac{i\hbar\omega_2^2}{16p};\;\frac12;\;\frac{i p t^2}{\hbar}\right)
	-i\left(-1+\sqrt{3}\right)t\omega_2\,{}_1F_1\left(\frac12+\frac{i\hbar\omega_2^2}{16p};\;\frac32;\;\frac{i p t^2}{\hbar}\right)
	\Big\}, \\[4pt]
	b(t) &= \frac{1}{8}\exp\!\left(-\frac{i}{2\hbar}t\left(p t+\hbar\omega_1\right)\right)
	\Big\{
	2\left(-1+\sqrt{3}\right)\,{}_1F_1\left(\frac12+\frac{i\hbar\omega_2^2}{16p};\;\frac12;\;\frac{i p t^2}{\hbar}\right)
	-i\left(1+\sqrt{3}\right)t\omega_2\,{}_1F_1\left(1+\frac{i\hbar\omega_2^2}{16p};\;\frac32;\;\frac{i p t^2}{\hbar}\right)
	\Big\}, \\[4pt]
	c(t) &= \frac{1}{8}\exp\!\left(-\frac{i}{2\hbar}t\left(p t-\hbar\omega_1\right)\right)
	\Big\{
	2\left(1+\sqrt{3}\right)\,{}_1F_1\left(\frac12+\frac{i\hbar\omega_2^2}{16p};\;\frac12;\;\frac{i p t^2}{\hbar}\right)
	+i\left(-1+\sqrt{3}\right)t\omega_2\,{}_1F_1\left(1+\frac{i\hbar\omega_2^2}{16p};\;\frac32;\;\frac{i p t^2}{\hbar}\right)
	\Big\}, \\[4pt]
	d(t) &= -\frac{1}{8}\exp\!\left(-\frac{i}{2\hbar}t\left(p t-\hbar\omega_1\right)\right)
	\Big\{
	2\left(-1+\sqrt{3}\right)\,{}_1F_1\left(\frac{i\hbar\omega_2^2}{16p};\;\frac12;\;\frac{i p t^2}{\hbar}\right)
	+i\left(1+\sqrt{3}\right)t\omega_2\,{}_1F_1\left(\frac12+\frac{i\hbar\omega_2^2}{16p};\;\frac32;\;\frac{i p t^2}{\hbar}\right)
	\Big\}.
\end{align}

	The solution of third initial quantum state:

  \begin{align}
	a(t) &= \frac{1}{4} \exp\!\left[-\frac{i}{2\hbar} t (p\, t + \hbar \omega_1)\right]
	\Big\{ 2\,{}_1F_1\!\left( \frac{i \hbar \omega_2^2}{16 p};\; \frac{1}{2};\; \frac{i p\, t^2}{\hbar} \right)
	- i t \omega_2 \,{}_1F_1\!\left( \frac12+\frac{i \hbar \omega_2^2}{16 p};\; \frac{3}{2};\; \frac{i p\, t^2}{\hbar} \right) \Big\}, \\
	b(t) &= \frac{1}{4} \exp\!\left[-\frac{i}{2\hbar} t (p\, t + \hbar \omega_1)\right]
	\Big\{ 2\,{}_1F_1\!\left( \frac12+\frac{i \hbar \omega_2^2}{16 p};\; \frac{1}{2};\; \frac{i p\, t^2}{\hbar} \right)
	- i t \omega_2 \,{}_1F_1\!\left( 1+\frac{i \hbar \omega_2^2}{16 p};\; \frac{3}{2};\; \frac{i p\, t^2}{\hbar} \right) \Big\}, \\
	c(t) &= \frac{1}{4} \exp\!\left[-\frac{i}{2\hbar} t (p\, t - \hbar \omega_1)\right]
	\Big\{ 2\,{}_1F_1\!\left( \frac12+\frac{i \hbar \omega_2^2}{16 p};\; \frac{1}{2};\; \frac{i p\, t^2}{\hbar} \right)
	+ i t \omega_2 \,{}_1F_1\!\left( 1+\frac{i \hbar \omega_2^2}{16 p};\; \frac{3}{2};\; \frac{i p\, t^2}{\hbar} \right) \Big\}, \\
	d(t) &= -\frac{1}{4} \exp\!\left[-\frac{i}{2\hbar} t (p\, t - \hbar \omega_1)\right]
	\Big\{ 2\,{}_1F_1\!\left( \frac{i \hbar \omega_2^2}{16 p};\; \frac{1}{2};\; \frac{i p\, t^2}{\hbar} \right)
	+ i t \omega_2 \,{}_1F_1\!\left( \frac12+\frac{i \hbar \omega_2^2}{16 p};\; \frac{3}{2};\; \frac{i p\, t^2}{\hbar} \right) \Big\}.
  \end{align}

		The solution of fourth initial quantum state:

		\begin{align}
			a(t) &= \frac{1}{2\sqrt{2}} \exp\!\left(-\frac{i}{2\hbar} t\left(p t+\hbar\omega_1\right)\right)
			\Big\{
			2\,{}_1F_1\left(\frac{i\hbar\omega_2^2}{16p};\;\frac12;\;\frac{i p t^2}{\hbar}\right)
			-i t\omega_2\,{}_1F_1\left(\frac12+\frac{i\hbar\omega_2^2}{16p};\;\frac32;\;\frac{i p t^2}{\hbar}\right)
			\Big\}, \\[4pt]
			b(t) &= \frac{1}{2\sqrt{2}} \exp\!\left(-\frac{i}{2\hbar} t\left(p t+\hbar\omega_1\right)\right)
			\Big\{
			2\,{}_1F_1\left(\frac12+\frac{i\hbar\omega_2^2}{16p};\;\frac12;\;\frac{i p t^2}{\hbar}\right)
			-i t\omega_2\,{}_1F_1\left(1+\frac{i\hbar\omega_2^2}{16p};\;\frac32;\;\frac{i p t^2}{\hbar}\right)
			\Big\}, \\[4pt]
			c(t) &= 0, \\[4pt]
			d(t) &= 0.
		\end{align}
		
		The solution of fifth initial quantum state:

		\begin{align}
			a(t) &= \frac{1}{2\sqrt{5}} \exp\!\left(-\frac{i}{2\hbar} t\left(p t+\hbar\omega_1\right)\right)
			\Big\{
			\sqrt{2}\,{}_1F_1\left(\frac{i\hbar\omega_2^2}{16p};\;\frac12;\;\frac{i p t^2}{\hbar}\right)
			-i t\omega_2\,{}_1F_1\left(\frac12+\frac{i\hbar\omega_2^2}{16p};\;\frac32;\;\frac{i p t^2}{\hbar}\right)
			\Big\}, \\[4pt]
			b(t) &= \frac{1}{4\sqrt{5}} \exp\!\left(-\frac{i}{2\hbar} t\left(p t+\hbar\omega_1\right)\right)
			\Big\{
			4\,{}_1F_1\left(\frac12+\frac{i\hbar\omega_2^2}{16p};\;\frac12;\;\frac{i p t^2}{\hbar}\right)
			-i\sqrt{2}\,t\omega_2\,{}_1F_1\left(1+\frac{i\hbar\omega_2^2}{16p};\;\frac32;\;\frac{i p t^2}{\hbar}\right)
			\Big\}, \\[4pt]
			c(t) &= \frac{1}{\sqrt{10}} \exp\!\left(-\frac{i}{2\hbar} t\left(p t-\hbar\omega_1\right)\right)
			\Big\{
			\sqrt{3}\,{}_1F_1\left(\frac12+\frac{i\hbar\omega_2^2}{16p};\;\frac12;\;\frac{i p t^2}{\hbar}\right)
			-i t\omega_2\,{}_1F_1\left(1+\frac{i\hbar\omega_2^2}{16p};\;\frac32;\;\frac{i p t^2}{\hbar}\right)
			\Big\}, \\[4pt]
			d(t) &= \frac{1}{2\sqrt{10}} \exp\!\left(-\frac{i}{2\hbar} t\left(p t-\hbar\omega_1\right)\right)
			\Big\{
			4\,{}_1F_1\left(\frac{i\hbar\omega_2^2}{16p};\;\frac12;\;\frac{i p t^2}{\hbar}\right)
			-i\sqrt{3}\,t\omega_2\,{}_1F_1\left(\frac12+\frac{i\hbar\omega_2^2}{16p};\;\frac32;\;\frac{i p t^2}{\hbar}\right)
			\Big\}.
		\end{align}
		
	The solution of sixth initial quantum state:
	
	\begin{align}
		a(t) &= \frac{1}{2\sqrt{10}} \exp\!\left(-\frac{i}{2\hbar} t\left(p t+\hbar\omega_1\right)\right)
		\Big\{
		2\sqrt{3}\,{}_1F_1\left(\frac{i\hbar\omega_2^2}{16p};\;\frac12;\;\frac{i p t^2}{\hbar}\right)
		-i t\omega_2\,{}_1F_1\left(\frac12+\frac{i\hbar\omega_2^2}{16p};\;\frac32;\;\frac{i p t^2}{\hbar}\right)
		\Big\}, \\[4pt]
		b(t) &= \frac{1}{2\sqrt{10}} \exp\!\left(-\frac{i}{2\hbar} t\left(p t+\hbar\omega_1\right)\right)
		\Big\{
		2\,{}_1F_1\left(\frac12+\frac{i\hbar\omega_2^2}{16p};\;\frac12;\;\frac{i p t^2}{\hbar}\right)
		-i\sqrt{3}\,t\omega_2\,{}_1F_1\left(1+\frac{i\hbar\omega_2^2}{16p};\;\frac32;\;\frac{i p t^2}{\hbar}\right)
		\Big\}, \\[4pt]
		c(t) &= \frac{1}{2\sqrt{5}} \exp\!\left(-\frac{i}{2\hbar} t\left(p t-\hbar\omega_1\right)\right)
		\Big\{
		2\sqrt{2}\,{}_1F_1\left(\frac12+\frac{i\hbar\omega_2^2}{16p};\;\frac12;\;\frac{i p t^2}{\hbar}\right)
		+i t\omega_2\,{}_1F_1\left(1+\frac{i\hbar\omega_2^2}{16p};\;\frac32;\;\frac{i p t^2}{\hbar}\right)
		\Big\}, \\[4pt]
		d(t) &= -\frac{1}{2\sqrt{5}} \exp\!\left(-\frac{i}{2\hbar} t\left(p t-\hbar\omega_1\right)\right)
		\Big\{
		2\,{}_1F_1\left(\frac{i\hbar\omega_2^2}{16p};\;\frac12;\;\frac{i p t^2}{\hbar}\right)
		+i\sqrt{2}\,t\omega_2\,{}_1F_1\left(\frac12+\frac{i\hbar\omega_2^2}{16p};\;\frac32;\;\frac{i p t^2}{\hbar}\right)
		\Big\}.
	\end{align}
    
	2. \rev{The second type of interaction: $J(t)=p_1/(p_2+t)$}

	The solution of first initial quantum state:
	
\begin{align}
	a(t) &= \frac{\pi\omega_2}{4\sqrt{2}}\sqrt{p_2(p_2+t)}\operatorname{sech}\!\left(\frac{\pi p_1}{\hbar}\right)\mathrm{e}^{-\frac{i}{2}\omega_1 t}
	\Big\{ J_{-\frac12-\frac{ip_1}{\hbar}}\!\left(\frac{(p_2+t)\omega_2}{2}\right)
	J_{-\frac12+\frac{ip_1}{\hbar}}\!\left(\frac{p_2\omega_2}{2}\right) \notag\\
	&\qquad + J_{\frac12-\frac{ip_1}{\hbar}}\!\left(\frac{p_2\omega_2}{2}\right)
	J_{\frac12+\frac{ip_1}{\hbar}}\!\left(\frac{(p_2+t)\omega_2}{2}\right) \Big\},\label{eq:B25}\\[8pt]
	b(t) &= \frac{i\pi\omega_2}{4\sqrt{2}}\sqrt{p_2(p_2+t)}\operatorname{sech}\!\left(\frac{\pi p_1}{\hbar}\right)\mathrm{e}^{-\frac{i}{2}\omega_1 t}
	\Big\{ -J_{\frac12-\frac{ip_1}{\hbar}}\!\left(\frac{(p_2+t)\omega_2}{2}\right)
	J_{-\frac12+\frac{ip_1}{\hbar}}\!\left(\frac{p_2\omega_2}{2}\right) \notag\\
	&\qquad + J_{\frac12-\frac{ip_1}{\hbar}}\!\left(\frac{p_2\omega_2}{2}\right)
	J_{-\frac12+\frac{ip_1}{\hbar}}\!\left(\frac{(p_2+t)\omega_2}{2}\right) \Big\},\label{eq:B26}\\[8pt]
	c(t) &= \frac{\pi\omega_2}{4\sqrt{2}}\sqrt{p_2(p_2+t)}\operatorname{sech}\!\left(\frac{\pi p_1}{\hbar}\right)\mathrm{e}^{+\frac{i}{2}\omega_1 t}
	\Big\{ J_{-\frac12-\frac{ip_1}{\hbar}}\!\left(\frac{p_2\omega_2}{2}\right)
	J_{-\frac12+\frac{ip_1}{\hbar}}\!\left(\frac{(p_2+t)\omega_2}{2}\right) \notag\\
	&\qquad + J_{\frac12-\frac{ip_1}{\hbar}}\!\left(\frac{(p_2+t)\omega_2}{2}\right)
	J_{\frac12+\frac{ip_1}{\hbar}}\!\left(\frac{p_2\omega_2}{2}\right) \Big\},\label{eq:B27}\\[8pt]
	d(t) &= \frac{i\pi\omega_2}{4\sqrt{2}}\sqrt{p_2(p_2+t)}\operatorname{sech}\!\left(\frac{\pi p_1}{\hbar}\right)\mathrm{e}^{+\frac{i}{2}\omega_1 t}
	\Big\{ J_{-\frac12-\frac{ip_1}{\hbar}}\!\left(\frac{(p_2+t)\omega_2}{2}\right)
	J_{\frac12+\frac{ip_1}{\hbar}}\!\left(\frac{p_2\omega_2}{2}\right) \notag\\
	&\qquad - J_{-\frac12-\frac{ip_1}{\hbar}}\!\left(\frac{p_2\omega_2}{2}\right)
	J_{\frac12+\frac{ip_1}{\hbar}}\!\left(\frac{(p_2+t)\omega_2}{2}\right) \Big\}.\label{eq:B28}
\end{align}

	The solution of second initial quantum state:

\begin{align}
	a(t) &= \frac{\pi e^{-\frac{i}{2}\omega_1 t} \sqrt{\frac{p_2+t}{p_2}} \operatorname{sech}\!\left(\frac{\pi p_1}{\hbar}\right)}{16\hbar}
	\Big\{ \Big[ -(1+\sqrt{3})p_2\omega_2\hbar J_{-\frac32-\frac{ip_1}{\hbar}}\!\left(\frac{p_2\omega_2}{2}\right) \notag\\
	&\qquad - i \big( 4(1+\sqrt{3})p_1 - 2i(1+\sqrt{3})\hbar + (-1+\sqrt{3})p_2\omega_2\hbar \big) J_{-\frac12-\frac{ip_1}{\hbar}}\!\left(\frac{p_2\omega_2}{2}\right) \Big] J_{\frac12+\frac{ip_1}{\hbar}}\!\left(\frac{(p_2+t)\omega_2}{2}\right) \notag\\
	&\qquad + J_{-\frac12-\frac{ip_1}{\hbar}}\!\left(\frac{(p_2+t)\omega_2}{2}\right) \Big[ \big( 4i(1+\sqrt{3})p_1 + 2(1+\sqrt{3})\hbar + i(-1+\sqrt{3})p_2\omega_2\hbar \big) J_{\frac12+\frac{ip_1}{\hbar}}\!\left(\frac{p_2\omega_2}{2}\right) \notag\\
	&\qquad - (1+\sqrt{3})p_2\omega_2\hbar J_{\frac32+\frac{ip_1}{\hbar}}\!\left(\frac{p_2\omega_2}{2}\right) \Big] \Big\},\label{eq:aExprJ}\\[8pt]
	b(t) &= \frac{\pi e^{-\frac{i}{2}\omega_1 t} \sqrt{\frac{p_2+t}{p_2}} \operatorname{sech}\!\left(\frac{\pi p_1}{\hbar}\right)}{32\hbar}
	\Big\{ -i(1+\sqrt{3})p_2\omega_2\hbar J_{-\frac32-\frac{ip_1}{\hbar}}\!\left(\frac{p_2\omega_2}{2}\right) J_{-\frac12+\frac{ip_1}{\hbar}}\!\left(\frac{(p_2+t)\omega_2}{2}\right) \notag\\
	&\qquad + \Big[ 2 \big( 2(1+\sqrt{3})p_1 - i(1+\sqrt{3})\hbar + (-1+\sqrt{3})p_2\omega_2\hbar \big) J_{-\frac12-\frac{ip_1}{\hbar}}\!\left(\frac{p_2\omega_2}{2}\right) \notag\\
	&\qquad + i(1+\sqrt{3})p_2\omega_2\hbar J_{\frac12-\frac{ip_1}{\hbar}}\!\left(\frac{p_2\omega_2}{2}\right) \Big] J_{-\frac12+\frac{ip_1}{\hbar}}\!\left(\frac{(p_2+t)\omega_2}{2}\right) \notag\\
	&\qquad + 2 J_{\frac12-\frac{ip_1}{\hbar}}\!\left(\frac{(p_2+t)\omega_2}{2}\right) \Big[ \big( 4(1+\sqrt{3})p_1 - 2i(1+\sqrt{3})\hbar + (-1+\sqrt{3})p_2\omega_2\hbar \big) J_{\frac12+\frac{ip_1}{\hbar}}\!\left(\frac{p_2\omega_2}{2}\right) \notag\\
	&\qquad + i(1+\sqrt{3})p_2\omega_2\hbar J_{\frac32+\frac{ip_1}{\hbar}}\!\left(\frac{p_2\omega_2}{2}\right) \Big] \Big\},\label{eq:bExprJ}\\[8pt]
	c(t) &= \frac{\pi e^{\frac{i}{2}\omega_1 t} \sqrt{\frac{p_2+t}{p_2}} \operatorname{sech}\!\left(\frac{\pi p_1}{\hbar}\right)}{32\hbar}
	\Big\{ i(-1+\sqrt{3})p_2\omega_2\hbar J_{-\frac32-\frac{ip_1}{\hbar}}\!\left(\frac{p_2\omega_2}{2}\right) J_{-\frac12+\frac{ip_1}{\hbar}}\!\left(\frac{(p_2+t)\omega_2}{2}\right) \notag\\
	&\qquad + \Big[ 2 \big( -2(-1+\sqrt{3})p_1 + i(-1+\sqrt{3})\hbar + (1+\sqrt{3})p_2\omega_2\hbar \big) J_{-\frac12-\frac{ip_1}{\hbar}}\!\left(\frac{p_2\omega_2}{2}\right) \notag\\
	&\qquad - i(-1+\sqrt{3})p_2\omega_2\hbar J_{\frac12-\frac{ip_1}{\hbar}}\!\left(\frac{p_2\omega_2}{2}\right) \Big] J_{-\frac12+\frac{ip_1}{\hbar}}\!\left(\frac{(p_2+t)\omega_2}{2}\right) \notag\\
	&\qquad + 2 J_{\frac12-\frac{ip_1}{\hbar}}\!\left(\frac{(p_2+t)\omega_2}{2}\right) \Big[ \big( -4(-1+\sqrt{3})p_1 + 2i(-1+\sqrt{3})\hbar + (1+\sqrt{3})p_2\omega_2\hbar \big) J_{\frac12+\frac{ip_1}{\hbar}}\!\left(\frac{p_2\omega_2}{2}\right) \notag\\
	&\qquad - i(-1+\sqrt{3})p_2\omega_2\hbar J_{\frac32+\frac{ip_1}{\hbar}}\!\left(\frac{p_2\omega_2}{2}\right) \Big] \Big\},\label{eq:cExprJ}\\[8pt]
	d(t) &= \frac{\pi e^{\frac{i}{2}\omega_1 t} \sqrt{\frac{p_2+t}{p_2}} \operatorname{sech}\!\left(\frac{\pi p_1}{\hbar}\right)}{16\hbar}
	\Big\{ \Big[ (-1+\sqrt{3})p_2\omega_2\hbar J_{-\frac32-\frac{ip_1}{\hbar}}\!\left(\frac{p_2\omega_2}{2}\right) \notag\\
	&\qquad + \big( 4i(-1+\sqrt{3})p_1 + 2(-1+\sqrt{3})\hbar - i(1+\sqrt{3})p_2\omega_2\hbar \big) J_{-\frac12-\frac{ip_1}{\hbar}}\!\left(\frac{p_2\omega_2}{2}\right) \Big] J_{\frac12+\frac{ip_1}{\hbar}}\!\left(\frac{(p_2+t)\omega_2}{2}\right) \notag\\
	&\qquad + J_{-\frac12-\frac{ip_1}{\hbar}}\!\left(\frac{(p_2+t)\omega_2}{2}\right) \Big[ \big( -4i(-1+\sqrt{3})p_1 - 2(-1+\sqrt{3})\hbar + i(1+\sqrt{3})p_2\omega_2\hbar \big) J_{\frac12+\frac{ip_1}{\hbar}}\!\left(\frac{p_2\omega_2}{2}\right) \notag\\
	&\qquad + (-1+\sqrt{3})p_2\omega_2\hbar J_{\frac32+\frac{ip_1}{\hbar}}\!\left(\frac{p_2\omega_2}{2}\right) \Big] \Big\}.\label{eq:dExprJ}
\end{align}

	The solution of third initial quantum state:
    
\begin{align}
	a(t) &= \frac{\pi\omega_2}{8}e^{-\frac{i}{2}\omega_1 t}\sqrt{1+\frac{t}{p_2}}\operatorname{sech}\!\left(\frac{\pi p_1}{\hbar}\right)
	\Big\{ (-i)J_{-\frac12-\frac{ip_1}{\hbar}}\!\left(\frac{p_2\omega_2}{2}\right)
	J_{\frac12+\frac{ip_1}{\hbar}}\!\left(\frac{(p_2+t)\omega_2}{2}\right)
	+J_{\frac12-\frac{ip_1}{\hbar}}\!\left(\frac{p_2\omega_2}{2}\right)
	J_{\frac12+\frac{ip_1}{\hbar}}\!\left(\frac{(p_2+t)\omega_2}{2}\right) \notag\\
	&\qquad +J_{-\frac12-\frac{ip_1}{\hbar}}\!\left(\frac{(p_2+t)\omega_2}{2}\right)
	\big[\big(4i\tfrac{p_1}{\hbar}+2+ip_2\omega_2\big)J_{\frac12+\frac{ip_1}{\hbar}}\!\left(\frac{p_2\omega_2}{2}\right)
	-p_2\omega_2 J_{\frac32+\frac{ip_1}{\hbar}}\!\left(\frac{p_2\omega_2}{2}\right)\big]\Big\},\label{eq:B29}\\[8pt]
	b(t) &= \frac{\pi}{16\hbar}e^{-\frac{i}{2}\omega_1 t}\sqrt{1+\frac{t}{p_2}}\operatorname{sech}\!\left(\frac{\pi p_1}{\hbar}\right)
	\Big\{ -i p_2\omega_2\hbar\,J_{-\frac32-\frac{ip_1}{\hbar}}\!\left(\frac{p_2\omega_2}{2}\right)
	J_{-\frac12+\frac{ip_1}{\hbar}}\!\left(\frac{(p_2+t)\omega_2}{2}\right) \notag\\
	&\qquad +\big[2\big(2p_1+(-i+p_2\omega_2)\hbar\big)J_{-\frac12-\frac{ip_1}{\hbar}}\!\left(\frac{p_2\omega_2}{2}\right)
	+i p_2\omega_2\hbar\,J_{\frac12-\frac{ip_1}{\hbar}}\!\left(\frac{p_2\omega_2}{2}\right)\big]
	J_{-\frac12+\frac{ip_1}{\hbar}}\!\left(\frac{(p_2+t)\omega_2}{2}\right) \notag\\
	&\qquad +2J_{\frac12-\frac{ip_1}{\hbar}}\!\left(\frac{(p_2+t)\omega_2}{2}\right)
	\big[\big(4p_1+(-2i+p_2\omega_2)\hbar\big)J_{\frac12+\frac{ip_1}{\hbar}}\!\left(\frac{p_2\omega_2}{2}\right)
	+i p_2\omega_2\hbar\,J_{\frac32+\frac{ip_1}{\hbar}}\!\left(\frac{p_2\omega_2}{2}\right)\big]\Big\},\label{eq:B30}\\[8pt]
	c(t) &= \frac{i\pi}{16\hbar}e^{\frac{i}{2}\omega_1 t}\sqrt{1+\frac{t}{p_2}}\operatorname{sech}\!\left(\frac{\pi p_1}{\hbar}\right)
	\Big\{ p_2\omega_2\hbar\,J_{-\frac32-\frac{ip_1}{\hbar}}\!\left(\frac{p_2\omega_2}{2}\right)
	J_{-\frac12+\frac{ip_1}{\hbar}}\!\left(\frac{(p_2+t)\omega_2}{2}\right) \notag\\
	&\qquad +\big[2\big(2ip_1+\hbar-ip_2\omega_2\hbar\big)J_{-\frac12-\frac{ip_1}{\hbar}}\!\left(\frac{p_2\omega_2}{2}\right)
	-p_2\omega_2\hbar\,J_{\frac12-\frac{ip_1}{\hbar}}\!\left(\frac{p_2\omega_2}{2}\right)\big]
	J_{-\frac12+\frac{ip_1}{\hbar}}\!\left(\frac{(p_2+t)\omega_2}{2}\right) \notag\\
	&\qquad +2J_{\frac12-\frac{ip_1}{\hbar}}\!\left(\frac{(p_2+t)\omega_2}{2}\right)
	\big[\big(4ip_1+(2-ip_2\omega_2)\hbar\big)J_{\frac12+\frac{ip_1}{\hbar}}\!\left(\frac{p_2\omega_2}{2}\right)
	-p_2\omega_2\hbar\,J_{\frac32+\frac{ip_1}{\hbar}}\!\left(\frac{p_2\omega_2}{2}\right)\big]\Big\},\label{eq:B31}\\[8pt]
	d(t) &= \frac{\pi}{8\hbar}e^{\frac{i}{2}\omega_1 t}\sqrt{1+\frac{t}{p_2}}\operatorname{sech}\!\left(\frac{\pi p_1}{\hbar}\right)
	\Big\{ p_2\omega_2\hbar\big[(-i)J_{-\frac12-\frac{ip_1}{\hbar}}\!\left(\frac{p_2\omega_2}{2}\right)
	-J_{\frac12-\frac{ip_1}{\hbar}}\!\left(\frac{p_2\omega_2}{2}\right)\big]
	J_{\frac12+\frac{ip_1}{\hbar}}\!\left(\frac{(p_2+t)\omega_2}{2}\right) \notag\\
	&\qquad +J_{-\frac12-\frac{ip_1}{\hbar}}\!\left(\frac{(p_2+t)\omega_2}{2}\right)
	\big[(-4ip_1-2\hbar+ip_2\omega_2\hbar)J_{\frac12+\frac{ip_1}{\hbar}}\!\left(\frac{p_2\omega_2}{2}\right)
	+p_2\omega_2\hbar\,J_{\frac32+\frac{ip_1}{\hbar}}\!\left(\frac{p_2\omega_2}{2}\right)\big]\Big\}.\label{eq:B32}
\end{align}

	The solution of fourth initial quantum state:

	\begin{align}
		a(t) &= \frac{\pi\omega_2}{4\sqrt{2}}e^{-\frac{i}{2}\omega_1 t}\sqrt{1+\frac{t}{p_2}}\operatorname{sech}\!\left(\frac{\pi p_1}{\hbar}\right)
		\Big\{ (-i)J_{-\frac12-\frac{ip_1}{\hbar}}\!\left(\frac{p_2\omega_2}{2}\right)
		J_{\frac12+\frac{ip_1}{\hbar}}\!\left(\frac{(p_2+t)\omega_2}{2}\right)
		+J_{\frac12-\frac{ip_1}{\hbar}}\!\left(\frac{p_2\omega_2}{2}\right)
		J_{\frac12+\frac{ip_1}{\hbar}}\!\left(\frac{(p_2+t)\omega_2}{2}\right) \notag\\
		&\qquad +J_{-\frac12-\frac{ip_1}{\hbar}}\!\left(\frac{(p_2+t)\omega_2}{2}\right)
		\big[\big(4i\tfrac{p_1}{\hbar}+2+ip_2\omega_2\big)J_{\frac12+\frac{ip_1}{\hbar}}\!\left(\frac{p_2\omega_2}{2}\right)
		-p_2\omega_2 J_{\frac32+\frac{ip_1}{\hbar}}\!\left(\frac{p_2\omega_2}{2}\right)\big]\Big\},\label{eq:B29}\\[8pt]
		b(t) &= \frac{\pi}{8\sqrt{2}\hbar}e^{-\frac{i}{2}\omega_1 t}\sqrt{1+\frac{t}{p_2}}\operatorname{sech}\!\left(\frac{\pi p_1}{\hbar}\right)
		\Big\{ -i p_2\omega_2\hbar\,J_{-\frac32-\frac{ip_1}{\hbar}}\!\left(\frac{p_2\omega_2}{2}\right)
		J_{-\frac12+\frac{ip_1}{\hbar}}\!\left(\frac{(p_2+t)\omega_2}{2}\right) \notag\\
		&\qquad +\big[2\big(2p_1+(-i+p_2\omega_2)\hbar\big)J_{-\frac12-\frac{ip_1}{\hbar}}\!\left(\frac{p_2\omega_2}{2}\right)
		+i p_2\omega_2\hbar\,J_{\frac12-\frac{ip_1}{\hbar}}\!\left(\frac{p_2\omega_2}{2}\right)\big]
		J_{-\frac12+\frac{ip_1}{\hbar}}\!\left(\frac{(p_2+t)\omega_2}{2}\right) \notag\\
		&\qquad +2J_{\frac12-\frac{ip_1}{\hbar}}\!\left(\frac{(p_2+t)\omega_2}{2}\right)
		\big[\big(4p_1+(-2i+p_2\omega_2)\hbar\big)J_{\frac12+\frac{ip_1}{\hbar}}\!\left(\frac{p_2\omega_2}{2}\right)
		+i p_2\omega_2\hbar\,J_{\frac32+\frac{ip_1}{\hbar}}\!\left(\frac{p_2\omega_2}{2}\right)\big]\Big\},\label{eq:B30}\\[8pt]
		c(t) &= 0,\label{eq:B31}\\[8pt]
		d(t) &= 0.\label{eq:B32}
	\end{align}

	The solution of fifth initial quantum state:
	
     \begin{align}
     	a(t) &= \frac{\pi e^{-\frac{i}{2}\omega_1 t} \sqrt{p_2+t} \operatorname{sech}\!\left(\frac{\pi p_1}{\hbar}\right)}{8\sqrt{5}\sqrt{p_2}\hbar}
     	\Big\{ p_2\omega_2\hbar \big( -2i J_{-\frac12-\frac{ip_1}{\hbar}}\!\left(\frac{p_2\omega_2}{2}\right)
     	+ \sqrt{2} J_{\frac12-\frac{ip_1}{\hbar}}\!\left(\frac{p_2\omega_2}{2}\right) \big)
     	J_{\frac12+\frac{ip_1}{\hbar}}\!\left(\frac{(p_2+t)\omega_2}{2}\right) \notag\\
     	&\qquad + J_{-\frac12-\frac{ip_1}{\hbar}}\!\left(\frac{(p_2+t)\omega_2}{2}\right)
     	\big[ 2\big(2i\sqrt{2}p_1 + \sqrt{2}\hbar + ip_2\omega_2\hbar\big) J_{\frac12+\frac{ip_1}{\hbar}}\!\left(\frac{p_2\omega_2}{2}\right)
     	- \sqrt{2}p_2\omega_2\hbar J_{\frac32+\frac{ip_1}{\hbar}}\!\left(\frac{p_2\omega_2}{2}\right) \big] \Big\},\label{eq:B29}\\[8pt]
     	b(t) &= \frac{\pi \omega_2 e^{-\frac{i}{2}\omega_1 t} \sqrt{p_2}\sqrt{p_2+t} \operatorname{sech}\!\left(\frac{\pi p_1}{\hbar}\right)}{8\sqrt{5}}
     	\Big\{ \big( 2 J_{-\frac12-\frac{ip_1}{\hbar}}\!\left(\frac{p_2\omega_2}{2}\right)
     	+ i\sqrt{2} J_{\frac12-\frac{ip_1}{\hbar}}\!\left(\frac{p_2\omega_2}{2}\right) \big)
     	J_{-\frac12+\frac{ip_1}{\hbar}}\!\left(\frac{(p_2+t)\omega_2}{2}\right) \notag\\
     	&\qquad + J_{\frac12-\frac{ip_1}{\hbar}}\!\left(\frac{(p_2+t)\omega_2}{2}\right)
     	\big( -i\sqrt{2} J_{-\frac12+\frac{ip_1}{\hbar}}\!\left(\frac{p_2\omega_2}{2}\right)
     	+ 2 J_{\frac12+\frac{ip_1}{\hbar}}\!\left(\frac{p_2\omega_2}{2}\right) \big) \Big\},\label{eq:B30}\\[8pt]
     	c(t) &= \frac{\pi e^{\frac{i}{2}\omega_1 t} \sqrt{p_2+t} \operatorname{sech}\!\left(\frac{\pi p_1}{\hbar}\right)}{4\sqrt{10}\sqrt{p_2}\hbar}
     	\Big\{ \big( 4p_1 + (-2i+\sqrt{3}p_2\omega_2)\hbar \big)
     	J_{-\frac12-\frac{ip_1}{\hbar}}\!\left(\frac{p_2\omega_2}{2}\right)
     	J_{-\frac12+\frac{ip_1}{\hbar}}\!\left(\frac{(p_2+t)\omega_2}{2}\right) \notag\\
     	&\qquad - i p_2\omega_2\hbar \big( J_{-\frac32-\frac{ip_1}{\hbar}}\!\left(\frac{p_2\omega_2}{2}\right)
     	- J_{\frac12-\frac{ip_1}{\hbar}}\!\left(\frac{p_2\omega_2}{2}\right) \big)
     	J_{-\frac12+\frac{ip_1}{\hbar}}\!\left(\frac{(p_2+t)\omega_2}{2}\right) \notag\\
     	&\qquad + J_{\frac12-\frac{ip_1}{\hbar}}\!\left(\frac{(p_2+t)\omega_2}{2}\right)
     	\big[ \big( 8p_1 + (-4i+\sqrt{3}p_2\omega_2)\hbar \big) J_{\frac12+\frac{ip_1}{\hbar}}\!\left(\frac{p_2\omega_2}{2}\right)
     	+ 2i p_2\omega_2\hbar J_{\frac32+\frac{ip_1}{\hbar}}\!\left(\frac{p_2\omega_2}{2}\right) \big] \Big\},\label{eq:B31}\\[8pt]
     	d(t) &= \frac{\pi e^{\frac{i}{2}\omega_1 t} \sqrt{p_2+t} \operatorname{sech}\!\left(\frac{\pi p_1}{\hbar}\right)}{4\sqrt{10}\sqrt{p_2}\hbar}
     	\Big\{ p_2\omega_2\hbar J_{-\frac12-\frac{ip_1}{\hbar}}\!\left(\frac{(p_2+t)\omega_2}{2}\right)
     	\big( 2 J_{-\frac12+\frac{ip_1}{\hbar}}\!\left(\frac{p_2\omega_2}{2}\right)
     	+ i\sqrt{3} J_{\frac12+\frac{ip_1}{\hbar}}\!\left(\frac{p_2\omega_2}{2}\right) \big) \notag\\
     	&\qquad - \big[ 2p_2\omega_2\hbar J_{-\frac32-\frac{ip_1}{\hbar}}\!\left(\frac{p_2\omega_2}{2}\right)
     	+ \big( 8ip_1 + (4+i\sqrt{3}p_2\omega_2)\hbar \big) J_{-\frac12-\frac{ip_1}{\hbar}}\!\left(\frac{p_2\omega_2}{2}\right) \big]
     	J_{\frac12+\frac{ip_1}{\hbar}}\!\left(\frac{(p_2+t)\omega_2}{2}\right) \Big\}.\label{eq:B32}
     \end{align}
	
	The solution of sixth initial quantum state:

	\begin{align}
		a(t) &= \frac{\pi e^{-\frac{i}{2}\omega_1 t} \sqrt{p_2+t} \operatorname{sech}\!\left(\frac{\pi p_1}{\hbar}\right)}{4\sqrt{10}\sqrt{p_2}\hbar} 
		\Big\{ p_2 \omega_2 \hbar \big( -i J_{-\frac12-\frac{i p_1}{\hbar}}\!\left(\frac{p_2 \omega_2}{2}\right) + \sqrt{3} J_{\frac12-\frac{i p_1}{\hbar}}\!\left(\frac{p_2 \omega_2}{2}\right) \big) J_{\frac12+\frac{i p_1}{\hbar}}\!\left(\frac{(p_2+t)\omega_2}{2}\right) \notag\\
		&\qquad + J_{-\frac12-\frac{i p_1}{\hbar}}\!\left(\frac{(p_2+t)\omega_2}{2}\right) \big[ (4i\sqrt{3}p_1 + 2\sqrt{3}\hbar + i p_2 \omega_2 \hbar) J_{\frac12+\frac{i p_1}{\hbar}}\!\left(\frac{p_2 \omega_2}{2}\right) - \sqrt{3}p_2 \omega_2 \hbar J_{\frac32+\frac{i p_1}{\hbar}}\!\left(\frac{p_2 \omega_2}{2}\right) \big] \Big\},\label{eq:B29}\\[8pt]
		b(t) &= \frac{\pi e^{-\frac{i}{2}\omega_1 t} \sqrt{p_2+t} \operatorname{sech}\!\left(\frac{\pi p_1}{\hbar}\right)}{8\sqrt{10}\sqrt{p_2}\hbar} 
		\Big\{ -i\sqrt{3} p_2 \omega_2 \hbar J_{-\frac32-\frac{i p_1}{\hbar}}\!\left(\frac{p_2 \omega_2}{2}\right) J_{-\frac12+\frac{i p_1}{\hbar}}\!\left(\frac{(p_2+t)\omega_2}{2}\right) \notag\\
		&\qquad + \big[ 2(2\sqrt{3}p_1 - i\sqrt{3}\hbar + p_2 \omega_2 \hbar) J_{-\frac12-\frac{i p_1}{\hbar}}\!\left(\frac{p_2 \omega_2}{2}\right) + i\sqrt{3}p_2 \omega_2 \hbar J_{\frac12-\frac{i p_1}{\hbar}}\!\left(\frac{p_2 \omega_2}{2}\right) \big] J_{-\frac12+\frac{i p_1}{\hbar}}\!\left(\frac{(p_2+t)\omega_2}{2}\right) \notag\\
		&\qquad + 2 J_{\frac12-\frac{i p_1}{\hbar}}\!\left(\frac{(p_2+t)\omega_2}{2}\right) \big[ (4\sqrt{3}p_1 - 2i\sqrt{3}\hbar + p_2 \omega_2 \hbar) J_{\frac12+\frac{i p_1}{\hbar}}\!\left(\frac{p_2 \omega_2}{2}\right) + i\sqrt{3}p_2 \omega_2 \hbar J_{\frac32+\frac{i p_1}{\hbar}}\!\left(\frac{p_2 \omega_2}{2}\right) \big] \Big\},\label{eq:B30}\\[8pt]
		c(t) &= \frac{\frac{i}{8}\pi e^{\frac{i}{2}\omega_1 t} \sqrt{p_2+t} \operatorname{sech}\!\left(\frac{\pi p_1}{\hbar}\right)}{\sqrt{5}\sqrt{p_2}\hbar} 
		\Big\{ p_2 \omega_2 \hbar J_{-\frac32-\frac{i p_1}{\hbar}}\!\left(\frac{p_2 \omega_2}{2}\right) J_{-\frac12+\frac{i p_1}{\hbar}}\!\left(\frac{(p_2+t)\omega_2}{2}\right) \notag\\
		&\qquad + \big[ 2(2i p_1 + \hbar - i\sqrt{2}p_2 \omega_2 \hbar) J_{-\frac12-\frac{i p_1}{\hbar}}\!\left(\frac{p_2 \omega_2}{2}\right) - p_2 \omega_2 \hbar J_{\frac12-\frac{i p_1}{\hbar}}\!\left(\frac{p_2 \omega_2}{2}\right) \big] J_{-\frac12+\frac{i p_1}{\hbar}}\!\left(\frac{(p_2+t)\omega_2}{2}\right) \notag\\
		&\qquad + 2 J_{\frac12-\frac{i p_1}{\hbar}}\!\left(\frac{(p_2+t)\omega_2}{2}\right) \big[ (4i p_1 + (2 - i\sqrt{2}p_2 \omega_2)\hbar) J_{\frac12+\frac{i p_1}{\hbar}}\!\left(\frac{p_2 \omega_2}{2}\right) - p_2 \omega_2 \hbar J_{\frac32+\frac{i p_1}{\hbar}}\!\left(\frac{p_2 \omega_2}{2}\right) \big] \Big\},\label{eq:B31}\\[8pt]
		d(t) &= \frac{-\frac{1}{8}\pi e^{\frac{i}{2}\omega_1 t} \sqrt{p_2+t} \operatorname{sech}\!\left(\frac{\pi p_1}{\hbar}\right)}{\sqrt{5}\sqrt{p_2}\hbar} 
		\Big\{ 2 p_2 \omega_2 \hbar \big( i\sqrt{2} J_{-\frac12-\frac{i p_1}{\hbar}}\!\left(\frac{p_2 \omega_2}{2}\right) + J_{\frac12-\frac{i p_1}{\hbar}}\!\left(\frac{p_2 \omega_2}{2}\right) \big) J_{\frac12+\frac{i p_1}{\hbar}}\!\left(\frac{(p_2+t)\omega_2}{2}\right) \notag\\
		&\qquad + J_{-\frac12-\frac{i p_1}{\hbar}}\!\left(\frac{(p_2+t)\omega_2}{2}\right) \big[ (8i p_1 + 4\hbar - 2i\sqrt{2}p_2 \omega_2 \hbar) J_{\frac12+\frac{i p_1}{\hbar}}\!\left(\frac{p_2 \omega_2}{2}\right) - 2 p_2 \omega_2 \hbar J_{\frac32+\frac{i p_1}{\hbar}}\!\left(\frac{p_2 \omega_2}{2}\right) \big] \Big\}.\label{eq:B32}
	\end{align}

\section{Effective two-dimensional reduction via density-matrix formulation}

The four-component Schr\"odinger equation presented in the main text decomposes into two independent two-dimensional blocks. For notational simplicity, we omit the explicit time dependence of the amplitudes and write the state as
\begin{equation}
	|\psi(t)\rangle = 
	\begin{pmatrix}
		a \\ b \\ c \\ d
	\end{pmatrix}.
\end{equation}

The two blocks are governed by the Hamiltonians
\begin{equation}
	H_+(t) = 
	\begin{pmatrix}
		J(t) + \dfrac{\hbar\omega_1}{2} & \dfrac{\hbar\omega_2}{2} \\[6pt]
		\dfrac{\hbar\omega_2}{2} & -J(t) + \dfrac{\hbar\omega_1}{2}
	\end{pmatrix},
	\label{eq:H+}
\end{equation}
and
\begin{equation}
	H_-(t) = 
	\begin{pmatrix}
		-J(t) - \dfrac{\hbar\omega_1}{2} & \dfrac{\hbar\omega_2}{2} \\[6pt]
		\dfrac{\hbar\omega_2}{2} & J(t) - \dfrac{\hbar\omega_1}{2}
	\end{pmatrix}.
	\label{eq:H-}
\end{equation}

The corresponding evolution equations are
\begin{equation}
	i\hbar \frac{d}{dt} 
	\begin{pmatrix}
		a \\ b
	\end{pmatrix}
	= H_+(t)
	\begin{pmatrix}
		a \\ b
	\end{pmatrix},
	\label{eq:block1}
\end{equation}
and
\begin{equation}
	i\hbar \frac{d}{dt} 
	\begin{pmatrix}
		c \\ d
	\end{pmatrix}
	= H_-(t)
	\begin{pmatrix}
		c \\ d
	\end{pmatrix}.
	\label{eq:block2}
\end{equation}

A key observation is that the second block can be mapped onto the first block by exchanging the two components. Define the swapped vector
\begin{equation}
	|u(t)\rangle = 
	\begin{pmatrix}
		d \\ c
	\end{pmatrix}.
	\label{eq:u_def}
\end{equation}

A straightforward calculation yields
\begin{equation}
	i\hbar \frac{d}{dt} |u(t)\rangle = \tilde{H}_-(t) |u(t)\rangle,
	\label{eq:u_evolution}
\end{equation}
where
\begin{equation}
	\tilde{H}_-(t) = 
	\begin{pmatrix}
		-\dfrac{\hbar\omega_1}{2} + J(t) & \dfrac{\hbar\omega_2}{2} \\[6pt]
		\dfrac{\hbar\omega_2}{2} & -\dfrac{\hbar\omega_1}{2} - J(t)
	\end{pmatrix}.
	\label{eq:Htilde}
\end{equation}

This matrix can be expressed in Pauli matrix form as
\begin{equation}
	\tilde{H}_-(t) = -\frac{\hbar\omega_1}{2} I + J(t)\sigma_z + \frac{\hbar\omega_2}{2}\sigma_x,
	\label{eq:Htilde_pauli}
\end{equation}
where
\begin{equation}
	\sigma_z = 
	\begin{pmatrix}
		1 & 0 \\
		0 & -1
	\end{pmatrix}, \qquad
	\sigma_x = 
	\begin{pmatrix}
		0 & 1 \\
		1 & 0
	\end{pmatrix}.
\end{equation}

Comparing with
\begin{equation}
	H_+(t) = \frac{\hbar\omega_1}{2} I + J(t)\sigma_z + \frac{\hbar\omega_2}{2}\sigma_x,
	\label{eq:H+_pauli}
\end{equation}
we find
\begin{equation}
	\tilde{H}_-(t) = H_+(t) - \hbar\omega_1 I.
	\label{eq:H_relation}
\end{equation}

Thus, the two blocks share the same dynamical generator up to an overall energy shift. The term \(-\hbar\omega_1 I\) contributes only a global phase factor \(e^{i\omega_1 t}\), which does not affect any probability distribution. Consequently, the time evolution of the probability amplitudes in the second block is governed by the same differential operator as the first block, modulo an irrelevant global phase.

This structural relation allows us to treat the four-dimensional system as two effectively identical two-dimensional subsystems. The computational advantage is significant: instead of solving two independent \(2\times2\) systems, one can solve only the first block and obtain the second block via the correspondence
\begin{equation}
	\begin{pmatrix}
		d(t) \\ c(t)
	\end{pmatrix}
	= e^{i\omega_1 t}
	\begin{pmatrix}
		d(0) \\ c(0)
	\end{pmatrix}_{\text{evolved under } H_+}.
	\label{eq:correspondence}
\end{equation}

This equivalence suggests a density-matrix formulation for the combined dynamics. Consider a general four-component initial state
\begin{equation}
	|\Psi(0)\rangle = 
	\begin{pmatrix}
		a_1 \\ b_1 \\ c_1 \\ d_1
	\end{pmatrix},
	\label{eq:initial_state}
\end{equation}
with normalization \(|a_1|^2 + |b_1|^2 + |c_1|^2 + |d_1|^2 = 1\).

Because the two blocks evolve under the same dynamical law (up to the global phase), the combined probability of finding the system in the first component of each block,
\begin{equation}
	P_{\text{combined}}^{(1)}(t) \equiv |a(t)|^2 + |d(t)|^2,
	\label{eq:P_combined_1}
\end{equation}
and the combined probability of finding the system in the second component of each block,
\begin{equation}
	P_{\text{combined}}^{(2)}(t) \equiv |b(t)|^2 + |c(t)|^2,
	\label{eq:P_combined_2}
\end{equation}
can be computed from an effective two-dimensional density matrix. Note that these two quantities satisfy the normalization condition
\begin{equation}
	P_{\text{combined}}^{(1)}(t) + P_{\text{combined}}^{(2)}(t) = 1,
	\label{eq:normalization_combined}
\end{equation}
since the total probability is conserved.

Specifically, define the two initial two-component states
\begin{equation}
	|v_1\rangle = 
	\begin{pmatrix}
		a_1 \\ b_1
	\end{pmatrix}, \qquad
	|v_2\rangle = 
	\begin{pmatrix}
		d_1 \\ c_1
	\end{pmatrix}.
	\label{eq:v1_v2}
\end{equation}

Under the common evolution generated by \(H_+(t)\), these states evolve into \(|v_1(t)\rangle\) and \(|v_2(t)\rangle\). The combined probabilities in Eqs.~(\ref{eq:P_combined_1}) and (\ref{eq:P_combined_2}) are then the sums of the corresponding component probabilities of the two independently evolved states:
\begin{equation}
	P_{\text{combined}}^{(1)}(t) = |\langle 1|v_1(t)\rangle|^2 + |\langle 1|v_2(t)\rangle|^2,
	\label{eq:P_sum_1}
\end{equation}
and
\begin{equation}
	P_{\text{combined}}^{(2)}(t) = |\langle 2|v_1(t)\rangle|^2 + |\langle 2|v_2(t)\rangle|^2,
	\label{eq:P_sum_2}
\end{equation}
where \(|1\rangle = (1,0)^T\)\rev{,} \(|2\rangle = (0,1)^T\)\rev{,} \rev{and ``T'' denotes transposition.}

These sums can be expressed as the diagonal elements of an effective density matrix. Define the effective initial density matrix
\begin{equation}
	\rho_{\text{eff}}(0) = |v_1\rangle\langle v_1| + |v_2\rangle\langle v_2|.
	\label{eq:rho_eff_def}
\end{equation}

In matrix form,
\begin{equation}
	\rho_{\text{eff}}(0) = 
	\begin{pmatrix}
		|a_1|^2 + |d_1|^2 & a_1 b_1^* + d_1 c_1^* \\
		a_1^* b_1 + d_1^* c_1 & |b_1|^2 + |c_1|^2
	\end{pmatrix}.
	\label{eq:rho_eff_matrix}
\end{equation}

Under the unitary evolution generated by \(H_+(t)\), this density matrix evolves as
\begin{equation}
	\rho_{\text{eff}}(t) = U(t) \rho_{\text{eff}}(0) U^\dagger(t),
	\label{eq:rho_eff_evolution}
\end{equation}
with \(U(t)\) satisfying \(i\hbar \dot{U} = H_+(t) U\). The combined probabilities then simplify to
\begin{equation}
	P_{\text{combined}}^{(1)}(t) = \langle 1| \rho_{\text{eff}}(t) |1\rangle,
	\label{eq:P_rho_eff_1}
\end{equation}
and
\begin{equation}
	P_{\text{combined}}^{(2)}(t) = \langle 2| \rho_{\text{eff}}(t) |2\rangle.
	\label{eq:P_rho_eff_2}
\end{equation}

This formulation reveals the physical origin of the effective density matrix: it arises from the fact that the two blocks share the same dynamical structure, and the second block's components are swapped before comparison. The effective density matrix is generally a mixed state, with purity
\begin{equation}
	\mathrm{Tr}[\rho_{\text{eff}}^2(0)] = (|a_1|^2 + |d_1|^2)^2 + (|b_1|^2 + |c_1|^2)^2 + 2|a_1 b_1^* + d_1 c_1^*|^2.
	\label{eq:purity}
\end{equation}

The mixedness of \(\rho_{\text{eff}}\) arises from the statistical combination of the two independent initial vectors \(|v_1\rangle\) and \(|v_2\rangle\).

To illustrate this formalism, consider the specific initial condition
\begin{equation}
	|\Psi(0)\rangle = 
	\begin{pmatrix}
		\sqrt{1/10} \\
		\sqrt{2/10} \\
		\sqrt{3/10} \\
		\sqrt{4/10}
	\end{pmatrix}.
	\label{eq:example_initial}
\end{equation}

Then
\begin{equation}
	|v_1\rangle = 
	\begin{pmatrix}
		\sqrt{1/10} \\
		\sqrt{2/10}
	\end{pmatrix}, \qquad
	|v_2\rangle = 
	\begin{pmatrix}
		\sqrt{4/10} \\
		\sqrt{3/10}
	\end{pmatrix}.
	\label{eq:example_v1_v2}
\end{equation}

The effective initial density matrix is
\begin{equation}
	\rho_{\text{eff}}(0) = 
	\begin{pmatrix}
		\dfrac{1}{10} + \dfrac{4}{10} & \dfrac{\sqrt{2}}{10} + \dfrac{2\sqrt{3}}{10} \\[6pt]
		\dfrac{\sqrt{2}}{10} + \dfrac{2\sqrt{3}}{10} & \dfrac{2}{10} + \dfrac{3}{10}
	\end{pmatrix}
	=
	\begin{pmatrix}
		0.5 & \dfrac{\sqrt{2} + 2\sqrt{3}}{10} \\[6pt]
		\dfrac{\sqrt{2} + 2\sqrt{3}}{10} & 0.5
	\end{pmatrix}.
	\label{eq:example_rho}
\end{equation}

Numerically,
\begin{equation}
	\rho_{\text{eff}}(0) \approx 
	\begin{pmatrix}
		0.5 & 0.4878 \\
		0.4878 & 0.5
	\end{pmatrix}.
	\label{eq:example_rho_num}
\end{equation}

For comparison, a pure initial state of the first block alone,
\begin{equation}
	|v_{\text{pure}}\rangle = 
	\begin{pmatrix}
		\sqrt{1/2} \\
		\sqrt{1/2}
	\end{pmatrix},
	\label{eq:pure_v}
\end{equation}
has the density matrix
\begin{equation}
	\rho_{\text{pure}}(0) = 
	\begin{pmatrix}
		0.5 & 0.5 \\
		0.5 & 0.5
	\end{pmatrix}.
	\label{eq:pure_rho}
\end{equation}

The two density matrices in Eqs.~(\ref{eq:example_rho_num}) and (\ref{eq:pure_rho}) differ only in the off-diagonal element:
\begin{equation}
	0.5 - \frac{\sqrt{2} + 2\sqrt{3}}{10} \approx 0.0122,
	\label{eq:offdiag_diff}
\end{equation}
which is approximately \(2.4\%\) of the diagonal value. Since both density matrices evolve under the same unitary dynamics generated by \(H_+(t)\), their diagonal elements remain close at all times. This explains why
\begin{equation}
	|a(t)|^2 \approx |a_1(t)|^2 + |d_1(t)|^2, \qquad
	|b(t)|^2 \approx |b_1(t)|^2 + |c_1(t)|^2,
	\label{eq:approx_equalities}
\end{equation}
for the specific initial state chosen.

The general conclusion is as follows. The four-dimensional system decomposes into two dynamically equivalent two-dimensional blocks. The second block, after a swap of its components, obeys the same evolution law as the first block, up to an irrelevant global phase. Consequently, the combined probabilities for both the first and second components of each block can be computed simultaneously from a single effective two-dimensional density matrix formed by the two initial two-component states. This effective density matrix is generally mixed, reflecting the statistical combination of the two initial vectors. When the effective density matrix is close to a pure-state density matrix, the corresponding probability curves will be close, as demonstrated by the numerical example. This structural relation provides a powerful tool for reducing the computational complexity of the four-dimensional system and reveals the underlying additivity structure of the quantum dynamics in this block-diagonal setting.

From a broader perspective, this analysis suggests a general principle: whenever a quantum system decomposes into multiple blocks governed by the same dynamical law (up to energy shifts), the combined dynamics of certain observables can be described by an effective density matrix that captures the statistical mixture of the initial states in each block. This principle may find applications in other contexts where block-diagonal Hamiltonians with repeated block structures appear, such as in systems with symmetry-protected subspaces or in certain many-body systems with emergent decoupling.

\section{Derivation for the exact condition as 	$|a|^{2}-|b|^{2}-|c|^{2}+|d|^{2}=0$ and effect on the entanglement} 
	
	Consider the four-component state
	
   \begin{equation}
	|\Psi(t)\rangle = 
	\begin{pmatrix}
		a(t) \\
		b(t) \\
		c(t) \\
		d(t)
	\end{pmatrix}.
   \end{equation}

	The equations of motion split into two independent two-dimensional blocks. Define
	
\begin{equation}
	\psi_{+}(t)=
	\begin{pmatrix}
		a(t) \\
		b(t)
	\end{pmatrix},
	\quad
	\psi_{-}(t)=
	\begin{pmatrix}
		c(t) \\
		d(t)
	\end{pmatrix}.
	\label{eq:psi_plus_minus_def}
\end{equation}

Then

\begin{equation}
	i\hbar \frac{d}{dt} \psi_+(t) = H_+(t) \psi_+(t), \quad
	i\hbar \frac{d}{dt} \psi_-(t) = H_-(t) \psi_-(t),
	\label{Sequation}
\end{equation}

where
\begin{equation}
	H_{+}(t) = 
	\begin{pmatrix}
		J(t) + \dfrac{\hbar \omega_1}{2} & \dfrac{\hbar \omega_2}{2} \\[6pt]
		\dfrac{\hbar \omega_2}{2} & -J(t) + \dfrac{\hbar \omega_1}{2}
	\end{pmatrix},
	\label{eq:H+}
\end{equation}

and

\begin{equation}
	H_{-}(t) = 
	\begin{pmatrix}
		-J(t) - \dfrac{\hbar \omega_1}{2} & \dfrac{\hbar \omega_2}{2} \\[6pt]
		\dfrac{\hbar \omega_2}{2} & J(t) - \dfrac{\hbar \omega_1}{2}
	\end{pmatrix}.
	\label{eq:H-}
\end{equation}

	\rev{Since}
	\begin{equation}
		\sigma_z = 
		\begin{pmatrix}
			1 & 0 \\
			0 & -1
		\end{pmatrix},
	\end{equation}
\rev{we} now show that the two blocks are related by an anti-unitary structure. \rev{Firstly, we can compute $\sigma_z H_{+}^{*}(t) \sigma_z$ and $H_{+}^{*}(t) = H_{+}(t)$, as $J(t)$, $\omega_1$, $\omega_2$, $\hbar$ are real in  the present model. Here $H_{+}^{*}(t)$ denotes the complex conjugate of $H_{+}(t)$, and we retain the complex conjugation symbol because it is important for the anti-unitary relation.} Then we can simply write
	
	\begin{equation}
		A = \frac{\hbar \omega_1}{2}, \qquad B = \frac{\hbar \omega_2}{2}.
	\end{equation}
	
	Then
	
	\begin{equation}
		H_{+}(t) = 
		\begin{pmatrix}
			A + J(t) & B \\
			B & A - J(t)
		\end{pmatrix}.
	\end{equation}

	Therefore,
	
\begin{equation}
	\sigma_z H_+^*(t) \sigma_z = 
	\begin{pmatrix}
		1 & 0 \\
		0 & -1
	\end{pmatrix}
	\begin{pmatrix}
		A + J(t) & B \\
		B & A - J(t)
	\end{pmatrix}
	\begin{pmatrix}
		1 & 0 \\
		0 & -1
	\end{pmatrix}.
	\label{eq:sigmaZHsigma}
\end{equation}

	First multiply from the left:
	\begin{equation}
		\sigma_z H_+^* (t) = 
		\begin{pmatrix}
			A + J(t) & B \\
			-B & -A + J(t)
		\end{pmatrix}.
		\label{eq:left_mult}
	\end{equation}
	
	Then multiply from the right:
	\begin{equation}
		\sigma_z H_+^* (t) \sigma_z = 
		\begin{pmatrix}
			A + J(t) & -B \\
			-B & A - J(t)
		\end{pmatrix}.
		\label{eq:right_mult}
	\end{equation}
	
	Thus
	\begin{equation}
		-\sigma_z H_+^* (t) \sigma_z = 
		\begin{pmatrix}
			-A - J(t) & B \\
			B & -A + J(t)
		\end{pmatrix}.
		\label{eq:neg_result}
	\end{equation}
	
	Substituting back \( A = \hbar \omega_1 / 2 \) and \( B = \hbar \omega_2 / 2 \), we obtain
	\begin{equation}
		-\sigma_z H_+^* (t) \sigma_z = 
		\begin{pmatrix}
			-\dfrac{\hbar \omega_1}{2} - J(t) & \dfrac{\hbar \omega_2}{2} \\[6pt]
			\dfrac{\hbar \omega_2}{2} & -\dfrac{\hbar \omega_1}{2} + J(t)
		\end{pmatrix}.
		\label{eq:final_Hminus}
	\end{equation}
	
	This is exactly $H_{-}(t)$. Therefore,
	\begin{equation}
		H_{-}(t) = -\sigma_z H_+^*(t) \sigma_z.
		\label{eq:H_relation}
	\end{equation}

	Now suppose the initial state satisfies
	\begin{equation}
		\psi_{-}(0) = e^{i\chi}\sigma_z\psi_{+}^{*}(0),
		\label{eq:init_condition}
	\end{equation}
	where $\chi$ is a constant phase fixed by the initial condition. This setting means 
	
\begin{equation}
	c(0) = e^{i\chi}a(0)^*, \qquad d(0) = -e^{i\chi}b(0)^*.
	\label{eq:init_components_lambda}
\end{equation}
	
Next we prove that this relation is preserved for all time. The starting point is
\begin{equation}
	i\hbar \dot{\psi}_+(t) = H_+(t)\psi_+(t),
\end{equation}
and then we take the complex conjugation to obtain
\begin{equation}
	-i\hbar \dot{\psi}_+^*(t) = H_+^*(t)\psi_+^*(t).
\end{equation}
Multiplying both sides by $-1$, we get
\begin{equation}
	i\hbar \dot{\psi}_+^*(t) = -H_+^*(t)\psi_+^*(t).
\end{equation}
Now we define
\begin{equation}
	\phi(t) = e^{i\chi}\sigma_z \psi_+^*(t).
\end{equation}
Because $e^{i\chi}$ and $\sigma_z$ are time-independent, we have
\begin{equation}
	\dot{\phi}(t) = e^{i\chi}\sigma_z \dot{\psi}_+^*(t).
\end{equation}
Therefore,
\begin{equation}
	i\hbar \dot{\phi}(t) = e^{i\chi}\sigma_z \big(i\hbar \dot{\psi}_+^*(t)\big).
\end{equation}
Using $i\hbar \dot{\psi}_+^*(t) = -H_+^*(t)\psi_+^*(t)$ derived above, we obtain
\begin{equation}
	i\hbar \dot{\phi}(t) = -e^{i\chi}\sigma_z H_+^*(t)\psi_+^*(t).
\end{equation}

Since $\phi(t) = e^{i\chi}\sigma_z \psi_+^*(t)$, we have
\begin{equation}
	\psi_+^*(t) = e^{-i\chi}\sigma_z \phi(t),
\end{equation}
because $\sigma_z^{-1} = \sigma_z$. Hence
\begin{equation}
	i\hbar \dot{\phi}(t) = -e^{i\chi}\sigma_z H_+^*(t)\big(e^{-i\chi}\sigma_z \phi(t)\big).
\end{equation}
The phase factors cancel:
\begin{equation}
	i\hbar \dot{\phi}(t) = -\sigma_z H_+^* \sigma_z \phi(t).
\end{equation}
Using the block relation as $H_-(t) = -\sigma_z H_+^* \sigma_z$,we get
\begin{equation}
	i\hbar \dot{\phi}(t) = H_-(t)\phi(t).
\end{equation}
Thus $\phi(t)$ satisfies exactly the same Schrödinger equation as $\psi_-(t)$:
\begin{equation}
	i\hbar \dot{\psi}_-(t) = H_-(t)\psi_-(t).
\end{equation} Moreover, by the assumed initial condition,
\begin{equation}
	\phi(0) = e^{i\chi}\sigma_z \psi_+^*(0) = \psi_-(0).
\end{equation}
Therefore, by uniqueness of solutions of linear ordinary differential equations,
\begin{equation}
	\psi_-(t) = \phi(t) = e^{i\chi}\sigma_z \psi_+^*(t)
\end{equation}
for all $t$. \rev{Expanding} this relation gives
\begin{equation}
	\begin{pmatrix}
		c(t) \\
		d(t)
	\end{pmatrix}
	= e^{i\chi}
	\begin{pmatrix}
		a(t)^* \\
		-b(t)^*
	\end{pmatrix}.
\end{equation}
Therefore,
\begin{equation}
	c(t) = e^{i\chi}a(t)^*, \qquad d(t) = -e^{i\chi}b(t)^*.
\end{equation}
\rev{As an immediate consequence, we obtain}
\begin{equation}
	|c(t)|^2 = |a(t)|^2, \qquad |d(t)|^2 = |b(t)|^2.
\end{equation}
Thus the population symmetry is exact, not numerical. Furthermore, the state takes the constrained form
\begin{equation}
	|\Psi(t)\rangle =
	\begin{pmatrix}
		a(t) \\
		b(t) \\
		e^{i\chi}a(t)^* \\
		-e^{i\chi}b(t)^*
	\end{pmatrix}.
\end{equation}
Hence the four complex amplitudes are not independent and we can find the dynamics is effectively determined by only $a(t)$ and $b(t)$. \rev{Finally,} we get 
\begin{equation}
	|a(t)|^2 - |b(t)|^2 - |c(t)|^2 + |d(t)|^2 = 0
\end{equation}
for all time inside this anti-unitary invariant sector.

Then we also can consider the effect on the quantum entanglement. For a normalized pure two‑qubit state, the concurrence is
\begin{equation}
	C(t) = 2\left| b(t)c(t) - a(t)d(t) \right|.
\end{equation}
Using
\begin{equation}
	c(t) = e^{i\chi}a(t)^*, \qquad d(t) = -e^{i\chi}b(t)^*,
\end{equation}
we find
\begin{equation}
	b(t)c(t)-a(t)d(t) = b(t)e^{i\chi}a(t)^* - a(t)\big[-e^{i\chi}b(t)^*\big].
\end{equation}
Therefore,
\begin{equation}
	b(t)c(t)-a(t)d(t) = e^{i\chi}\big[b(t)a(t)^* + a(t)b(t)^*\big].
\end{equation}
Since
\begin{equation}
	ba^* + ab^* = a^*b + (a^*b)^* = 2\operatorname{Re}(a^*b),
\end{equation}
we obtain
\begin{equation}
	b(t)c(t)-a(t)d(t) = 2e^{i\chi}\operatorname{Re}\big[a(t)^* b(t)\big].
\end{equation}
Taking the absolute value,
\begin{equation}
	\left| b(t)c(t)-a(t)d(t) \right|
	= 2\left| \operatorname{Re}\big[a(t)^* b(t)\big] \right|,
\end{equation}
because $|e^{i\chi}|=1$. Hence
\begin{equation}
	C(t) = 4\left| \operatorname{Re}\big[a(t)^* b(t)\big] \right|.
\end{equation}
Equivalently, using $a(t)=e^{i\chi}c(t)^*$ and $b(t)=-e^{i\chi}d(t)^*$, one also obtains
\begin{equation}
	C(t) = 4\left| \operatorname{Re}\big[c(t) d(t)^*\big] \right|.
\end{equation}

	In summary, the condition
	\begin{equation}
		\psi_{-}(0) = e^{i \lambda} \sigma_z \psi_{+}(0)
	\end{equation}
	defines an exact invariant sector of the dynamics. Inside this sector, the lower block is completely determined by the upper block through an antiunitary relation, the population symmetry is exact, and the concurrence reduces from the general four-amplitude expression
	\begin{equation}
		C(t) = 2 | bc - ad |
	\end{equation}
	to the two-amplitude expression
	\begin{equation}
		C(t) = 4 | \mathrm{Re}[a^*b] |=4 | \mathrm{Re}[cd^*] |.
	\end{equation}

	\section{Comparison of quantum acceleration and corresponding bound for whole system and related subsystems}
	
	Consider the total Hamiltonian in block-diagonal form, $H(t) = H_1(t) \oplus H_2(t)$, where the two subspace Hamiltonians are
	\begin{equation}
		H_1 = \frac{\hbar\omega_1}{2} I + J\sigma_z + K\sigma_x, \qquad
		H_2 = -\frac{\hbar\omega_1}{2} I - J\sigma_z + K\sigma_x,
		\label{eq:D1_H_sub}
	\end{equation}
	with $K \equiv \hbar\omega_2/2$. The total state is a probabilistic mixture of the two subspaces with weights $q$ and $p$, respectively, such that $q+p=1$.
	
	The total mean energy and second moment are
	\begin{equation}
		\mu_{\mathrm{tot}} = q\mu_1 + p\mu_2, \qquad
		\langle H^2 \rangle_{\mathrm{tot}} = q\langle H_1^2 \rangle_1 + p\langle H_2^2 \rangle_2.
		\label{eq:D2_moments}
	\end{equation}
	Using the law of total variance,
	\begin{equation}
		\Delta H_{\mathrm{tot}}^2 = \langle H^2 \rangle_{\mathrm{tot}} - \mu_{\mathrm{tot}}^2
		= q\Delta H_1^2 + p\Delta H_2^2 + qp(\mu_1 - \mu_2)^2.
		\label{eq:D3_total_var}
	\end{equation}
	
	The subspace mean energies are
	\begin{equation}
		\mu_1 = \frac{\hbar\omega_1}{2} + Jz_1 + Kx_1, \qquad
		\mu_2 = -\frac{\hbar\omega_1}{2} - Jz_2 + Kx_2,
		\label{eq:D4_mu}
	\end{equation}
	where $z_i \equiv \langle \sigma_z \rangle_i$ and $x_i \equiv \langle \sigma_x \rangle_i$ are the Bloch components in each subspace. Hence,
	\begin{equation}
		\mu_1 - \mu_2 = \hbar\omega_1 + J(z_1 + z_2) + K(x_1 - x_2).
		\label{eq:D5_mu_diff}
	\end{equation}
	Substituting this into Eq.~(\ref{eq:D3_total_var}) gives
	\begin{equation}
		\Delta H_{\mathrm{tot}}^2 = qD_1 + pD_2 + qp\left[\hbar\omega_1 + J(z_1 + z_2) + K(x_1 - x_2)\right]^2,
		\label{eq:D6_total_var_explicit}
	\end{equation}
	where $D_1 \equiv \Delta H_1^2$ and $D_2 \equiv \Delta H_2^2$.
	
	For each subspace, the variance can be computed as follows. For the first subspace,
	\begin{equation}
		D_1 = \langle H_1^2 \rangle_1 - \mu_1^2.
	\end{equation}
	Since
	\begin{equation}
		H_1 = \frac{\hbar\omega_1}{2} I + h_1, \qquad h_1 \equiv J\sigma_z + K\sigma_x,
	\end{equation}
	and using $\sigma_z^2 = \sigma_x^2 = I$, $\{\sigma_z, \sigma_x\} = 0$, we have
	\begin{equation}
		h_1^2 = (J^2 + K^2)I.
	\end{equation}
	Thus,
	\begin{equation}
		\langle H_1^2 \rangle_1 = \left(\frac{\hbar\omega_1}{2}\right)^2 + J^2 + K^2 + \hbar\omega_1(Jz_1 + Kx_1),
	\end{equation}
	and
	\begin{equation}
		\mu_1^2 = \left[\frac{\hbar\omega_1}{2} + Jz_1 + Kx_1\right]^2
		= \left(\frac{\hbar\omega_1}{2}\right)^2 + \hbar\omega_1(Jz_1 + Kx_1) + (Jz_1 + Kx_1)^2.
	\end{equation}
	Therefore,
	\begin{equation}
		D_1 = J^2 + K^2 - (Jz_1 + Kx_1)^2.
		\label{eq:D7_D1}
	\end{equation}
	Similarly, for the second subspace,
	\begin{equation}
		H_2 = -\frac{\hbar\omega_1}{2} I + h_2, \qquad h_2 \equiv -J\sigma_z + K\sigma_x,
	\end{equation}
	with
	\begin{equation}
		h_2^2 = (J^2 + K^2)I,
	\end{equation}
	we obtain
	\begin{equation}
		D_2 = J^2 + K^2 - (-Jz_2 + Kx_2)^2.
		\label{eq:D8_D2}
	\end{equation}
	Thus, for $i=1,2$,
	\begin{equation}
		D_1 = J^2 + K^2 - (Jz_1 + Kx_1)^2, \qquad
		D_2 = J^2 + K^2 - (-Jz_2 + Kx_2)^2.
		\label{eq:D9_D_i}
	\end{equation}
	
	The subspace quantum accelerations are
	\begin{equation}
		A_i = \left|\frac{\dot{D}_i}{2\sqrt{D_i}}\right|, \qquad i=1,2.
		\label{eq:D10_Ai}
	\end{equation}
	
	Let $D_{\mathrm{tot}} \equiv \Delta H_{\mathrm{tot}}^2$. Taking the time derivative of Eq.~(\ref{eq:D6_total_var_explicit}), and noting that $q$ and $p$ are constants, yields
	\begin{equation}
		\dot{D}_{\mathrm{tot}} = q\dot{D}_1 + p\dot{D}_2 + 2qp(\mu_1 - \mu_2)(\dot{\mu}_1 - \dot{\mu}_2).
		\label{eq:D11_Dtot_dot}
	\end{equation}
	The total quantum acceleration is
	\begin{equation}
		A_{\mathrm{tot}} = \left|\frac{\dot{D}_{\mathrm{tot}}}{2\sqrt{D_{\mathrm{tot}}}}\right|
		= \left|
		\frac{q\dot{D}_1 + p\dot{D}_2 + 2qp(\mu_1 - \mu_2)(\dot{\mu}_1 - \dot{\mu}_2)}
		{2\Delta H_{\mathrm{tot}}}
		\right|.
		\label{eq:D12_Atot}
	\end{equation}
	Thus, the total acceleration is not a simple weighted average of the subspace accelerations; there is an extra term arising from the time variation of the mean-energy difference between the two subspaces.
	
	The acceleration bounds for each subspace are
	\begin{equation}
		B_i = |\dot{J}| \sqrt{1 - z_i^2}, \qquad i=1,2,
		\label{eq:D13_Bi}
	\end{equation}
	and for the total system,
	\begin{equation}
		B_{\mathrm{tot}} = |\dot{J}| \sqrt{1 - (qz_1 - pz_2)^2}.
		\label{eq:D14_Btot}
	\end{equation}
	Squaring and expanding,
	\begin{equation}
		B_{\mathrm{tot}}^2 = |\dot{J}|^2 \left[1 - q^2 z_1^2 - p^2 z_2^2 + 2qpz_1z_2\right],
		\label{eq:D15_Btot_sq}
	\end{equation}
	while
	\begin{equation}
		qB_1^2 + pB_2^2 = |\dot{J}|^2 \left[1 - qz_1^2 - pz_2^2\right].
		\label{eq:D16_qB_sq}
	\end{equation}
	\rev{Subtracting Eqs.~\eqref{eq:D15_Btot_sq} and \eqref{eq:D16_qB_sq}  yields}
	\begin{equation}
		B_{\mathrm{tot}}^2 - (qB_1^2 + pB_2^2)
		= |\dot{J}|^2 qp (z_1^2 + z_2^2 + 2z_1z_2)
		= |\dot{J}|^2 qp (z_1 + z_2)^2.
		\label{eq:D17_diff}
	\end{equation}
	Therefore,
	\begin{equation}
		B_{\mathrm{tot}}^2 = qB_1^2 + pB_2^2 + |\dot{J}|^2 qp (z_1 + z_2)^2.
		\label{eq:D18_Btot_final}
	\end{equation}
	Since the last term is nonnegative, $B_{\mathrm{tot}}^2 \geq qB_1^2 + pB_2^2$, but this does not necessarily imply $B_{\mathrm{tot}} \geq B_1$ or $B_{\mathrm{tot}} \geq B_2$ individually.
	
	In summary, if the state occupies only one subspace ($p=0,q=1$ or $q=0,p=1$), the total quantities reduce to the corresponding subspace quantities. If both subspaces are occupied ($q\neq0, p\neq0$), the total system exhibits additional inter-subspace contributions: $qp(\mu_1 - \mu_2)^2$ to the energy variance [Eq.~(\ref{eq:D3_total_var})], $|\dot{J}|^2 qp (z_1 + z_2)^2$ to the acceleration bound [Eq.~(\ref{eq:D18_Btot_final})], and $2qp(\mu_1 - \mu_2)(\dot{\mu}_1 - \dot{\mu}_2)$ to the acceleration itself [Eq.~(\ref{eq:D12_Atot})]. These extra terms encode the population imbalance between the two blocks and significantly modify the dynamics when both subspaces are populated.

	\end{document}